\documentclass[11pt]{article}
\pdfoutput=1

\usepackage[margin=1.1in]{geometry}
\usepackage{amsmath,amssymb,amsthm}
\usepackage{booktabs}
\usepackage[T1]{fontenc}
\usepackage{lmodern}
\usepackage{microtype}
\usepackage{graphicx}
\usepackage{xcolor}
\definecolor{plblue}{HTML}{2B4B8C}
\definecolor{plred}{HTML}{B0303A}
\usepackage[colorlinks=true,linkcolor=blue!55!black,citecolor=blue!55!black,urlcolor=blue!55!black]{hyperref}

\newcommand{\cT}{\mathcal{T}}
\newcommand{\cB}{\mathcal{B}}
\newcommand{\cW}{\mathcal{W}}

\newcommand{\cH}{\mathcal{H}}
\newcommand{\NN}{\mathbb{N}}
\newcommand{\RR}{\mathbb{R}}
\newcommand{\CC}{\mathbb{C}}
\newcommand{\PP}{\mathbb{P}}
\DeclareMathOperator{\Ai}{Ai}
\newcommand{\IPL}{\mathrm{IPL}}
\DeclareMathOperator{\Emb}{Emb}
\DeclareMathOperator{\Aut}{Aut}
\DeclareMathOperator{\Spec}{Spec}
\newcommand{\physread}{\medskip\noindent\textbf{Physical reading.}\ }
\numberwithin{equation}{section}

\theoremstyle{plain}
\newtheorem{theorem}{Theorem}[section]

\newtheorem{lemma}[theorem]{Lemma}

\theoremstyle{definition}

\newtheorem{question}[theorem]{Question}
\theoremstyle{remark}
\newtheorem{remark}[theorem]{Remark}

\title{Catalan Criticality in the Prime-Leaf Tree Gas\\[2mm]
\large Entanglement Scaling, Quantum Bush Collapse, and Complex Airy Universality}
\author{Giuseppe Barbalinardo%
\thanks{Email: \texttt{giuseppe@dvnclabs.com}.
ORCID: \href{https://orcid.org/0000-0002-7829-4403}{0000-0002-7829-4403}.}\\[4pt]
\small Da Vinci Labs, Berkeley, CA, USA}
\date{December 2026}

\begin{document}
\maketitle

\begin{abstract}
Resolving integers prior to associativity and Bose symmetrization into planar binary
\emph{prime constructions} $\tau = \langle a, b\rangle$ over the prime spectrum
$\{\varepsilon_p = \log p\}$~\cite{paper1} yields the cubic-tree partition function
$Z_\cT(s) = P(s) + Z_\cT(s)^2$ with a square-root Hagedorn fold at $P(\sigma^*) = \tfrac{1}{4}$.
We analyze four asymptotic regimes organized by the Catalan fold $\sqrt{1 - 4P}$ and its
one-sided split weights $q_j = C_{j-1} 4^{-j} \sim (4\sqrt{\pi})^{-1} j^{-3/2}$.
First (\S\ref{sec:entanglement}), root-cut entanglement obeys a multiset hypergeometric
chain rule: prime powers $2^k$ obey $S_{\mathrm{bos}}(k) = B - 3\sqrt{\pi}\,k^{-1/2} + O(k^{-1})$
($B = 3.360491\ldots$), proportional fixed-species families converge to multinomial-shifted
constants (strictly above $B$ when at least two proportions are positive), and squarefree
integers $p_1\cdots p_k$ follow $S_{\mathrm{sf}}(k) = \sqrt{\pi k} + C_{\mathrm{sf}}
- \tfrac{11}{8}\sqrt{\pi}\,k^{-1/2} + O(k^{-1})$ ($C_{\mathrm{sf}} = 0.264613\ldots$)
at Schmidt rank $2^k - 2$.
Second (\S\ref{sec:fiber}), on $\cH_{2^k}$ the chiral Hamiltonian
$H_\lambda = L_\alpha + \lambda L_\sigma$ gaps the mirror-odd sector by at least $2\lambda$,
projects as $\lambda \to \infty$ to half the Feynman-weighted NNI Laplacian $H_\infty$ on
Wedderburn--Etherington bushes, obeys $\Delta_\lambda(k) = \Theta_\lambda(\delta_k)$ for
fixed $\lambda > 0$, and satisfies $\limsup_{k\to\infty}\sqrt{k}\,\delta_k \le 2.31100392\ldots$,
confining any limiting exponent to $z_{\mathrm{dyn}}(\lambda) \in [\tfrac{1}{2}, 1]$.
Third (\S\ref{sec:poles}), the $h = -1/N$ Laguerre ladder $Z_N(P(s))$ has a vanishing
$N^{-1}$ soft-edge shift, principal-branch vertical pole density
$D_N(\sigma)/(N-1) \to \kappa(\sigma)$ ($\operatorname{Re} s > \sigma > 1$), and
M\"obius-signed continuation forbidding finite $p \to +\infty$ real-target limits on
$\operatorname{Re} s = \tfrac{1}{2}$; Arb enclosures certify $s_1^{(>1)} \to \rho_2/2$
and $s_1^{\mathrm{crit}} \to \rho_1/2$.
Fourth (\S\ref{sec:airy}), along admissible forward rays the depth-redshift recursion
$G(s,z) = P(s) + G(s+z,z)^2$ ($z \to 0^+$) and Laguerre ladder ($N \to \infty$) share the
recessive Airy Riccati profile $\Ai'/\Ai$ (matching on $\RR$ under $q_* z = (16N)^{-1}$),
separate at first subleading order in the rescaled profile ($c_{\mathrm{red}}(q_0 z)^{1/3}$,
$c_{\mathrm{red}} = 0.489627\ldots$, vs.\ $\tfrac{4}{5}\eta^2$), and show at complex germs
a first $G = 2$ escape level with double-exponential backward growth displaced in limiting
angle by $+\tfrac{2}{3}\arg q_0$ from the Laguerre pole ray.
Analytic proofs are backed by $10^{-35}$ rational Schur certificates, Lanczos spectra to
$1.56\times 10^6$ states, Arb interval proofs, and a zero-\texttt{sorry} Lean~4 library
checking finite combinatorial and differential-ring identities.
\end{abstract}



\tableofcontents
\medskip

\section{Introduction}\label{sec:intro}

\subsection{Setup and main themes}

In~\cite{paper1} (specifically the versioned release~\texttt{v0.4.0} archived on Zenodo),
we introduced a statistical-mechanical and quantum microstate model of \emph{prime
constructions}: ordered, parenthesized binary coalescence histories
$\tau = \langle a, b\rangle \in \cT$ over the prime energy spectrum
$\{\varepsilon_p = \log p\}$ whose coarse-grained shadow $\lfloor \tau \rfloor = n$ is a
positive integer conserving total energy $E(\tau) = \log n$ at every merge.
Retaining the binary assembly history prior to associativity and Bose symmetrization
endows each integer $n = \prod_{i=1}^r p_i^{\nu_i} \ge 2$ of leaf count
$|\tau| = \Omega(n) = \sum_{i=1}^r \nu_i$ with a finite microstate fiber
$\cT_n = \{\tau \in \cT : \lfloor\tau\rfloor = n\}$ of cardinality
\begin{equation}\label{eq:gT_recall}
g_\cT(n) \;=\; C_{\Omega(n)-1}\,\frac{\Omega(n)!}{\prod_{i=1}^r \nu_i!},
\qquad
C_m \;=\; \frac{1}{m+1}\binom{2m}{m},
\end{equation}
and replaces Julia's harmonic Bose gas $\zeta(s)$~\cite{julia} with the cubic-tree
partition function (convergent absolutely for $\operatorname{Re} s > \sigma^*$)
\begin{equation}\label{eq:tree_dse_recall}
Z_\cT(s) \;=\; \sum_{\tau \in \cT} \lfloor \tau \rfloor^{-s}
\;=\; P(s) + Z_\cT(s)^2
\;=\; \frac{1 - \sqrt{1 - 4P(s)}}{2},
\qquad
P(s) \;=\; \sum_{p \in \PP} p^{-s}.
\end{equation}
Equation~\eqref{eq:tree_dse_recall} is the tree-level Dyson--Schwinger equation of
zero-dimensional planar $\phi^3$ theory coupled to the prime spectrum. Its dominant real
singularity is not a pole, as in the Bost--Connes system~\cite{bostconnes} or the
Boltzmann word gas $\cW$, but a square-root \emph{Hagedorn fold} at
$P(\sigma^*) = \tfrac{1}{4}$ ($\sigma^* = 2.597385127134671621\ldots$), where
$Z_\cT(\sigma^*) = \tfrac{1}{2}$ stays finite while the mean energy and entropy diverge.
In the complex $s$-plane, the discriminant $1 - 4P(s)$ produces an infinite array of
square-root branch points (``tree zeros'' $P(s_0) = \tfrac{1}{4}$) whose real parts are
dense in $[1, \sigma^*]$ and extend into the critical strip $\tfrac{1}{2} < \operatorname{Re} s < 1$.

The companion paper~\cite{paper1} introduced the microscopic operators---the quantum fiber
Hamiltonian $H_n = L_\alpha + L_\sigma$ on $\cH_n = \ell^2(\cT_n)$, the root-cut Schmidt
decomposition of the uniform ground state $|\Psi_n\rangle$, the binary Connes--Kreimer
Hopf algebra with depth-redshift UV regulator $G(s,z) = P(s) + G(s+z,z)^2$
(Theorem~6.8 of~\cite{paper1}), and the $h = -1/N$ loop-quantized Laguerre ladder
$Z_N(P) = P\,L_{N-1}^{(0)}(N/P)/L_{N-1}^{(1)}(N/P)$ together with the leading first-target
law (Theorem~6.11 and eq.~(6.15) of~\cite{paper1})---and left open two central continuum
problems (Questions~7.3 and~7.4 of~\cite{paper1}):
\begin{itemize}
\item \emph{Combinatorial and quantum large-$k$ asymptotics:} What are the asymptotic
scaling laws of the root-cut entanglement entropy $S_{\mathrm{ent}}(\rho_L(n))$ and of the
spectral gap $\Delta_\lambda(k)$ of $H_\lambda = L_\alpha + \lambda L_\sigma$ as the leaf
count $k = \Omega(n) \to \infty$?
\item \emph{Complex-plane continuation and UV-regularization limits:} Where do the complex
poles of $Z_N(P(s))$ accumulate globally as $N \to \infty$, and how does the depth-redshift
recursion $G(s,z)$ behave as $z \to 0^+$ across both real and complex tree zeros?
\end{itemize}

The common structural backbone across all four sections of the present paper is the
Catalan square-root fold $\sqrt{1 - 4P}$ of~\eqref{eq:tree_dse_recall}, encoded
combinatorially by the heavy-tailed one-sided Catalan weights (of total mass
$\sum_{j=1}^\infty q_j = \tfrac{1}{2}$)
\begin{equation}\label{eq:catalan_weights_intro}
q_j \;:=\; C_{j-1}\, 4^{-j}
\;=\; \frac{\Gamma(j - \tfrac{1}{2})}{4\sqrt{\pi}\,\Gamma(j+1)}
\;\sim\; \frac{1}{4\sqrt{\pi}}\,j^{-3/2}
\qquad (j \ge 1),
\end{equation}
whose generating function $A(x) = \sum_{j=1}^\infty q_j x^j = \tfrac{1}{2}(1 - \sqrt{1-x})$
is~\eqref{eq:tree_dse_recall} evaluated at $P = x/4$. While the square-root fold alone governs only the tree-size weights and does not by itself
predict a Markov spectral gap, a global continuation sheet, or which Riccati solution is
selected, the four sections are linked both by this shared Catalan singularity and---between
\S\ref{sec:fiber} and \S\ref{sec:airy}---by the chirality-invariant depth charge
$(\log 2)\IPL(\tau)$, which simultaneously controls the variational bound on $H_\infty$ and
acts as the conjugate observable to $z$ in the shifted recursion:
\begin{enumerate}
\item \emph{Fringe splits and multiset hypergeometric entropy (\S\ref{sec:entanglement}).}
Because $q_j \sim (4\sqrt{\pi})^{-1} j^{-3/2}$ is summable yet has infinite mean, a uniform
root split of a $k$-leaf tree typically isolates an $O(1)$ fringe subtree while placing
macroscopic splits ($j/k \in [\delta, 1 - \delta]$) in a tail of probability
$\Theta(k^{-1/2})$. For bosonic prime powers $2^k$, the fringe dominates and yields the
area-law expansion $B - 3\sqrt{\pi}\,k^{-1/2} + O(k^{-1})$. Fixed-species sequences with
proportional multiplicities $\nu_i/k \to \theta_i$ converge to multinomial-shifted
constants (strictly above $B$ whenever at least two $\theta_i > 0$, and returning to $B$
at any simplex vertex), whereas squarefree integers $p_1\cdots p_k$ attach $\Theta(k)$
subset-labeling entropy $\log\binom{k}{j}$ to each macroscopic split, yielding the
sub-volume square-root law
$\sqrt{\pi k} + C_{\mathrm{sf}} - \tfrac{11}{8}\sqrt{\pi}\,k^{-1/2} + O(k^{-1})$.
\item \emph{Chirality projection onto unordered bushes and external path length (\S\ref{sec:fiber}).}
For every $\lambda > 0$ and $k \ge 4$ in $H_\lambda = L_\alpha + \lambda L_\sigma$,
chirality breaks the dihedral $D_{k+1}$ symmetry of the associahedron while preserving
global mirror parity $\mathbb{Z}_2$, gaps the mirror-odd sector by at least $2\lambda$, and
projects as $\lambda \to \infty$ onto $H_\infty = \Pi L_\alpha \Pi$---half the
Feynman-weighted Nearest-Neighbor Interchange (NNI) Laplacian on Wedderburn--Etherington
bushes $\cB_{2^k}$. A labeled-tree lifting inequality establishes two-sided gap equivalence
$\Delta_\lambda(k) = \Theta_\lambda(\delta_k)$ for every fixed $\lambda > 0$. The
chirality-invariant external path length $\IPL(\tau) = \sum_e d_\tau(e) \in \ker(L_\sigma)$
then supplies the variational bound
$\limsup_{k\to\infty}\sqrt{k}\,\delta_k \le \frac{\sqrt{\pi}/4}{10/3 - \pi} = 2.31100392\ldots$,
which combines with the transport-flow lower bound $\Delta_0(k) \ge \widetilde{\Omega}(k^{-1})$
of~\cite{alev2026} to confine any limiting dynamical exponent to
$z_{\mathrm{dyn}}(\lambda) \in [\tfrac{1}{2}, 1]$.
\item \emph{Laguerre soft edge, vertical pole density, and M\"obius-signed continuation (\S\ref{sec:poles}).}
Going beyond the leading first-target estimate of~\cite{paper1}, we give a self-contained
Wronskian derivation of the three-term Laguerre soft-edge expansion (matching the classical
turning-point expansion~\cite[\S18.16(iv)]{nistdlmf} with its vanishing $N^{-1}$ term),
compute the limiting vertical pole density $D_N(\sigma)/(N-1) \to \kappa(\sigma)$ on the
principal Dirichlet branch $\operatorname{Re} s > \sigma > 1$ via Marchenko--Pastur and
Jessen--Tornehave theory together with the strict onset $N_c(\sigma)$, and analyze the
M\"obius continuation $P(s) = \sum_{m\ge 1} \frac{\mu(m)}{m}\log\zeta(ms)$: for any
nontrivial zero $\rho$ of $\zeta$ with $\operatorname{Re}\rho \ge \tfrac{1}{2}$, the single
term $\mu(1) = +1$ forces $\operatorname{Re} P(s) \to -\infty$ as $s \to \rho$ (no scaled
singularity $1/m$ or $\rho'/m$ with $m \ge 2$ can coincide there), so no real-target lift
$\{P(s) \in [\tfrac{1}{4}, \infty)\}$ can terminate as $p \to +\infty$ at a critical-line
zero of $\zeta$. Rigorous Arb interval enclosures certify that the two selected complex
lifts from $s_1^{(>1)}$ and $s_1^{\mathrm{crit}}$ pierce $\operatorname{Re} s = \tfrac{1}{2}$
and terminate at the logarithmic singularities $\rho_2/2$ and $\rho_1/2$, respectively,
along $\operatorname{Re} s = \tfrac{1}{4}$ where $\mu(2) = -1$.
\item \emph{Recessive Airy Riccati limits, subleading separation, and complex escape (\S\ref{sec:airy}).}
By Theorem~6.8 of~\cite{paper1}, the internal-vertex propagator product satisfies
$\prod_{v \in \operatorname{int}(\tau)} \lfloor\tau_v\rfloor = \prod_e p(e)^{d_\tau(e)}$;
on the prime-power fiber $n = 2^k$ this equals $2^{\IPL(\tau)} = \exp\bigl((\log 2)\IPL(\tau)\bigr)$,
so the depth-redshift variable $z$ is conjugate on $2^k$ to the charge $(\log 2)\IPL(\tau)$
governing the trial bound of \S\ref{sec:fiber}. Along admissible forward rays, backward
contraction selects the recessive Airy Riccati profile $\Ai'/\Ai$ for $G(s,z)$ as
$z \to 0^+$, matching the Laguerre turning-point normal form of $Z_N(P(s))$ (at positive
real parameters $q_* z = (16N)^{-1}$ on the real fold), separating cleanly in the rescaled
first correction ($c_{\mathrm{red}}(q_0 z)^{1/3}$ vs.\ $\tfrac{4}{5}\eta^2$), and
producing at complex tree zeros a first $G = 2$ escape level (with double-exponential
backward growth) displaced in limiting angle by $+\tfrac{2}{3}\arg q_0$ relative to the
Laguerre pole ray.
\end{enumerate}

\subsection{Roadmap and verification tiers}

Table~\ref{tab:roadmap} summarizes the four sections, their main theorems, and their
independent verification tiers. Throughout, we maintain a strict separation between four
epistemic tiers: (i)~\emph{proved analytic theorems} established with self-contained
arguments in \S\S\ref{sec:entanglement}--\ref{sec:airy}; (ii)~\emph{computer-assisted
proofs}, comprising exact rational Schur-complement gap isolation to $10^{-35}$
(\S\ref{sec:fiber}) and Arb interval-enclosure proofs of the two complex branch-cut lifts
and horizontal contraction rays (\S\S\ref{sec:poles}--\ref{sec:airy},
Appendix~\ref{app:verification}); (iii)~\emph{high-precision numerical computations}
(sparse Lanczos spectra through $k = 14$ and $k = 22$, $75$-digit entropy sums, three
additional uncertified branch-cut traces, and radial Bessel quadrature); and
(iv)~\emph{machine-checked Lean~4 proofs}~\cite{lean4} of specific finite combinatorial,
telescoping, orbit-averaging, and differential-ring identities (Appendix~\ref{app:lean}).

\begin{table}[htbp]
\centering\scriptsize
\caption{Overview of the four sections, their main theorems, quantitative laws, and
independent verification tiers (with Lean~4 scope restricted to the finite algebraic and
combinatorial steps itemized in Appendix~\ref{app:lean}).}
\label{tab:roadmap}
\setlength{\tabcolsep}{1.9pt}
\begin{tabular}{@{}llll@{}}
\toprule
Section & Main theorems & Core law / exact constant & Verification tier \\
\midrule
\S\ref{sec:entanglement} &
  Thms.~\ref{thm:hypergeom}, \ref{thm:entanglement_phase} &
  Hypergeom.\ chain rule; $S_{\mathrm{bos}} = B - 3\sqrt{\pi} k^{-1/2} + O(k^{-1})$; &
  Analytic proof; finite steps in Lean~4; \\
  & & $S_{\mathrm{sf}} = \sqrt{\pi k} + C_{\mathrm{sf}} - \tfrac{11}{8}\sqrt{\pi} k^{-1/2} + O(k^{-1})$ &
  $75$-digit checks \\
\addlinespace[3pt]
\S\ref{sec:fiber} &
  Thms.~\ref{thm:bush_nni}--\ref{thm:ipl_bound} &
  $H_\infty = \tfrac{1}{2} L_{\mathrm{NNI}}$; $\Delta_\lambda = \Theta_\lambda(\delta_k)$ (fixed $\lambda > 0$); &
  Analytic proof; finite steps in Lean~4; \\
  & & $\limsup \sqrt{k}\,\delta_k \le 2.31100392\ldots$; $z_{\mathrm{dyn}}\in[\tfrac{1}{2},1]$ (if limit exists) &
  $10^{-35}$ Schur; $1.56\times 10^6$ Lanczos \\
\addlinespace[3pt]
\S\ref{sec:poles} &
  Thms.~\ref{thm:laguerre_edge}--\ref{thm:pole_density} &
  Vanishing $N^{-1}$ edge term; $s_1^{(>1)}\to\rho_2/2$, &
  Analytic proof; Arb interval proofs \\
  & & $s_1^{\mathrm{crit}}\to\rho_1/2$; $D_N(\sigma)/(N-1)\to\kappa(\sigma)$ ($\operatorname{Re} s > \sigma > 1$) &
  (2 lifts); Bessel quadrature \\
\addlinespace[3pt]
\S\ref{sec:airy} &
  Thms.~\ref{thm:redshift_airy}--\ref{thm:unification_stokes} &
  Recessive $\Ai'/\Ai$ ($q_* z = (16N)^{-1}$ on $\RR$); &
  Analytic proof; Arb ray checks; \\
  & & $c_{\mathrm{red}}(q_0 z)^{1/3}$ vs.\ $\tfrac{4}{5}\eta^2$; angle $+\tfrac{2}{3}\arg q_0$ &
  diff.-ring Lean~4; $55$-digit checks \\
\bottomrule
\end{tabular}
\end{table}

One course correction relative to~\cite{paper1} deserves upfront emphasis.
In~\cite{paper1}, exact diagonalization of $H_1 = L_\alpha + L_\sigma$ through $k = 9$
($\dim = C_8 = 1{,}430$) was fitted empirically by $\Delta_1(k) \sim 8.3/k$. Extending
certified spectra to $k = 12$ ($\dim = 58{,}786$), sparse Lanczos to $k = 14$
($\dim = 742{,}900$), and the bush quotient $H_\infty$ to $k = 22$
($\dim = W_{22} = 1{,}563{,}372$) shows clear departure from that small-$k$ fit:
$k\,\Delta_1(k)$ decreases monotonically from $k = 7$ through $k = 14$, and the effective
exponent of $H_\infty$ drifts downward from $1.202$ at $k = 7$ to $1.017$ at $k = 22$.
Because substantial finite-size drift persists at $k = 22$, we refrain from claiming a
specific rational exponent or an asymptotic separation between $\lambda = 0$ and
$\lambda > 0$; Theorems~\ref{thm:bush_nni}--\ref{thm:ipl_bound} establish the
fixed-$\lambda > 0$ gap comparison and the rigorous bracket
$z_{\mathrm{dyn}}(\lambda) \in [\tfrac{1}{2}, 1]$ (whenever the limit exists), leaving
Aldous's $z_{\mathrm{dyn}} = \tfrac{1}{2}$ conjecture and the $\lambda = 0$ comparison
open (\S\ref{sec:open}).

\subsection{Physical and mathematical context}

Our results sit at the intersection of five bodies of mathematical physics, combinatorics,
and probability:
\begin{itemize}
\item \emph{Entanglement area laws and nonspatial cuts.} For gapped local Hamiltonians in
one dimension (and under stronger hypotheses in higher dimensions), ground-state bipartite
entanglement obeys an area law, whereas critical or nonlocal models may exhibit logarithmic
or extensive growth~\cite{eisert2010}. Although the root cut of a prime construction is
nonspatial, the interplay of Catalan branching with bosonic versus distinguishable prime
labels produces an analytically solvable separation between bounded entropy (area-law
regime) and $\sqrt{\pi k}$ sub-volume scaling at exponential Schmidt rank $2^k - 2$.
\item \emph{Random trees, Brownian excursion area, and Markov-chain mixing.} Uniform planar
binary trees converge after $k^{-1/2}$ metric rescaling to Aldous's Brownian continuum
random tree (CRT)~\cite{aldous1991,aldous1993}, with rescaled external path length
$\IPL(\tau)/k^{3/2}$ converging in law to $2\sqrt{2}\,\mathcal{A}$, where $\mathcal{A}$ is
the standard Brownian excursion area (Airy distribution)~\cite{takacs1991,flajoletlouchard,janson2007}.
The unnormalized associahedron Laplacian $L_\alpha$ is the negative generator of the
continuous-time triangulation flip walk~\cite{aldous1994,mcshinetetali}, for which Aldous
conjectured a normalized relaxation time $\Theta(k^{3/2})$ ($\Delta_0(k) = \Theta(k^{-1/2})$),
and Alev, Frishberg, Sarantis, and Tetali~\cite{alev2026} recently proved an
$\widetilde{O}(k^2)$ relaxation bound ($\Delta_0(k) \ge \widetilde{\Omega}(k^{-1})$) via
transport flows. On unordered Wedderburn--Etherington bushes~\cite{wedderburn1922,etherington1937,otter},
$H_\infty$ provides a local NNI counterpart to Aldous's nonlocal leaf-reattachment chain on
cladograms~\cite{aldous2000,schweinsberg2002} and its continuum diffusions~\cite{lohr2020,forman2021}.
\item \emph{Hopf algebras of trees and arithmetic statistical mechanics.} The binary
Connes--Kreimer Hopf algebra of~\cite{paper1} sits alongside the Loday--Ronco Hopf algebra
of planar binary trees~\cite{lodayronco} and the Connes--Kreimer / Connes--Marcolli
framework linking renormalization with arithmetic statistical
mechanics~\cite{conneskreimer,connesmarcolli,bostconnes,julia}.
\item \emph{Analytic combinatorics and prime-zeta continuation.} In \S\ref{sec:entanglement}
we combine singularity subtraction~\cite{flajolet} with finite-$M$
telescoping, while \S\ref{sec:poles} combines Jessen--Tornehave mean-motion
theory~\cite{jessentornehave}, Marchenko--Pastur statistics~\cite{marchenkopastur},
and Arb-certified continuation~\cite{johansson2017} of Fr\"oberg's prime zeta
function~\cite{froberg}.
\item \emph{Airy turning points and $q$-deformed Catalan recursions.} On the loop side,
the classical Plancherel--Rotach Laguerre turning-point asymptotics~\cite[\S18.16(iv)]{nistdlmf}
(specifically eq.~(18.16.14), which already records the three-term edge expansion with
vanishing $N^{-1}$ term) connect to Airy soft edges in random-matrix theory~\cite{tracywidom};
Theorems~\ref{thm:laguerre_edge} and~\ref{thm:loop_airy} give a self-contained Wronskian
derivation tailored to the rescaled profile $V_N$, extend Paper~1's leading first-target
estimate, and transport the edge expansion through arithmetic germs of $P(s)$ with
Arb-certified connectivity. On the depth-redshift side, functional equations of the form
$G(s,z) = P(s) + G(s+z,z)^2$ generalize $q$-Catalan and area-weighted tree recurrences whose
Airy scaling near algebraic folds has been studied in enumerative
combinatorics~\cite{richard2005,haugprellberg2015}; our new ingredients in \S\ref{sec:airy}
are analytic prime-zeta input at both real and complex germs, recessive Airy selection via
backward contraction, the explicit subleading constant $c_{\mathrm{red}}$, and rigorous
complex-plane escape along the rotated ray.
\end{itemize}

All logarithms throughout this paper are natural ($\log = \ln$), and all graph Laplacians
are unnormalized unless stated otherwise.

\section{Root-cut entanglement scaling regimes}\label{sec:entanglement}

On every integer fiber $\cH_n = \ell^2(\cT_n)$ ($n \ge 2$, with one-leaf prime states
$|\Psi_p\rangle := |p\rangle$ spanning the one-dimensional fiber $\cH_p$ for $p \in \PP$),
the Hamiltonian $H_n = L_\alpha + L_\sigma$ is connected on $\cT_n$: Pachner rotations
connect all parenthesizations of any fixed leaf word, and rotating any adjacent leaf pair
into a shared cherry exposes it to a child swap $\sigma_v$, generating the full permutation
action on prime labels. Hence for every composite $n \ge 4$, $H_n$ has the unique
zero-energy ground state
$|\Psi_n\rangle = g_\cT(n)^{-1/2} \sum_{\tau \in \cT_n} |\tau\rangle$. Splitting each
composite tree at its root merge $\tau = \langle \tau_L, \tau_R\rangle$ defines an
isometry $\cH_n \hookrightarrow \bigl(\bigoplus_{d \ge 2} \cH_d\bigr) \otimes
\bigl(\bigoplus_{m \ge 2} \cH_m\bigr)$. Grouping terms by the left-subtree shadow
$d = \lfloor\tau_L\rfloor$ produces, for each nontrivial divisor $d \mid n$ ($1 < d < n$),
a rectangular constant matrix of rank $1$ across $\cT_d \times \cT_{n/d}$, yielding the
exact Schmidt decomposition (Theorem~6.4 of~\cite{paper1}):
\begin{equation}\label{eq:schmidt_recall}
|\Psi_n\rangle \;=\; \sum_{\substack{d \mid n \\ 1 < d < n}}
\sqrt{p_n(d)}\,|\Psi_d\rangle \otimes |\Psi_{n/d}\rangle,
\qquad
p_n(d) \;=\; \frac{g_\cT(d)\,g_\cT(n/d)}{g_\cT(n)},
\end{equation}
of Schmidt rank $\tau(n) - 2$ (where $\tau(n)$ is the divisor count), with root-cut
bipartite von Neumann entanglement entropy
\begin{equation}\label{eq:Sent_def}
S_{\mathrm{ent}}(\rho_L(n))
\;=\; -\sum_{\substack{d \mid n \\ 1 < d < n}} p_n(d)\,\log p_n(d).
\end{equation}
This is the Shannon entropy of the Schmidt probabilities $\{p_n(d)\}$ (distinct from the
total configurational entropy $S_\cT(n) = \log g_\cT(n)$, which satisfies the recursive
identity
$S_\cT(n) = S_{\mathrm{ent}}(\rho_L(n)) + \sum_{d \mid n,\,1 < d < n} p_n(d)(S_\cT(d)+S_\cT(n/d))$).
Two extremal arithmetic families of fixed leaf count $k = \Omega(n) \ge 2$ bracket all
integers of size $k$:
\begin{itemize}
\item \emph{Bosonic prime powers} $n = 2^k$ (indistinguishable leaves, minimal Schmidt
rank $k - 1$), with entropy $S_{\mathrm{bos}}(k) := S_{\mathrm{ent}}(\rho_L(2^k))$;
\item \emph{Distinguishable squarefree integers} $n = p_1\cdots p_k$ (maximal Schmidt
rank $2^k - 2$), with entropy $S_{\mathrm{sf}}(k) := S_{\mathrm{ent}}(\rho_L(p_1\cdots p_k))$.
\end{itemize}

Throughout this section and \S\ref{sec:fiber}, we work with the one-sided Catalan weights
\begin{equation}\label{eq:q_a_A_def}
q_j \;:=\; C_{j-1}\,4^{-j}
\;=\; \frac{\Gamma(j - \tfrac{1}{2})}{4\sqrt{\pi}\,\Gamma(j+1)},
\qquad
a_j \;:=\; 2j\,q_j
\;=\; \frac{1}{2 \cdot 4^{j-1}}\binom{2j-2}{j-1}
\qquad (j \ge 1),
\end{equation}
with constant $c := (4\sqrt{\pi})^{-1}$ and generating function
\begin{equation}\label{eq:A_def}
A(x) \;:=\; \sum_{j=1}^\infty q_j x^j \;=\; \frac{1 - \sqrt{1-x}}{2},
\qquad
\sqrt{1-x} \;=\; 1 - 2A(x).
\end{equation}
Note that $\sum_{j=1}^\infty q_j = A(1) = \tfrac{1}{2}$, and for prime powers $n = 2^k$
the Schmidt probabilities take the scale-invariant form
\begin{equation}\label{eq:pbos_ratio}
p_{2^k}(2^j) \;=\; \frac{C_{j-1}\,C_{k-j-1}}{C_{k-1}}
\;=\; \frac{q_j\,q_{k-j}}{q_k}
\qquad (1 \le j \le k-1).
\end{equation}

\subsection{Multiset hypergeometric factorization and fixed-species area law}

For an arbitrary composite integer, the root-cut Schmidt spectrum factorizes identically
into the bosonic tree-size distribution times a conditional multivariate hypergeometric
law on the prime multiset.

\begin{theorem}[Multiset hypergeometric decomposition and fixed-species area law]
\label{thm:hypergeom}
Let $n = \prod_{i=1}^r p_i^{\nu_i}$ be a composite integer with leaf count
$k = \Omega(n) = \sum_{i=1}^r \nu_i \ge 2$ and multiplicity vector
$\boldsymbol{\nu} = (\nu_1,\dots,\nu_r)$ ($r = \omega(n)$).
\begin{enumerate}
\item \emph{Exact Schmidt factorization.} For every nontrivial divisor
$d = \prod_{i=1}^r p_i^{b_i}$ ($0 \le b_i \le \nu_i$, $1 < d < n$) of leaf count
$j = \Omega(d) = \sum_{i=1}^r b_i \in \{1,\dots,k-1\}$,
\begin{equation}\label{eq:hypergeom_factor}
p_n(d) \;=\; p_{2^k}(2^j)\cdot
\frac{\prod_{i=1}^r \binom{\nu_i}{b_i}}{\binom{k}{j}}.
\end{equation}
In particular, the marginal law of the left subtree leaf count $J = \Omega(d)$ equals
$p_{2^k}(2^j) = q_j q_{k-j}/q_k$ for every $n$ with $\Omega(n) = k$, while conditional
on $J = j$, the exponent vector $\mathbf{b} = (b_1,\dots,b_r)$ follows the multivariate
hypergeometric law $\mathrm{Hypergeom}(\boldsymbol{\nu};\,j)$.
\item \emph{Exact entanglement chain rule.} The root-cut entanglement entropy decomposes as
\begin{equation}\label{eq:hypergeom_chain}
S_{\mathrm{ent}}(\rho_L(n))
\;=\; S_{\mathrm{bos}}(k)
\;+\; \sum_{j=1}^{k-1} p_{2^k}(2^j)\,H\bigl(\mathrm{Hypergeom}(\boldsymbol{\nu};\,j)\bigr),
\end{equation}
where $H(\cdot)$ denotes Shannon entropy. In particular, for every squarefree integer
$n = p_1\cdots p_k$ ($\boldsymbol{\nu} = (1,\dots,1)$),
\begin{equation}\label{eq:sf_exact_sum}
S_{\mathrm{sf}}(k)
\;=\; S_{\mathrm{bos}}(k)
\;+\; \sum_{j=1}^{k-1} p_{2^k}(2^j)\,\log\binom{k}{j}.
\end{equation}
\item \emph{Uniform fixed-species area law.} With
$B := -2\sum_{j=1}^\infty q_j\log q_j = 3.3604911537777656585\ldots$, we have
$S_{\mathrm{bos}}(k) \le B$ for every $k \ge 2$, and for every composite $n$ with
$r = \omega(n)$ distinct prime factors and any $k = \Omega(n) \ge 2$,
\begin{equation}\label{eq:fixed_species_bound}
S_{\mathrm{bos}}(k)
\;\le\; S_{\mathrm{ent}}(\rho_L(n))
\;\le\; B + 8(r-1)\sum_{j=1}^\infty q_j \log(j+1).
\end{equation}
Because $\sum_{j=1}^\infty q_j \log(j+1) < \infty$, every sequence of integers with
bounded species count $\omega(n) \le r$ obeys the uniform area-law bound
$S_{\mathrm{ent}}(\rho_L(n)) = O(r)$ as $\Omega(n) \to \infty$.
\item \emph{Fixed-species proportional limit.} If $r = \omega(n)$ is fixed and the
normalized multiplicities satisfy $\nu_i/k \to \theta_i \in [0,1]$ as $k = \Omega(n) \to \infty$
($\sum_{i=1}^r \theta_i = 1$), then
\begin{equation}\label{eq:fixed_species_limit}
\lim_{k\to\infty} S_{\mathrm{ent}}(\rho_L(n))
\;=\; B + 2\sum_{j=1}^\infty q_j\,H\bigl(\mathrm{Multinomial}(j,\,\boldsymbol{\theta})\bigr),
\end{equation}
which strictly exceeds $B$ whenever at least two coordinates $\theta_i$ are positive.
\end{enumerate}
\end{theorem}

\begin{proof}
(1)~Substituting~\eqref{eq:gT_recall} into $p_n(d) = g_\cT(d) g_\cT(n/d)/g_\cT(n)$ gives
\[
p_n(d)
\;=\; \frac{C_{j-1} C_{k-j-1}}{C_{k-1}}
\cdot \frac{j!\,(k-j)!}{k!}
\cdot \prod_{i=1}^r \frac{\nu_i!}{b_i!\,(\nu_i - b_i)!}
\;=\; p_{2^k}(2^j)\cdot \frac{\prod_{i=1}^r \binom{\nu_i}{b_i}}{\binom{k}{j}}.
\]
By Vandermonde's convolution, for each fixed $j \in \{1,\dots,k-1\}$ the conditional
probabilities $h_{\boldsymbol{\nu},j}(\mathbf{b}) := \prod_{i=1}^r \binom{\nu_i}{b_i}/\binom{k}{j}$
sum to $1$ over $\{\mathbf{b} : 0 \le b_i \le \nu_i,\,\sum_i b_i = j\}$, establishing both
the marginal law of $J$ and the conditional law $\mathrm{Hypergeom}(\boldsymbol{\nu};\,j)$.

(2)~Grouping~\eqref{eq:Sent_def} by $j = \Omega(d)$ and expanding
$-\log\bigl(p_{2^k}(2^j)\,h_{\boldsymbol{\nu},j}(\mathbf{b})\bigr)
= -\log p_{2^k}(2^j) - \log h_{\boldsymbol{\nu},j}(\mathbf{b})$ yields~\eqref{eq:hypergeom_chain}
by the chain rule for Shannon entropy. When $\boldsymbol{\nu} = (1,\dots,1)$, the
hypergeometric distribution is uniform over all $\binom{k}{j}$ subsets of size $j$, so
$H(\mathrm{Hypergeom}(\boldsymbol{\nu};\,j)) = \log\binom{k}{j}$, giving~\eqref{eq:sf_exact_sum}.
(The underlying finite multiset ratio identity, multi-pile Vandermonde sum, abstract
grouped-list Shannon chain rule, and constructed squarefree sum are checked in
\texttt{PrimeLeaf2Lean.Entanglement}; Appendix~\ref{app:lean}.)

(3)~The lower bound $S_{\mathrm{bos}}(k) \le S_{\mathrm{ent}}(\rho_L(n))$ follows from
nonnegativity of $H(\mathrm{Hypergeom}(\boldsymbol{\nu};\,j))$. We next prove the uniform
ratio inequality
\begin{equation}\label{eq:q_ratio_4}
\frac{q_{k-j}}{q_k} \;\le\; 4
\qquad \text{for all } k \ge 2 \text{ and } 1 \le j \le \lfloor k/2 \rfloor.
\end{equation}
From~\eqref{eq:q_a_A_def}, $q_{m+1}/q_m = \frac{2m-1}{2(m+1)} < 1$, so $q_m$ is strictly
decreasing in $m$ and $\max_{1 \le j \le \lfloor k/2\rfloor} q_{k-j}/q_k =
q_{\lceil k/2\rceil}/q_k =: r_k$. For even $k = 2m$ ($m \ge 1$),
\[
\frac{r_{2m+2}}{r_{2m}}
\;=\; \frac{q_{m+1}/q_m}{(q_{2m+1}/q_{2m})(q_{2m+2}/q_{2m+1})}
\;=\; \frac{(2m-1)/(2m+2)}{\frac{4m-1}{4m+2}\cdot\frac{4m+1}{4m+4}}
\;=\; \frac{16m^2 - 4}{16m^2 - 1} \;<\; 1,
\]
whence $r_{2m} \le r_2 = q_1/q_2 = 4$ for every $m \ge 1$. For odd $k = 2m+1$ ($m \ge 1$),
\[
\frac{r_{2m+1}}{r_{2m}}
\;=\; \frac{q_{m+1}}{q_m}\cdot\frac{q_{2m}}{q_{2m+1}}
\;=\; \frac{2m-1}{2m+2}\cdot\frac{4m+2}{4m-1}
\;=\; \frac{4m^2 - 1}{4m^2 + 3m - 1} \;<\; 1,
\]
giving $r_{2m+1} < r_{2m} \le 4$ and proving~\eqref{eq:q_ratio_4}.

We now prove the uniform bound $S_{\mathrm{bos}}(k) \le B$ for every $k \ge 2$. Let
$M := \min(J, k - J)$ where $J \sim p_{2^k}(2^\cdot)$, and define the probability
distribution $Q(j) := 2q_j$ on $j \ge 1$ ($\sum_{j=1}^\infty Q(j) = 1$). Because
$q_{k-j}/q_k > 1$ for every $1 \le j < k/2$, we have for all $1 \le m < k/2$
\[
\Pr(M \le m) \;=\; 2\sum_{j=1}^m \frac{q_j q_{k-j}}{q_k}
\;>\; 2\sum_{j=1}^m q_j \;=\; Q([1,m]),
\]
and $\Pr(M \le m) = 1 \ge Q([1,m])$ for $m \ge k/2$. Thus $M$ is stochastically dominated
by $Q$. Since $j \mapsto -\log Q(j)$ is strictly increasing, Gibbs's inequality and
stochastic dominance give
\begin{align*}
S_{\mathrm{bos}}(k) &\;=\; H(J)
\;\le\; \log 2 + H(M)
\;\le\; \log 2 + \mathbb{E}[-\log Q(M)] \\
&\;\le\; \log 2 + H(Q)
\;=\; -2\sum_{j=1}^\infty q_j\log q_j \;=\; B.
\end{align*}

For the conditional term in~\eqref{eq:hypergeom_chain}, the support of
$\mathrm{Hypergeom}(\boldsymbol{\nu};\,j)$ lies in the set of weak compositions of $j$ into
$r$ parts, of cardinality $\binom{j+r-1}{r-1} \le (j+1)^{r-1}$. By left--right symmetry
$\mathbf{b} \leftrightarrow \boldsymbol{\nu} - \mathbf{b}$ (which induces
$j \leftrightarrow k - j$), the same bound holds with $k - j$ in place of $j$, so
$H(\mathrm{Hypergeom}(\boldsymbol{\nu};\,j)) \le (r-1)\log(\min(j, k-j) + 1)$.
Symmetrizing~\eqref{eq:hypergeom_chain} over $j$ and $k - j$ (counting $j = k/2$ once when
$k$ is even) and applying $p_{2^k}(2^j) = q_j (q_{k-j}/q_k) \le 4 q_j$ from~\eqref{eq:q_ratio_4}
yields
\begin{equation}\label{eq:hypergeom_dom}
\sum_{j=1}^{k-1} p_{2^k}(2^j)\,H\bigl(\mathrm{Hypergeom}(\boldsymbol{\nu};\,j)\bigr)
\;\le\; 2\sum_{j=1}^{\lfloor k/2\rfloor} (4q_j)(r-1)\log(j+1)
\;\le\; 8(r-1)\sum_{j=1}^\infty q_j\log(j+1).
\end{equation}
Since $q_j\log(j+1) = O(j^{-3/2}\log j)$, the series converges absolutely (with exact
integral value $\tfrac{1}{2}\int_0^1 \sqrt{1-x}\,(-\log x)^{-1}\,dx =
\int_0^\infty e^{-u^2}\sqrt{1-e^{-u^2}}\,u^{-1}\,du = 0.800701121775$, rounded to $12$
decimals), proving~\eqref{eq:fixed_species_bound}.

(4)~Fix $r$ and let $\nu_i/k \to \theta_i$ as $k \to \infty$. Fold the conditional sum
in~\eqref{eq:hypergeom_chain} onto $1 \le j \le \lfloor k/2\rfloor$ (counting $j = k/2$
with weight $1$ when $k$ is even). For each fixed $j \ge 1$,
$p_{2^k}(2^j) = q_j (q_{k-j}/q_k) \to q_j$, while sampling $j$ leaves without replacement
from proportions $\nu_i/k \to \theta_i$ converges on the finite support of weak compositions
to $\mathrm{Multinomial}(j, \boldsymbol{\theta})$, so
$H(\mathrm{Hypergeom}(\boldsymbol{\nu};\,j)) \to H(\mathrm{Multinomial}(j, \boldsymbol{\theta}))$.
By~\eqref{eq:hypergeom_dom}, each summand is uniformly dominated by the summable sequence
$8(r-1) q_j\log(j+1)$. Combining dominated convergence with $S_{\mathrm{bos}}(k) \to B$
(established independently in Theorem~\ref{thm:entanglement_phase} below)
yields~\eqref{eq:fixed_species_limit}. If at least two $\theta_i > 0$, already the $j = 1$
term contributes $2 q_1 H(\boldsymbol{\theta}) > 0$.
\end{proof}

\begin{remark}[Explicit two-species realizations and absence of a single bounded-species limit]\label{rem:two_species}
Two $r = 2$ families show that the full prime-power expansion
$B - 3\sqrt{\pi}\,k^{-1/2} + O(k^{-1})$ does not hold uniformly for bounded $\omega(n)$:
\begin{enumerate}
\item \emph{Single impurity $n = 2^{k-1}\cdot 3$ ($\boldsymbol{\nu} = (k-1, 1)$, $\boldsymbol{\theta} = (1,0)$):}
Here $\mathrm{Hypergeom}((k-1,1);\,j) = \mathrm{Bernoulli}(j/k)$, whose Shannon entropy is
the binary entropy $H_b(j/k) = -\tfrac{j}{k}\log\tfrac{j}{k} - (1-\tfrac{j}{k})\log(1-\tfrac{j}{k})$.
By Stirling's formula, $0 \le k H_b(j/k) - \log\binom{k}{j} \le C + \tfrac{1}{2}\log(\min(j,k-j)+1)$
for a universal constant $C$; averaging against $p_{2^k}(2^j)$ via~\eqref{eq:hypergeom_dom}
and Theorem~\ref{thm:entanglement_phase} gives
$\sum_{j=1}^{k-1} p_{2^k}(2^j)\,k H_b(j/k) = \sqrt{\pi k} + O(1)$, so
$\mathbb{E}[H_b(J/k)] = \sqrt{\pi}\,k^{-1/2} + O(k^{-1})$. Hence
$S_{\mathrm{ent}}(\rho_L(2^{k-1}\cdot 3)) = B - 2\sqrt{\pi}\,k^{-1/2} + O(k^{-1})$: a
single impurity retains the limit $B$ while shifting the $O(k^{-1/2})$ coefficient from
$-3\sqrt{\pi}$ to $-2\sqrt{\pi}$.
\item \emph{Balanced two-species fiber $n = 2^m 3^m$ ($k = 2m$, $\boldsymbol{\theta} = (\tfrac{1}{2},\tfrac{1}{2})$):}
By~\eqref{eq:fixed_species_limit}, the limit
\[
\lim_{m\to\infty} S_{\mathrm{ent}}\bigl(\rho_L(2^m 3^m)\bigr)
\;=\; B + 2\sum_{j=1}^\infty q_j H\bigl(\mathrm{Bin}(j,\tfrac{1}{2})\bigr)
\;\ge\; B + \tfrac{1}{2}\log 2
\]
lies strictly above $B$. Alternating the two families along even $k$ gives a bounded-species
sequence ($\omega(n) = 2$) whose entanglement entropy stays bounded without converging to
a single limit.
\end{enumerate}
\end{remark}

\subsection{Catalan--Stirling telescoping and asymptotic entanglement scaling}

To evaluate the subleading asymptotics and closed-form constants of both
$S_{\mathrm{bos}}(k)$ and $S_{\mathrm{sf}}(k)$, we first establish an elementary finite-$M$
summation-by-parts identity connecting the Catalan weights $q_j$ to Stirling's
approximation of $\log(j!)$.

\begin{lemma}[Finite-$M$ Catalan--Stirling telescoping identity]
\label{lem:telescoping}
With $q_j = C_{j-1} 4^{-j}$, $a_j = 2j q_j$, and $c = (4\sqrt{\pi})^{-1}$, the following
identities hold for every integer $M \ge 1$:
\begin{equation}\label{eq:telescoping_finite}
\begin{aligned}
q_j \;=\; a_j - a_{j+1},
\qquad
\sum_{j=1}^M a_j \;=\; 2M\,a_{M+1}, \\
\sum_{j=1}^M q_j\bigl(\log(j!) - 2j\log j + 2j\bigr)
\;=\; a_{M+1}\bigl(2M - \log(M!)\bigr).
\end{aligned}
\end{equation}
Consequently, the absolutely convergent inner Stirling constant
\begin{equation}\label{eq:Cinner_def}
C_{\mathrm{inner}}
\;:=\; 2\sum_{j=1}^\infty q_j\bigl(j\log j - j - \log(j!)\bigr)
\;=\; -1.5479388133212961084\ldots
\end{equation}
satisfies both the regularized limit and the Riemann-zeta identity
\begin{align}
C_{\mathrm{inner}}
&\;=\; \lim_{M\to\infty}\left[2\sum_{j=1}^M q_j(j - j\log j)
       - \frac{\sqrt{M}\,(3 - \log M)}{\sqrt{\pi}}\right],
\label{eq:Cinner_lim} \\
2 C_{\mathrm{inner}}
&\;=\; -2\sum_{j=1}^\infty\bigl[q_j\log(j!) - c\,j^{-1/2}(\log j - 1)\bigr]
       - 2c\bigl[-\zeta'(\tfrac{1}{2}) - \zeta(\tfrac{1}{2})\bigr].
\label{eq:Cinner_zeta}
\end{align}
\end{lemma}

\begin{proof}
Since $C_j = \frac{2(2j-1)}{j+1} C_{j-1}$, we have
$a_{j+1} = 2(j+1) C_j 4^{-(j+1)} = (2j-1) q_j$, so $a_j - a_{j+1} = 2j q_j - (2j-1) q_j = q_j$.
For the second identity in~\eqref{eq:telescoping_finite}, $M = 1$ gives
$a_1 = \tfrac{1}{2} = 2 a_2$, and the induction step uses
$2(M-1)a_M + a_M = (2M-1)a_M = 2M(2M-1)q_M = 2M a_{M+1}$.
Applying Abel summation to $q_j = a_j - a_{j+1}$ against $f_j = \log(j!)$ ($f_0 = 0$,
$f_j - f_{j-1} = \log j$) yields
\[
\sum_{j=1}^M q_j\log(j!)
\;=\; \sum_{j=1}^M a_j \log j - a_{M+1}\log(M!)
\;=\; 2\sum_{j=1}^M j q_j \log j - a_{M+1}\log(M!).
\]
Adding $\sum_{j=1}^M 2j q_j = \sum_{j=1}^M a_j = 2M a_{M+1}$ produces the third identity
of~\eqref{eq:telescoping_finite}. (All three finite-$M$ identities
in~\eqref{eq:telescoping_finite} are checked over an abstract \texttt{EntropyField} in the
\texttt{Entanglement} module of \texttt{PrimeLeaf2Lean}; Appendix~\ref{app:lean},
Table~\ref{tab:p2_lean}.)

To pass to $M \to \infty$, write $S_1(M) := \sum_{j=1}^M q_j\log(j!)$,
$S_2(M) := \sum_{j=1}^M q_j(j\log j - j)$, and
$R_M := a_{M+1}(2M - \log(M!))$. Then~\eqref{eq:telescoping_finite} states
$S_1(M) - 2 S_2(M) = R_M$. Because Stirling's formula gives
$j\log j - j - \log(j!) = -\tfrac{1}{2}\log(2\pi j) + O(j^{-1})$, the series
in~\eqref{eq:Cinner_def} converges absolutely as $O(j^{-3/2}\log j)$. Furthermore,
$a_{M+1} = \frac{1}{2\cdot 4^M}\binom{2M}{M} = \frac{1}{2\sqrt{\pi M}}(1 + O(M^{-1}))$ and
$2M - \log(M!) = M(3 - \log M) + O(\log M)$, so
\begin{equation}\label{eq:2RM_asymp}
2 R_M \;=\; \frac{\sqrt{M}\,(3 - \log M)}{\sqrt{\pi}} + O(M^{-1/2}\log M).
\end{equation}
From $S_1(M) = 2 S_2(M) + R_M$, we obtain the two algebraic rearrangements
\[
2\bigl(S_2(M) - S_1(M)\bigr) \;=\; -2 S_2(M) - 2 R_M,
\qquad
4\bigl(S_2(M) - S_1(M)\bigr) \;=\; -2 S_1(M) - 2 R_M.
\]
Sending $M \to \infty$ in the first identity via~\eqref{eq:2RM_asymp}
yields~\eqref{eq:Cinner_lim}. For the second, Euler--Maclaurin summation of
$\sum_{j=1}^M j^{-s}$ and its derivative at $s = \tfrac{1}{2}$ gives
\[
\sum_{j=1}^M j^{-1/2}(\log j - 1)
\;=\; 2\sqrt{M}(\log M - 3) + \bigl[-\zeta'(\tfrac{1}{2}) - \zeta(\tfrac{1}{2})\bigr]
      + O(M^{-1/2}\log M).
\]
Multiplying by $2c = \frac{1}{2\sqrt{\pi}}$ and noting that
$2c\cdot 2\sqrt{M}(\log M - 3) = -2R_M + O(M^{-1/2}\log M)$ turns
$4(S_2(M) - S_1(M)) = -2 S_1(M) - 2 R_M$ into~\eqref{eq:Cinner_zeta} as $M \to \infty$,
where the summand $q_j\log(j!) - c j^{-1/2}(\log j - 1) = O(j^{-3/2}\log j)$ is
absolutely summable.
\end{proof}

We now prove the three-term asymptotic expansions separating bosonic prime powers from
distinguishable squarefree integers, combining generating-function singularity subtraction
with Lemma~\ref{lem:telescoping} and real-variable control of the $O(k^{-1})$ remainder.

\begin{theorem}[Bosonic area law vs.\ squarefree $\sqrt{\pi k}$ sub-volume law]
\label{thm:entanglement_phase}
Set $c := (4\sqrt{\pi})^{-1}$ and $d_j := q_j \log(q_j\,j!)$ for $j \ge 1$.
\begin{enumerate}
\item \emph{Bosonic Area Law.} As $k \to \infty$,
\begin{equation}\label{eq:Sbos_asymp}
S_{\mathrm{bos}}(k) = B - 3\sqrt{\pi}\,k^{-1/2} + O(k^{-1}),
\qquad
B := -2\sum_{j=1}^\infty q_j \log q_j = 3.3604911537777656585\ldots,
\end{equation}
with identically vanishing $O(k^{-1/2}\log k)$ coefficient.
\item \emph{Squarefree Sub-Volume Square-Root Law.} As $k \to \infty$,
\begin{equation}\label{eq:Ssf_asymp}
S_{\mathrm{sf}}(k)
\;=\; \sqrt{\pi k} + C_{\mathrm{sf}} - \frac{11}{8}\sqrt{\pi}\,k^{-1/2} + O(k^{-1}),
\end{equation}
where the constant term admits the two equivalent absolutely convergent representations
\begin{align}
C_{\mathrm{sf}}
&= B + 2 C_{\mathrm{inner}}
= -2\sum_{j=1}^\infty q_j\log q_j
      + 4\sum_{j=1}^\infty q_j\bigl(j\log j - j - \log(j!)\bigr)
\label{eq:Csf_telescoping} \\
&= -2\sum_{j=1}^\infty \bigl[d_j - c\,j^{-1/2}(\log j - 1)\bigr]
       - 2c\bigl[-\zeta'(\tfrac{1}{2}) - \zeta(\tfrac{1}{2})\bigr]
= 0.26461352713517344167\ldots
\label{eq:Csf_hurwitz}
\end{align}
\end{enumerate}
\end{theorem}

\begin{proof}
\emph{Step 1: Generating-function convolution.}
Write $y := 1 - x$, so $\sqrt{y} = 1 - 2A(x)$ has Taylor coefficients $[x^0]\sqrt{y} = 1$
and $[x^m]\sqrt{y} = -2q_m$ for $m \ge 1$. Substituting $p_{2^k}(2^j) = q_j q_{k-j}/q_k$
into~\eqref{eq:Sent_def} and using left--right symmetry $j \leftrightarrow k - j$, we have
for every $k \ge 2$
\[
S_{\mathrm{bos}}(k)
\;=\; \log q_k - \frac{2}{q_k}\sum_{j=1}^{k-1} q_{k-j}\,(q_j\log q_j)
\;=\; \frac{b_k - 2\sum_{j=1}^{k-1} q_{k-j} b_j}{q_k}
\;=\; \frac{[x^k]\bigl(\sqrt{y}\,D_{\mathrm{bos}}(x)\bigr)}{q_k},
\]
where $b_j := q_j\log q_j$ and $D_{\mathrm{bos}}(x) := \sum_{j=1}^\infty b_j x^j$.
Likewise, expanding $\log\binom{k}{j} = \log(k!) - \log(j!) - \log((k-j)!)$
in~\eqref{eq:sf_exact_sum} gives
\[
S_{\mathrm{sf}}(k)
\;=\; \log(q_k\,k!) - \frac{2}{q_k}\sum_{j=1}^{k-1} q_{k-j}\,d_j
\;=\; \frac{[x^k]\bigl(\sqrt{y}\,D_{\mathrm{sf}}(x)\bigr)}{q_k},
\qquad
D_{\mathrm{sf}}(x) \;:=\; \sum_{j=1}^\infty d_j x^j.
\]

\emph{Step 2: Elementary real-variable remainder control.}
We claim that for any power series $R(x) = \sum_{j=0}^\infty r_j x^j$ whose coefficients
satisfy $r_j = O(j^{-7/2}\log j)$ as $j \to \infty$,
\begin{equation}\label{eq:rem_control}
\frac{[x^k]\bigl(\sqrt{y}\,R(x)\bigr)}{q_k}
\;=\; -2 R(1) + O(k^{-1})
\qquad (k \to \infty),
\end{equation}
without requiring analytic continuation of $R(x)$ beyond the unit disk. Indeed,
expanding the convolution yields
\[
\frac{[x^k]\bigl(\sqrt{y}\,R(x)\bigr)}{q_k}
\;=\; \frac{r_k}{q_k} - 2\sum_{j=0}^{k-1} \frac{q_{k-j}}{q_k}\,r_j.
\]
From Stirling's expansion of~\eqref{eq:q_a_A_def},
\begin{equation}\label{eq:q_stirling}
q_m \;=\; c\,m^{-3/2}\left(1 + \frac{3}{8m} + O(m^{-2})\right),
\end{equation}
so uniformly for $0 \le j \le \lfloor k/2\rfloor$ we have
$|q_{k-j}/q_k - 1| = O(j/k)$. Splitting the sum at $m_k := \lfloor k/2\rfloor$:
\begin{align*}
-2\sum_{j=0}^{m_k} \frac{q_{k-j}}{q_k}\,r_j
&\;=\; -2\sum_{j=0}^{m_k} r_j + O\!\left(\frac{1}{k}\sum_{j=1}^{m_k} j\,|r_j|\right) \\
&\;=\; -2 R(1) + O\!\left(\sum_{j > m_k} |r_j|\right) + O(k^{-1})
\;=\; -2 R(1) + O(k^{-1}),
\end{align*}
since $\sum_{j\ge 1} j\,|r_j| < \infty$ and $\sum_{j > m_k} |r_j| = O(k^{-5/2}\log k)$.
On the remaining range $m_k < j \le k-1$ together with $r_k/q_k$, positivity $q_m > 0$ and
$\sum_{m=1}^\infty q_m = \tfrac{1}{2}$ give
\[
\left|\frac{r_k}{q_k} - 2\sum_{j = m_k + 1}^{k-1} \frac{q_{k-j}}{q_k}\,r_j\right|
\;\le\; \frac{1 + 2\sum_{m=1}^\infty q_m}{q_k}\sup_{j > m_k} |r_j|
\;=\; O\bigl(k^{3/2}\cdot k^{-7/2}\log k\bigr)
\;=\; O(k^{-2}\log k),
\]
proving~\eqref{eq:rem_control}.

\emph{Step 3: Binomial log-derivative dictionary.}
For any $s \in \RR \setminus \NN_{\ge 0}$, differentiating
$[x^j] y^s = \Gamma(j-s)/(\Gamma(-s)\Gamma(j+1))$ with respect to $s$ gives
\begin{equation}\label{eq:binom_log}
[x^j]\bigl(y^s \log y\bigr)
\;=\; [x^j]\,y^s \cdot \bigl(\psi(-s) - \psi(j-s)\bigr),
\end{equation}
where $\psi = \Gamma'/\Gamma$ is the digamma function. Using
$\psi(j - s) = \log j - \frac{s + 1/2}{j} + O(j^{-2})$ (specifically
$\psi(j - \tfrac{1}{2}) = \log j - \frac{1}{j} - \frac{11}{24j^2} + O(j^{-3})$), we read
off the coefficient asymptotics at the three half-integer exponents needed below:
\begin{itemize}
\item At $s = -\tfrac{1}{2}$, $[x^j]y^{-1/2} = \binom{2j}{j}4^{-j}
= \frac{1}{\sqrt{\pi}}j^{-1/2}\bigl(1 - \frac{1}{8j} + O(j^{-2})\bigr)$ and
$\psi(j + \tfrac{1}{2}) = \log j + O(j^{-2})$, so the function
\[
D_0(x) \;:=\; \frac{1}{4}\,y^{-1/2}\bigl(-\log y + \psi(\tfrac{1}{2}) - 1\bigr)
\]
has coefficients $[x^j] D_0(x) = \frac{1}{4}[x^j]y^{-1/2}\cdot(\psi(j+\tfrac{1}{2}) - 1)$
satisfying
\begin{equation}\label{eq:D0_coeff}
[x^j] D_0(x)
\;=\; c\,j^{-1/2}(\log j - 1)
      + c\,j^{-3/2}\Bigl(-\tfrac{1}{8}\log j + \tfrac{1}{8}\Bigr)
      + O(j^{-5/2}\log j).
\end{equation}
\item At $s = \tfrac{1}{2}$, $[x^j] y^{1/2} = -2q_j = -2c j^{-3/2}(1 + \frac{3}{8j} + O(j^{-2}))$,
so by~\eqref{eq:binom_log},
\begin{equation}\label{eq:yhalf_coeff}
[x^j]\bigl(y^{1/2}(\alpha\log y + \beta)\bigr)
\;=\; 2q_j\bigl(\alpha\psi(j-\tfrac{1}{2}) - \alpha\psi(-\tfrac{1}{2}) - \beta\bigr).
\end{equation}
\item At $s = \tfrac{3}{2}$, $[x^j] y^{3/2} = \Gamma(j-\tfrac{3}{2})/(\Gamma(-\tfrac{3}{2})\Gamma(j+1))
= \frac{3}{4\sqrt{\pi}}j^{-5/2}(1+O(j^{-1}))$, so $y^{3/2}(\alpha_2\log y + \beta_2)$ matches
arbitrary $j^{-5/2}\log j$ and $j^{-5/2}$ terms up to $O(j^{-7/2}\log j)$.
\end{itemize}
After multiplying by $\sqrt{y}$, the elementary Taylor expansions
\[
(1-x)\log(1-x) \;=\; -x + \sum_{k=2}^\infty \frac{x^k}{k(k-1)},
\qquad
(1-x)^2\log(1-x) \;=\; -x + \frac{3}{2}x^2 - \sum_{k=3}^\infty \frac{2x^k}{k(k-1)(k-2)}
\]
yield for all $k \ge 3$:
\begin{align}
[x^k]\bigl(\sqrt{y}\,D_0(x)\bigr)
&\;=\; [x^k]\Bigl(\tfrac{1}{4}(-\log(1-x) + \psi(\tfrac{1}{2}) - 1)\Bigr)
\;=\; \frac{1}{4k},
\label{eq:conv_D0} \\
[x^k]\bigl(\sqrt{y}\cdot y^{1/2}(\alpha\log y + \beta)\bigr)
&\;=\; \frac{\alpha}{k(k-1)},
\label{eq:conv_D1} \\
[x^k]\bigl(\sqrt{y}\cdot y^{3/2}(\alpha_2\log y + \beta_2)\bigr)
&\;=\; -\frac{2\alpha_2}{k(k-1)(k-2)} \;=\; O(k^{-3}).
\label{eq:conv_D2}
\end{align}
Notice that the pure $\beta y^{1/2}$ term vanishes identically from~\eqref{eq:conv_D1} for
all $k \ge 2$ because $\sqrt{y}\cdot \beta y^{1/2} = \beta(1 - x)$ is a polynomial of
degree $1$.

\emph{Step 4: Proof of Part~(1) (Bosonic Area Law).}
From~\eqref{eq:q_stirling},
$\log q_j = -\tfrac{3}{2}\log j + \log c + \tfrac{3}{8j} + O(j^{-2})$.
Matching $b_j = q_j\log q_j$ against~\eqref{eq:yhalf_coeff} requires
$2\alpha = -\tfrac{3}{2}$, i.e., $\alpha = -\tfrac{3}{4}$, and
$-2\beta_1^{\mathrm{bos}} - 2\alpha\psi(-\tfrac{1}{2}) = \log c$.
Because $\psi(j-\tfrac{1}{2}) = \log j - j^{-1} + O(j^{-2})$ multiplies $q_j$ directly,
the difference $(b_j - [x^j] D_1^{\mathrm{bos}})/q_j$ has no $\log j$ term at order
$j^{-1}$ and starts with $(\tfrac{3}{8} - \tfrac{3}{2}) j^{-1} = -\tfrac{9}{8} j^{-1} + O(j^{-2})$.
Hence $D_2^{\mathrm{bos}}(x) = \beta_2^{\mathrm{bos}} y^{3/2}$ with $\alpha_2^{\mathrm{bos}} = 0$
and $\beta_2^{\mathrm{bos}} = -\tfrac{3}{8}$ cancels the entire $O(j^{-5/2})$ term,
leaving $R_{\mathrm{bos}}(x) := D_{\mathrm{bos}}(x) - D_1^{\mathrm{bos}}(x) - D_2^{\mathrm{bos}}(x)$
with coefficients $r_j^{\mathrm{bos}} = O(j^{-7/2}\log j)$. Since $D_1^{\mathrm{bos}}(1) =
D_2^{\mathrm{bos}}(1) = 0$, we have
$R_{\mathrm{bos}}(1) = D_{\mathrm{bos}}(1) = \sum_{j=1}^\infty q_j\log q_j = -\tfrac{1}{2} B$.
Combining~\eqref{eq:rem_control}, \eqref{eq:conv_D1} (with $\alpha = -\tfrac{3}{4}$),
\eqref{eq:conv_D2} (which vanishes identically for $k \ge 3$ since $\alpha_2^{\mathrm{bos}} = 0$),
and~\eqref{eq:q_stirling} gives
\begin{align*}
S_{\mathrm{bos}}(k)
&\;=\; \frac{-\frac{3}{4k(k-1)}}{c\,k^{-3/2}(1 + O(k^{-1}))}
      - 2 R_{\mathrm{bos}}(1) + O(k^{-1}) \\
&\;=\; B - \frac{3}{4c}\,k^{-1/2} + O(k^{-1})
\;=\; B - 3\sqrt{\pi}\,k^{-1/2} + O(k^{-1}),
\end{align*}
proving~\eqref{eq:Sbos_asymp} with zero $k^{-1/2}\log k$ term.

\emph{Step 5: Proof of Part~(2) (Squarefree Sub-Volume Law).}
Since $q_j\,j! = \Gamma(j - \tfrac{1}{2})/(4\sqrt{\pi})$, Stirling's expansion yields
$\log(q_j\,j!) = j(\log j - 1) - \log j - \tfrac{3}{2}\log 2 + \tfrac{11}{24j} + O(j^{-2})$.
Multiplying by~\eqref{eq:q_stirling} and subtracting $D_0(x)$ via~\eqref{eq:D0_coeff}
(keeping the exact $q_j$ ratio $q_j/[x^j]y^{-1/2} = \frac{1}{4j}(1 + \frac{1}{2j} + O(j^{-2}))$)
leaves
\[
\frac{d_j - [x^j] D_0(x)}{q_j}
\;=\; -\frac{1}{2}\log j - \frac{1}{2} - \frac{3}{2}\log 2 + \frac{5}{12j} + O(j^{-2}).
\]
By~\eqref{eq:yhalf_coeff}, matching $-\tfrac{1}{2}\log j$ and the constant term requires
$2\alpha = -\tfrac{1}{2}$, i.e.\ $\alpha = -\tfrac{1}{4}$, and
$-2\beta_1 - 2\alpha\psi(-\tfrac{1}{2}) = -\tfrac{1}{2} - \tfrac{3}{2}\log 2$
(defining $D_1(x) = y^{1/2}(-\tfrac{1}{4}\log y + \beta_1)$).
Using $\psi(j-\tfrac{1}{2}) = \log j - j^{-1} + O(j^{-2})$ again eliminates the
$j^{-1}\log j$ term completely and leaves
$(d_j - [x^j](D_0 + D_1))/q_j = (\tfrac{5}{12} - \tfrac{1}{2})j^{-1} + O(j^{-2})
= -\tfrac{1}{12}j^{-1} + O(j^{-2})$, which is removed by $D_2(x) = \beta_2 y^{3/2}$ with
$\alpha_2 = 0$ and $\beta_2 = -\tfrac{1}{36}$. The residual
$R_{\mathrm{sf}}(x) := D_{\mathrm{sf}}(x) - D_0(x) - D_1(x) - D_2(x)$ thus satisfies
$r_j^{\mathrm{sf}} = O(j^{-7/2}\log j)$. Using~\eqref{eq:rem_control},
\eqref{eq:q_stirling}, and~\eqref{eq:conv_D0}--\eqref{eq:conv_D2}:
\begin{align*}
\frac{[x^k](\sqrt{y}\,D_0(x))}{q_k}
&\;=\; \frac{1/(4k)}{c\,k^{-3/2}\bigl(1 + \frac{3}{8k} + O(k^{-2})\bigr)}
\;=\; \sqrt{\pi k} - \frac{3}{8}\sqrt{\pi}\,k^{-1/2} + O(k^{-3/2}), \\
\frac{[x^k](\sqrt{y}\,D_1(x))}{q_k}
&\;=\; \frac{-1/(4k(k-1))}{c\,k^{-3/2}(1 + O(k^{-1}))}
\;=\; -\sqrt{\pi}\,k^{-1/2} + O(k^{-3/2}),
\end{align*}
while $[x^k](\sqrt{y}\,D_2) = 0$ for $k \ge 3$ and $R_{\mathrm{sf}}$ contributes
$-2 R_{\mathrm{sf}}(1) + O(k^{-1})$. Adding $-\tfrac{3}{8}\sqrt{\pi} - \sqrt{\pi}
= -\tfrac{11}{8}\sqrt{\pi}$ establishes~\eqref{eq:Ssf_asymp} with
$C_{\mathrm{sf}} = -2 R_{\mathrm{sf}}(1) = -2\lim_{x\uparrow 1}(D_{\mathrm{sf}}(x) - D_0(x))$.

To evaluate $R_{\mathrm{sf}}(1)$, set $x = e^{-t}$ ($t \downarrow 0^+$), so
$y = 1 - e^{-t} = t + O(t^2)$ and
$D_0(e^{-t}) = \frac{1}{4} t^{-1/2}(-\log t + \psi(\tfrac{1}{2}) - 1) + O(t^{1/2}|\log t|)$.
Split $D_{\mathrm{sf}}(e^{-t})$ as
\[
D_{\mathrm{sf}}(e^{-t})
\;=\; \sum_{j=1}^\infty \bigl[d_j - c\,j^{-1/2}(\log j - 1)\bigr] e^{-jt}
      + c\sum_{j=1}^\infty j^{-1/2}(\log j - 1) e^{-jt}.
\]
The first sum is uniformly convergent on $t \ge 0$ (summand $O(j^{-3/2}\log j)$). For the
second, consider the Cahen--Mellin integral on the complex disk $|s - \tfrac{1}{2}| \le \tfrac{1}{4}$:
\[
\sum_{j=1}^\infty j^{-s} e^{-jt}
\;=\; \frac{1}{2\pi i}\int_{2-i\infty}^{2+i\infty} \Gamma(w)\,\zeta(w+s)\,t^{-w}\,dw
\;=\; \Gamma(1-s)\,t^{s-1} + \zeta(s) - \zeta(s-1)\,t + E(s,t),
\]
obtained by shifting the vertical contour to $\operatorname{Re} w = -\tfrac{3}{2}$ past
the simple poles at $w = 1 - s$, $w = 0$, and $w = -1$ (avoiding all poles of
$\Gamma(w)\zeta(w+s)$ for $|s - \tfrac{1}{2}| \le \tfrac{1}{4}$). By Stirling's
exponential decay of $|\Gamma(-\tfrac{3}{2} + i\tau)|$ and the polynomial vertical growth
of $|\zeta(-\tfrac{3}{2} + s + i\tau)|$, the shifted integral $E(s,t)$ is holomorphic on
$|s - \tfrac{1}{2}| \le \tfrac{1}{4}$ and satisfies $|E(s,t)| \le C_0 t^{3/2}$ uniformly
there. Cauchy's integral formula on $|s - \tfrac{1}{2}| \le \tfrac{1}{8}$ therefore bounds
$|\partial_s E(\tfrac{1}{2}, t)| = O(t^{3/2})$ as well. Applying $(-\partial_s - 1)$ at
$s = \tfrac{1}{2}$ yields
\[
\sum_{j=1}^\infty j^{-1/2}(\log j - 1) e^{-jt}
\;=\; \sqrt{\pi}\,t^{-1/2}\bigl(-\log t + \psi(\tfrac{1}{2}) - 1\bigr)
      + \bigl[-\zeta'(\tfrac{1}{2}) - \zeta(\tfrac{1}{2})\bigr] + O(t).
\]
Multiplying by $c = (4\sqrt{\pi})^{-1}$ cancels $D_0(e^{-t})$ up to $o(1)$, leaving
\[
C_{\mathrm{sf}}
\;=\; -2\lim_{t\downarrow 0}\bigl(D_{\mathrm{sf}}(e^{-t}) - D_0(e^{-t})\bigr)
\;=\; -2\sum_{j=1}^\infty\bigl[d_j - c\,j^{-1/2}(\log j - 1)\bigr]
      - 2c\bigl[-\zeta'(\tfrac{1}{2}) - \zeta(\tfrac{1}{2})\bigr],
\]
which proves~\eqref{eq:Csf_hurwitz}. Finally, writing $d_j = q_j\log q_j + q_j\log(j!)$
and applying identity~\eqref{eq:Cinner_zeta} of Lemma~\ref{lem:telescoping} converts
\eqref{eq:Csf_hurwitz} directly into the zeta-free form
$C_{\mathrm{sf}} = B + 2 C_{\mathrm{inner}}$ of~\eqref{eq:Csf_telescoping}.
\end{proof}

\physread Theorems~\ref{thm:hypergeom} and~\ref{thm:entanglement_phase} show why
squarefree entanglement breaks both the area law and the volume law. Although the mean
left subtree size is $k/2$ by symmetry, the Catalan split distribution
$p_{2^k}(2^j) \sim (4\sqrt{\pi})^{-1} k^{-3/2} [u(1-u)]^{-3/2}$ ($u = j/k$, valid when
both $j$ and $k - j$ grow without bound) concentrates almost all probability mass on
microscopic fringe cuts $j = O(1)$ or $k - j = O(1)$. For bosonic prime powers $2^k$,
those fringe cuts saturate the entropy at $B = 3.360491\ldots$ (which sits well above
exact-diagonalization sizes, e.g.\ $S_{\mathrm{bos}}(12) = 1.98665\ldots$, because of the
large $-3\sqrt{\pi}\,k^{-1/2}$ correction); for fixed-species proportional families,
the fringe saturates at the multinomial-shifted limit~\eqref{eq:fixed_species_limit}.
Under distinguishable squarefree statistics, by contrast, rare macroscopic cuts
($j/k \in [\delta, 1 - \delta]$ for fixed $0 < \delta < \tfrac{1}{2}$) occur with total
probability $\Theta(k^{-1/2})$ yet carry extensive subset-partition entropy
$\log\binom{k}{j} = \Theta(k)$; their product yields the intermediate sub-volume law
$\sqrt{\pi k}$.

\subsection{High-precision numerical verification}

To verify Theorems~\ref{thm:hypergeom} and~\ref{thm:entanglement_phase} independently of any
asymptotic ansatz, we evaluated $S_{\mathrm{bos}}(k)$ and $S_{\mathrm{sf}}(k)$ directly
from the recursion $q_j/q_{j-1} = (2j-3)/(2j)$ at $75$ decimal digits of working precision
through $k = 100{,}000$ (normalization residuals below $10^{-66}$ in the $75$-digit
reference run; a secondary $45$-digit cross-check covers dyadic and small sizes through
$k = 32{,}768$), and computed $B$ and $C_{\mathrm{inner}}$ independently via
Euler--Maclaurin summation (comparing direct cutoffs $N = 5{,}000$ vs.\ $15{,}000$ at $50$
target digits with $20$ guard digits, agreeing to $1.5 \times 10^{-47}$ for $B$ and
$5.3 \times 10^{-48}$ for $C_{\mathrm{inner}}$, i.e.\ $1.1 \times 10^{-47}$ for
$2C_{\mathrm{inner}}$) and via Hurwitz-zeta acceleration of the
Stirling tails (direct cutoff $m = 80$ with expansion orders $14, 22, 30$ at $75$ working
digits; Appendix~\ref{app:verification}). Both representations~\eqref{eq:Csf_telescoping}
and~\eqref{eq:Csf_hurwitz} agree past $40$ decimal digits, and half the Hurwitz-zeta
difference $\tfrac{1}{2}(C_{\mathrm{sf}} - B)$ matches the Euler--Maclaurin value of
$C_{\mathrm{inner}} = -1.547938813321\ldots$ to the same precision.

\begin{table}[htbp]
\centering\footnotesize
\caption{High-precision verification of Theorem~\ref{thm:entanglement_phase} from
$k = 4$ to $k = 100{,}000$. Blind $24$-point polynomial extrapolation in $k^{-1/2}$ on the
final $24$ square sizes $k = (2m)^2$ ($m = 9,\dots,32$, i.e.\ $18^2, 20^2, \dots, 64^2$)
recovers $B$, $-3\sqrt{\pi}$, $\sqrt{\pi}$, and $C_{\mathrm{sf}}$ past $30$ decimal digits,
and $-\tfrac{11}{8}\sqrt{\pi}$ to $20$ digits, with zero input constants.}
\label{tab:entanglement}
\setlength{\tabcolsep}{3.2pt}
\begin{tabular}{@{}rrrrrr@{}}
\toprule
$k$ & $S_{\mathrm{bos}}(k)$ & $\sqrt{k}\bigl(B - S_{\mathrm{bos}}(k)\bigr)$
    & $S_{\mathrm{sf}}(k)$ & $S_{\mathrm{sf}}(k) - \sqrt{\pi k}$
    & $\sqrt{k}\bigl(S_{\mathrm{sf}}(k) - \sqrt{\pi k} - C_{\mathrm{sf}}\bigr)$ \\
\midrule
$4$        & $1.054920168$ & $4.61114197$ & $2.522307551$   & $-1.02260015$ & $-2.57442736$ \\
$10$       & $1.865540859$ & $4.72744792$ & $5.096486701$   & $-0.50850452$ & $-2.44481391$ \\
$16$       & $2.158099153$ & $4.80956800$ & $6.748548790$   & $-0.34126661$ & $-2.42352056$ \\
$64$       & $2.732778275$ & $5.02170303$ & $14.142692961$  & $-0.03693785$ & $-2.41241099$ \\
$100$      & $2.853125240$ & $5.07365914$ & $17.747702764$  & $+0.02316426$ & $-2.41449272$ \\
$256$      & $3.038111853$ & $5.15806881$ & $28.472608001$  & $+0.11334639$ & $-2.42027426$ \\
$1{,}024$  & $3.196907500$ & $5.23467693$ & $56.907275644$  & $+0.18875241$ & $-2.42755559$ \\
$4{,}096$  & $3.278065608$ & $5.27523494$ & $113.663659200$ & $+0.22661274$ & $-2.43205022$ \\
$10{,}000$ & $3.307588983$ & $5.29021707$ & $177.485660521$ & $+0.24027543$ & $-2.43380963$ \\
$32{,}768$ & $3.331199891$ & $5.30228497$ & $321.099579623$ & $+0.25116047$ & $-2.43526344$ \\
$100{,}000$& $3.343703550$ & $5.30870655$ & $560.756031700$ & $+0.25691006$ & $-2.43605000$ \\
\midrule
Exact limit & $B = 3.360491154$ & $3\sqrt{\pi} = 5.31736155$ &
--- & $C_{\mathrm{sf}} = 0.26461353$ & $-\tfrac{11}{8}\sqrt{\pi} = -2.43712404$ \\
\bottomrule
\end{tabular}
\end{table}

\begin{figure}[htbp]
\centering
\includegraphics[width=\textwidth]{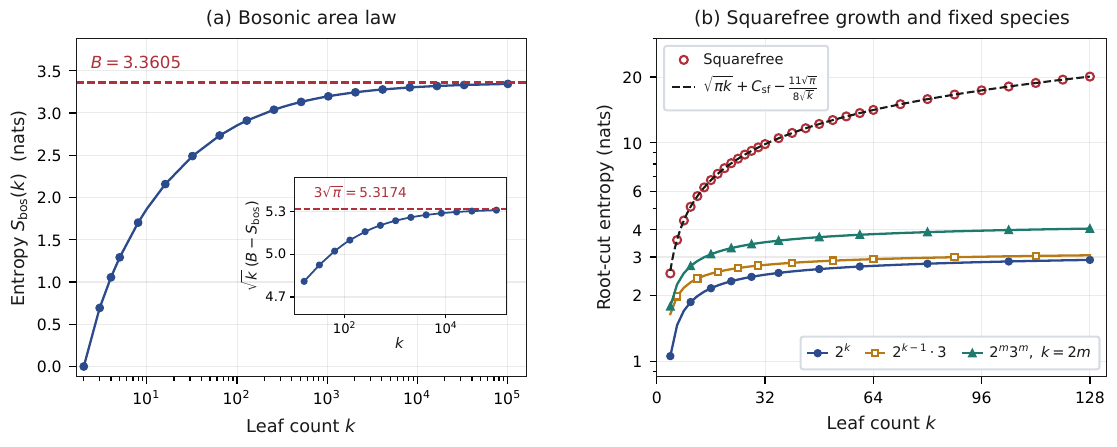}
\caption{Root-cut entanglement scaling regimes in the prime-leaf tree gas
(Theorems~\ref{thm:hypergeom} and~\ref{thm:entanglement_phase}).
\textbf{(a)}~Bosonic prime powers $S_{\mathrm{bos}}(k)$ saturate to the area-law constant
$B = 3.360491\ldots$ with slow $-3\sqrt{\pi}\,k^{-1/2}$ approach; the inset plots the
rescaled deficit $\sqrt{k}\bigl(B - S_{\mathrm{bos}}(k)\bigr) \to 3\sqrt{\pi} \approx 5.3174$.
\textbf{(b)}~On a logarithmic ordinate, distinguishable squarefree integers $S_{\mathrm{sf}}(k)$
follow the three-term sub-volume square-root law
$\sqrt{\pi k} + C_{\mathrm{sf}} - \tfrac{11}{8}\sqrt{\pi}\,k^{-1/2}$
despite Schmidt rank $2^k - 2$, contrasted against three bounded prime-species families
($2^k$, $2^{k-1}\cdot 3$, and $2^m 3^m$) through $k = 128$, which remain bounded
by~\eqref{eq:fixed_species_bound} while approaching species-dependent limits.}
\label{fig:entanglement}
\end{figure}

Table~\ref{tab:entanglement} and Figure~\ref{fig:entanglement} display the convergence of
both entropies and their subleading corrections. Without supplying any theoretical
constant, a $24$-point polynomial extrapolation in $k^{-1/2}$ on the final $24$ square
sizes $k = 18^2, 20^2, \dots, 64^2$ recovers $B$, $-3\sqrt{\pi}$, $\sqrt{\pi}$, and
$C_{\mathrm{sf}}$ past $30$ decimal digits, and $-\tfrac{11}{8}\sqrt{\pi}$ to $20$ digits.
Mixed-species checks (archived in \texttt{data/mixed\_species\_diagnostics.csv}) confirm
Theorem~\ref{thm:hypergeom}(4) and Remark~\ref{rem:two_species}: for $n = 2^{k-1}\cdot 3$,
$\sqrt{k}\,\mathbb{E}[H_b(J/k)]$ reaches $1.75708$ at $k = 10^4$ (approaching
$\sqrt{\pi} = 1.77245\ldots$), while for $n = 2^m 3^m$ the conditional excess entropy
$\mathbb{E}[H(\mathrm{Hypergeom})]$ reaches $0.82877$ at $k = 8$ (total $2.53102$),
$1.17780$ at $k = 256$ (total $4.21592$), and $1.20717$ at $k = 512$ (total $4.33775$),
pushing the limiting total $B + 2\sum_{j\ge 1} q_j H(\mathrm{Bin}(j, \tfrac{1}{2}))$
strictly above $B$ (see Figure~\ref{fig:entanglement}(b) for $k \le 128$).

\clearpage
\section{Quantum fiber dynamics and collapse onto unordered bushes}\label{sec:fiber}

We now turn to the quantum dynamics on the prime-power fiber $\cH_{2^k} = \ell^2(\cT_{2^k})$
of dimension $C_{k-1}$. For each planar tree $\tau \in \cT_{2^k}$, let $V_{\mathrm{int}}(\tau)$
denote its $k - 1$ internal vertices and $E_{\mathrm{int}}(\tau)$ its $k - 2$ internal edges.
Recall from~\cite{paper1} the two unnormalized graph Laplacians generating local associativity
and commutativity on $\cT_{2^k}$:
\begin{itemize}
\item the \emph{Pachner rotation Laplacian} $L_\alpha$, the $1$-skeleton Laplacian of the
Stasheff associahedron $K_{k-1}$ (regular of degree $k - 2$, one rotation
$\langle\langle a,b\rangle, c\rangle \leftrightarrow \langle a, \langle b,c\rangle\rangle$
per internal edge $e \in E_{\mathrm{int}}(\tau)$); its negative $-L_\alpha$ is the
continuous-time generator of the triangulation flip walk;
\item the \emph{chirality Laplacian} $L_\sigma = \sum_{v \in V_{\mathrm{int}}} (I - \sigma_v)$,
where $\sigma_v$ swaps the two children of internal vertex $v$.
\end{itemize}
Coupling both sectors with relative chirality strength $\lambda \ge 0$ defines the
one-parameter real-symmetric fiber Hamiltonian
\begin{equation}\label{eq:Hlambda_def}
H_\lambda \;:=\; L_\alpha + \lambda L_\sigma
\qquad \text{on } \cH_{2^k} \;=\; \ell^2(\cT_{2^k}),
\end{equation}
so $H_0 = L_\alpha$ and $H_1 \equiv H_{2^k}$ of~\cite{paper1}. Denote by $\Delta_\lambda(k)$
the spectral gap (first positive eigenvalue) of $H_\lambda$. Both $L_\alpha$ and $L_\sigma$
commute with the global mirror involution $M\colon \langle a, b\rangle \mapsto
\langle M(b), M(a)\rangle$, splitting $\cH_{2^k} = \cH_{2^k}^+ \oplus \cH_{2^k}^-$ into
mirror-even and mirror-odd sectors; write
$\Delta_{\mathrm{odd}}(\lambda, k) := \min \Spec(H_\lambda|_{\cH_{2^k}^-})$.

By real symmetry of $L_\alpha$ and $L_\sigma$, all variational calculations below may be
restricted to real-valued functions $f \in \RR^{\cT_{2^k}}$. Let $\mu$ denote the uniform
probability measure on $\cT_{2^k}$ ($\mu(\tau) = 1/C_{k-1}$), with $L^2(\mu)$ inner
product $\langle f, g\rangle_\mu = C_{k-1}^{-1}\sum_{\tau} f(\tau)g(\tau)$, variance
$\operatorname{Var}_\mu(f) := \|f - \mathbb{E}_\mu[f]\|_\mu^2$, and Dirichlet forms
\begin{equation}\label{eq:dirichlet_forms}
\begin{aligned}
\mathcal{E}_\alpha(f) &\;=\; \langle f, L_\alpha f\rangle_\mu
\;=\; \frac{1}{2C_{k-1}}\sum_{\tau \in \cT_{2^k}}\sum_{e \in E_{\mathrm{int}}(\tau)}
      \bigl(f(\alpha_e\tau) - f(\tau)\bigr)^2, \\
\mathcal{E}_\sigma(f) &\;=\; \langle f, L_\sigma f\rangle_\mu
\;=\; \frac{1}{2C_{k-1}}\sum_{\tau \in \cT_{2^k}}\sum_{v \in V_{\mathrm{int}}(\tau)}
      \bigl(f(\sigma_v\tau) - f(\tau)\bigr)^2,
\end{aligned}
\end{equation}
where $\alpha_e\tau$ rotates internal edge $e$. For any nonconstant $f \in \RR^{\cT_{2^k}}$,
write $\mathcal{R}(f) := \mathcal{E}_\alpha(f)/\operatorname{Var}_\mu(f)$ for its Pachner
Rayleigh quotient. Let $\Pi\colon \cH_{2^k} \to \ker(L_\sigma)$ be the orthogonal projector
averaging $f$ uniformly over each planar-embedding fiber $\Emb(b)$ of an unordered binary
bush $b \in \cB_{2^k}$. Lifting $f$ to the $2^{k-1}$-element orientation cube
$\{0,1\}^{k-1}$ of a leaf-labeled bush $\tilde{b}$ (constructed explicitly in the proof of
Theorem~\ref{thm:bush_nni} below) identifies $\mathcal{E}_\sigma(f)$ on $\Emb(b)$ with the
average of the standard hypercube Dirichlet form, whose spectral gap is $2$; hence,
without importing the full spectrum of $L_\sigma$ (Theorem~6.3 of~\cite{paper1}) and
regardless of coinciding subtrees,
\begin{equation}\label{eq:bush_poincare}
\|f - \Pi f\|_\mu^2 \;\le\; \frac{1}{2}\,\mathcal{E}_\sigma(f)
\qquad \forall\, f \in \RR^{\cT_{2^k}}.
\end{equation}
In the counting-measure Hilbert space $\cH_{2^k}$, $\operatorname{ran}(\Pi) = \ker(L_\sigma)$
has orthonormal basis $|b\rangle := |\Emb(b)|^{-1/2}\sum_{\tau \in \Emb(b)} |\tau\rangle$
(corresponding in $L^2(\mu)$ to the unit indicators $\mathbf{1}_{\Emb(b)}/\sqrt{\pi(b)}$,
where $\pi(b) := |\Emb(b)|/C_{k-1}$), of dimension equal to the $k$-th
Wedderburn--Etherington number $W_k$~\cite{wedderburn1922,etherington1937}. Define the
projected \emph{bush Hamiltonian} $H_\infty := \Pi L_\alpha \Pi$ acting on
$\operatorname{ran}(\Pi)$, and denote its spectral gap by $\delta_k := \Delta_\infty(k)$.

\subsection{Bush quotient and two-sided \texorpdfstring{$\lambda$}{lambda}-comparison}

Every fixed positive chirality coupling $\lambda > 0$ concentrates low-energy states onto
the unordered-bush quotient $H_\infty$ (half the Feynman-weighted Nearest-Neighbor
Interchange (NNI) Laplacian on $\cB_{2^k}$) and keeps its spectral gap comparable to
$\delta_k$ up to explicit $\lambda$-dependent constants.

\begin{theorem}[Feynman-weighted NNI bush quotient and two-sided $\lambda$-comparison]
\label{thm:bush_nni}
Let $k \ge 4$ and $\lambda > 0$.
\begin{enumerate}
\item \emph{Exact $\lambda \to \infty$ bush projection.} In the orthonormal bush basis
$\{|b\rangle : b \in \cB_{2^k}\}$ of $\operatorname{ran}(\Pi) \subset \cH_{2^k}$, the matrix elements of
$H_\infty = \Pi L_\alpha \Pi$ are
\begin{equation}\label{eq:Hinf_nni}
\begin{aligned}
\langle b | H_\infty | b \rangle
&\;=\; (k - 2) - \frac{1}{2}\,N_{\mathrm{NNI}}(b \to b), \\
\langle b | H_\infty | b' \rangle
&\;=\; -\frac{1}{2}\sqrt{\frac{|\Emb(b)|}{|\Emb(b')|}}\,N_{\mathrm{NNI}}(b \to b')
\qquad (b \neq b'),
\end{aligned}
\end{equation}
where $N_{\mathrm{NNI}}(b \to b')$ counts the unordered Nearest-Neighbor Interchange moves
on the $k - 2$ internal edges of $b$ (two moves per internal edge, interchanging either
child of the lower endpoint with the sibling of that endpoint, including holding moves
$b' = b$) producing $b'$, and $|\Emb(b)| = 2^{k-1}/|\Aut(b)|$ (Theorem~6.2
of~\cite{paper1}). Equivalently, $H_\infty$ is conjugate via $\sqrt{\pi(b)}$ to half the
Feynman-weighted NNI Laplacian on $L^2(\cB_{2^k}, \pi)$, reversible with respect to
$\pi(b) = |\Emb(b)|/C_{k-1} \propto |\Aut(b)|^{-1}$, with unique zero-energy ground state
$|\psi_0\rangle \propto \sum_{b \in \cB_{2^k}} |\Aut(b)|^{-1/2}|b\rangle$.
\item \emph{Mirror-odd gapping and bush concentration.} Every mirror-odd state lies
orthogonal to $\operatorname{ran}(\Pi)$, whence
\begin{equation}\label{eq:odd_gap}
\Delta_{\mathrm{odd}}(\lambda, k) \;\ge\; 2\lambda.
\end{equation}
Moreover, every unit-norm eigenstate $f$ of $H_\lambda$ with eigenvalue $E$ satisfies
$\|(I - \Pi)f\|_\mu^2 \le E/(2\lambda)$.
\item \emph{Two-sided $\lambda$-comparison.} The spectral gaps of $H_0$, $H_\lambda$, and
$H_\infty$ satisfy
\begin{equation}\label{eq:lambda_comparison}
\max\left\{\Delta_0(k),\;
\frac{\delta_k}{1 + 2/\lambda + \delta_k/(2\lambda)}\right\}
\;\le\; \Delta_\lambda(k)
\;\le\; \delta_k.
\end{equation}
In particular, $\lim_{\lambda\to\infty}\Delta_\lambda(k) = \delta_k$ for each fixed $k$
(and, by min--max and block Schur complement on $\Pi^\perp$, the entire low-lying
spectrum below $2\lambda$ converges to $\Spec(H_\infty)$ up to $O_k(1/\lambda)$).
Combined with $\delta_k = O(k^{-1/2})$ from Theorem~\ref{thm:ipl_bound} below, every fixed
coupling $\lambda > 0$ satisfies $\Delta_\lambda(k) = \Theta_\lambda(\delta_k)$ as
$k \to \infty$, with $\liminf_{k\to\infty} \Delta_\lambda(k)/\delta_k \ge \lambda/(\lambda + 2)$.
\end{enumerate}
\end{theorem}

\begin{proof}
We establish Parts~(1) and~(3) via a common \emph{labeled-tree lifting} construction that
automatically resolves coinciding unlabeled subtrees ($|\Aut(b)| > 1$). Let
$\widetilde{\cT}_k$ be the set of all $k!\,C_{k-1}$ leaf-labeled planar binary trees on
$\{1,\dots,k\}$, equipped with the uniform probability measure. Because the $k$ leaves of
any unlabeled planar tree $\tau \in \cT_{2^k}$ are canonically ordered left-to-right,
forgetting labels is an exact $k!$-to-$1$ map $\mathrm{unlabel}\colon \widetilde{\cT}_k
\to \cT_{2^k}$. Every labeled unordered bush $\tilde{b}$ has trivial automorphism group
and exactly $2^{k-1}$ planar embeddings $\Emb(\tilde{b})$, parameterized freely by
independent fair orientation bits $\omega_w \in \{0,1\}$ at its $k - 1$ internal vertices
$w$ (ordered canonically at each vertex by least leaf label of its two child subtrees).
Under unlabeling, $\Aut(b)$ acts with equal fiber size $|\Aut(b)| = 2^{k-1}/|\Emb(b)|$
on $\Emb(\tilde{b})$ whenever $\mathrm{unlabel}(\tilde{b}) = b$; hence conditional on
$\tilde{b}$, a uniform $\tilde{\tau} \in \Emb(\tilde{b})$ unlabels to a uniform element of
$\Emb(b)$. Lifting any $f \in \RR^{\cT_{2^k}}$ by $\tilde{f}(\tilde{\tau}) :=
f(\mathrm{unlabel}(\tilde{\tau}))$ therefore satisfies
$\mathbb{E}[\tilde{f}(\tilde{\tau}) \mid \tilde{b}] = (\Pi f)(\mathrm{unlabel}(\tilde{b}))$.

(1)~Fix $b \in \cB_{2^k}$ and any labeled lift $\tilde{b}$ of $b$. On an internal edge
$e = (v, u)$ of $\tilde{b}$ with sibling $C$ of $u$ and children $A, B$ of $u$, the
orientation bits $(\omega_v, \omega_u)$ are independent and uniform on $\{0,1\}^2$ across
$\Emb(\tilde{b})$. For either value of $\omega_v$, flipping $\omega_u$ exchanges which of
$A, B$ sits adjacent to $C$ and is therefore merged with $C$ by the Pachner rotation
$\alpha_e$. Thus half of the embeddings in $\Emb(\tilde{b})$ rotate along $e$ to
$\{\{A,C\}, B\}$ and half to $\{\{B,C\}, A\}$. Unlabeling preserves this $1:1$ ratio
(including multiplicities when $A \cong B$ or when the resulting bush equals $b$), so out
of the $(k-2)|\Emb(b)|$ directed Pachner moves leaving $\Emb(b)$, precisely
$\frac{1}{2}|\Emb(b)|\,N_{\mathrm{NNI}}(b \to b')$ land in $\Emb(b')$. Evaluating
$\langle b | \Pi L_\alpha \Pi | b' \rangle
= |\Emb(b)|^{-1/2}|\Emb(b')|^{-1/2}\sum_{\tau\in\Emb(b)}\sum_{\tau'\in\Emb(b')}
\langle\tau | L_\alpha | \tau'\rangle$ gives~\eqref{eq:Hinf_nni}, and summing over
$b \in \cB_{2^k}$ yields the Dirichlet form
\begin{equation}\label{eq:bush_dirichlet}
\mathcal{E}_\alpha(\Pi f)
\;=\; \frac{1}{2}\sum_{b \in \cB_{2^k}} \pi(b)
      \sum_{e \in E_{\mathrm{int}}(b)} \frac{1}{2}\sum_{\iota \in \{1,2\}}
      \bigl((\Pi f)(b_{e,\iota}) - (\Pi f)(b)\bigr)^2,
\end{equation}
where $b_{e,1}, b_{e,2}$ are the two NNI neighbors of $b$ at internal edge $e$. The ground
state $|\psi_0\rangle = C_{k-1}^{-1/2}\sum_{\tau} |\tau\rangle
= C_{k-1}^{-1/2}\sum_b |\Emb(b)|^{1/2}|b\rangle \propto \sum_b |\Aut(b)|^{-1/2}|b\rangle$
is unique by connectivity of $\cT_{2^k}$ (\S\ref{sec:entanglement}; Theorem~6.1 of~\cite{paper1}).
(The cleared orbit-averaging identity $2\sum_{\Emb(b)} L_\alpha \varphi = |\Emb(b)| L_{\mathrm{NNI}}\varphi$
for bush-invariant integer observables $\varphi$ is checked in
\texttt{PrimeLeaf2Lean.FiberDynamics}; Appendix~\ref{app:lean}.)

(2)~On any bush fiber $\Emb(b)$, the global mirror involution $M$ acts as the product of
all $k - 1$ internal node swaps indexed by the internal vertices of $b$ (flipping every
orientation bit $\omega_w \mapsto 1 - \omega_w$), and therefore maps $\Emb(b)$ bijectively
onto itself. For any mirror-odd function $f \in \cH_{2^k}^-$ ($f \circ M = -f$),
$\sum_{\tau \in \Emb(b)} f(\tau) = \sum_{\tau \in \Emb(b)} f(M\tau) = -\sum_{\tau\in\Emb(b)} f(\tau)$,
so $\Pi f = 0$. Since $L_\alpha \succeq 0$, \eqref{eq:bush_poincare} gives
$\langle f, H_\lambda f\rangle_\mu \ge \lambda\mathcal{E}_\sigma(f) \ge 2\lambda\|f\|_\mu^2$,
proving~\eqref{eq:odd_gap}. Likewise, if $H_\lambda f = E f$ with $\|f\|_\mu = 1$, then
$E = \mathcal{E}_\alpha(f) + \lambda\mathcal{E}_\sigma(f) \ge 2\lambda\|(I-\Pi)f\|_\mu^2$,
giving $\|(I-\Pi)f\|_\mu^2 \le E/(2\lambda)$.

(3)~The bounds $\Delta_0(k) \le \Delta_\lambda(k) \le \delta_k$ follow from
$\lambda L_\sigma \succeq 0$ and from restricting the Rayleigh quotient of $H_\lambda$ to
$\operatorname{ran}(\Pi) = \ker(L_\sigma)$. To prove the lower bound in terms of
$\delta_k$, we first show that for every $f \in \RR^{\cT_{2^k}}$,
\begin{equation}\label{eq:energy_lift}
\sqrt{\mathcal{E}_\alpha(\Pi f)}
\;\le\; \sqrt{\mathcal{E}_\alpha(f)} + \sqrt{2\,\mathcal{E}_\sigma(f)}.
\end{equation}
Sample a uniform labeled planar tree $\tilde{\tau}_0 \in \widetilde{\cT}_k$, a uniform
internal edge $e = (v, u)$ of $\tilde{\tau}_0$ (out of $k - 2$ internal edges), and an
independent fair coin $\iota \in \{1,2\}$. On the underlying labeled bush $\tilde{b}$ of
$\tilde{\tau}_0$, index the two unordered children $\{A_1, A_2\}$ of $u$ canonically by
least leaf label, and let $C$ be the sibling of $u$. Let $\iota$ select the child $A_\iota$
to \emph{merge with} $C$ (so the complementary child $A_{3-\iota}$ is exchanged with $C$),
producing the target labeled NNI bush $\tilde{b}'$ with subtree $\{\{A_\iota, C\}, A_{3-\iota}\}$
in place of $\{\{A_1, A_2\}, C\}$. Construct a three-step path
$\tilde{\tau}_0 \to \tilde{\tau}_1 \to \tilde{\tau}_2 \to \tilde{\tau}_3$:
\begin{itemize}
\item \emph{Step~1 ($\tilde{\tau}_0 \to \tilde{\tau}_1$):} If $A_\iota$ already lies
adjacent to $C$ in $\tilde{\tau}_0$ (probability $\tfrac{1}{2}$), set
$\tilde{\tau}_1 := \tilde{\tau}_0$; otherwise (probability $\tfrac{1}{2}$), apply the
swap $\tilde{\tau}_1 := \sigma_u(\tilde{\tau}_0)$ so that $A_\iota$ is adjacent to $C$
and $A_{3-\iota}$ sits on the far side.
\item \emph{Step~2 ($\tilde{\tau}_1 \to \tilde{\tau}_2$):} Apply the Pachner rotation
$\tilde{\tau}_2 := \alpha_e(\tilde{\tau}_1)$, which groups the adjacent child $A_\iota$
with $C$ into a new lower vertex $u'$ while placing $A_{3-\iota}$ as the sibling of $u'$
under $v$, yielding the marked rotated edge $e' = (v, u')$ in $\tilde{b}'$.
\item \emph{Step~3 ($\tilde{\tau}_2 \to \tilde{\tau}_3$):} Independently toss a fair coin:
with probability $\tfrac{1}{2}$ set $\tilde{\tau}_3 := \tilde{\tau}_2$, and with
probability $\tfrac{1}{2}$ apply the swap $\tilde{\tau}_3 := \sigma_{u'}(\tilde{\tau}_2)$.
\end{itemize}
Conditional on $(\tilde{b}, e, \iota)$, $\tilde{\tau}_0$ is uniform in $\Emb(\tilde{b})$,
and $\tilde{\tau}_3$ is uniform in $\Emb(\tilde{b}')$: every internal vertex other than $v$
and $u'$ retains its independent fair bit from $\tilde{\tau}_0$; the new parent orientation
at $v$ (whether $A_{3-\iota}$ lies to the left or right of $u'$) is a deterministic
identity or complement of the old fair bit $\omega_v$ (whether $u$ lay to the left or right
of $C$), hence remains fair and independent of all other bits; and the lower orientation
bit at $u'$ is independently refreshed in Step~3. Consequently,
$\mathbb{E}[\tilde{f}(\tilde{\tau}_3) - \tilde{f}(\tilde{\tau}_0) \mid \tilde{b}, e, \iota]
= (\Pi f)(\mathrm{unlabel}(\tilde{b}')) - (\Pi f)(\mathrm{unlabel}(\tilde{b}))$.
Marginally, because $\iota$ is independent of $\omega_u$, $(\tilde{\tau}_1, e)$ is still
uniform over all pairs (labeled planar tree, internal edge); since the marked rotation
$(\tilde{\tau}_1, e) \mapsto (\tilde{\tau}_2, e')$ is a bijection, $(\tilde{\tau}_2, e')$
is uniform as well. Moreover, as $e = (v, u)$ ranges over the $k - 2$ internal edges, its
lower endpoint $u$ ranges bijectively over the $k - 2$ non-root internal vertices. Hence
the three step increments obey
\begin{align*}
\mathbb{E}\bigl[(\tilde{f}(\tilde{\tau}_1) - \tilde{f}(\tilde{\tau}_0))^2\bigr]
&\;=\; \frac{1}{2(k-2)}\,\mathbb{E}\!\left[\sum_{u \neq \mathrm{root}}
       \bigl(f(\sigma_u\tau) - f(\tau)\bigr)^2\right]
\;\le\; \frac{\mathcal{E}_\sigma(f)}{k-2}, \\
\mathbb{E}\bigl[(\tilde{f}(\tilde{\tau}_2) - \tilde{f}(\tilde{\tau}_1))^2\bigr]
&\;=\; \frac{1}{k-2}\,\mathbb{E}\!\left[\sum_{e \in E_{\mathrm{int}}(\tau)}
       \bigl(f(\alpha_e\tau) - f(\tau)\bigr)^2\right]
\;=\; \frac{2\,\mathcal{E}_\alpha(f)}{k-2}, \\
\mathbb{E}\bigl[(\tilde{f}(\tilde{\tau}_3) - \tilde{f}(\tilde{\tau}_2))^2\bigr]
&\;\le\; \frac{\mathcal{E}_\sigma(f)}{k-2}.
\end{align*}
From~\eqref{eq:bush_dirichlet},
$\mathcal{E}_\alpha(\Pi f) = \frac{k-2}{2}\,\mathbb{E}\bigl[((\Pi f)(\mathrm{unlabel}(\tilde{b}'))
- (\Pi f)(\mathrm{unlabel}(\tilde{b})))^2\bigr]$. Applying Jensen's inequality to the
conditional expectation and then the $L^2$ triangle inequality across the three steps
yields
\[
\sqrt{\mathcal{E}_\alpha(\Pi f)}
\;\le\; \sqrt{\frac{k-2}{2}}\left(
\sqrt{\frac{\mathcal{E}_\sigma(f)}{k-2}}
+ \sqrt{\frac{2\,\mathcal{E}_\alpha(f)}{k-2}}
+ \sqrt{\frac{\mathcal{E}_\sigma(f)}{k-2}}
\right)
\;=\; \sqrt{\mathcal{E}_\alpha(f)} + \sqrt{2\,\mathcal{E}_\sigma(f)},
\]
establishing~\eqref{eq:energy_lift}.

Finally, let $f \in \RR^{\cT_{2^k}}$ satisfy $f \perp \mathbf{1}$. For any $t > 0$,
Cauchy--Schwarz applied to~\eqref{eq:energy_lift} gives
$\mathcal{E}_\alpha(\Pi f) \le (1 + t)\mathcal{E}_\alpha(f) + 2(1 + t^{-1})\mathcal{E}_\sigma(f)$.
Combining the variance decomposition $\|f\|_\mu^2 = \|\Pi f\|_\mu^2 + \|f - \Pi f\|_\mu^2$,
the projected Poincar\'e inequality $\|\Pi f\|_\mu^2 \le \delta_k^{-1}\mathcal{E}_\alpha(\Pi f)$,
and~\eqref{eq:bush_poincare} yields
\[
\|f\|_\mu^2
\;\le\; \frac{1 + t}{\delta_k}\,\mathcal{E}_\alpha(f)
        + \left(\frac{2(1 + t^{-1})}{\delta_k} + \frac{1}{2}\right)\mathcal{E}_\sigma(f).
\]
Choosing $t = 2/\lambda$ makes the coefficient of $\lambda\mathcal{E}_\sigma(f)$ equal to
$\frac{1 + 2/\lambda + \delta_k/(2\lambda)}{\delta_k}$, which strictly dominates the
coefficient $\frac{1 + 2/\lambda}{\delta_k}$ of $\mathcal{E}_\alpha(f)$. Therefore
\[
\|f\|_\mu^2 \;\le\; \frac{1 + 2/\lambda + \delta_k/(2\lambda)}{\delta_k}
\bigl(\mathcal{E}_\alpha(f) + \lambda\mathcal{E}_\sigma(f)\bigr),
\]
proving~\eqref{eq:lambda_comparison}. For any fixed $k$, min--max places the lowest $W_k$
eigenvalues of $H_\lambda$ at most $\|L_\alpha\|$ and all remaining eigenvalues at least
$2\lambda$; fixing $E_0 > \|L_\alpha\|$ and then sending $\lambda \to \infty$, the
block Schur complement of the pencil $H_\lambda - EI$ on
$\operatorname{ran}(\Pi) \oplus \operatorname{ran}(\Pi)^\perp$ is $S_\lambda(E) - EI$ with
effective Hamiltonian
$S_\lambda(E) = H_\infty - (\Pi L_\alpha \Pi^\perp)(\Pi^\perp H_\lambda \Pi^\perp - E)^{-1}(\Pi^\perp L_\alpha \Pi)$.
Since $\|(\Pi^\perp H_\lambda \Pi^\perp - E)^{-1}\| \le (2\lambda - E_0)^{-1} = O_k(1/\lambda)$
uniformly for $E \in [0, E_0]$, Sylvester's law of inertia for $S_\lambda(E) - EI$ yields
convergence of the lowest $W_k$ eigenvalues of $H_\lambda$ (counted with multiplicity) to
those of $H_\infty$ at rate $O_k(1/\lambda)$. (Comparability between any two fixed
positive couplings $\lambda_1, \lambda_2 > 0$ also follows directly from
$\min(1, \lambda_1/\lambda_2)\,H_{\lambda_2} \preceq H_{\lambda_1}
\preceq \max(1, \lambda_1/\lambda_2)\,H_{\lambda_2}$.)
\end{proof}

\subsection{Brownian-excursion-area variational bound and exponent bracket}

To bound the gap from above across all $\lambda \in [0,\infty]$, we use a chirality-invariant
trial observable in $\ker(L_\sigma)$: the \emph{external path length} (total leaf depth)
\begin{equation}\label{eq:IPL_def}
\IPL(\tau) \;:=\; \sum_{e \in \operatorname{leaves}(\tau)} d_\tau(e),
\end{equation}
where $d_\tau(e)$ is the distance from leaf $e$ to the root.

\begin{theorem}[Brownian-excursion-area $\IPL$ upper bound and dynamical exponent bracket]
\label{thm:ipl_bound}
Let $A(x) = \sum_{k=1}^\infty q_k x^k = \frac{1-\sqrt{1-x}}{2}$, $v(x) := \sqrt{1-x} = 1 - 2A(x)$,
and $D := x\partial_x$.
\begin{enumerate}
\item \emph{Chirality invariance and generating recurrences.}
We have $L_\sigma\,\IPL \equiv 0$, i.e., $\IPL \in \operatorname{ran}(\Pi)$. Defining
the weighted generating functions
\begin{align*}
T(x) \;:=\; \sum_{k=1}^\infty 4^{-k} x^k \sum_{\tau \in \cT_{2^k}} \IPL(\tau),
\qquad
V(x) &\;:=\; \sum_{k=1}^\infty 4^{-k} x^k \sum_{\tau \in \cT_{2^k}} \IPL(\tau)^2, \\
U(x) &\;:=\; \sum_{k=1}^\infty q_k x^k\,\mathcal{E}_\alpha(\IPL\big|_{\cT_{2^k}}),
\end{align*}
they obey the algebraic-differential identities
\begin{equation}\label{eq:TVU_recurrences}
v\,T \;=\; D(A^2),
\qquad
v\,V \;=\; 2T^2 + 4D(AT) + D^2(A^2),
\qquad
v\,U \;=\; 2A^2 D^2 A - 2A(DA)^2.
\end{equation}
\item \emph{Asymptotic moments and variational upper bound.} Under the uniform measure
$\mu$ on $\cT_{2^k}$,
\begin{equation}\label{eq:IPL_moments}
\begin{aligned}
\mathbb{E}[\IPL] \;=\; \sqrt{\pi}\,k^{3/2} + O(k),
\qquad
\operatorname{Var}_\mu(\IPL) &\;=\; \left(\frac{10}{3} - \pi\right)k^3 + O(k^{5/2}), \\
\mathcal{E}_\alpha(\IPL) &\;=\; \frac{\sqrt{\pi}}{4}\,k^{5/2} + O(k^2).
\end{aligned}
\end{equation}
Consequently, for every $\lambda \in [0,\infty]$,
\begin{equation}\label{eq:ipl_upper}
\limsup_{k\to\infty} \sqrt{k}\,\Delta_\lambda(k)
\;\le\; \limsup_{k\to\infty} \sqrt{k}\,\delta_k
\;\le\; \lim_{k\to\infty} \sqrt{k}\,\mathcal{R}(\IPL)
\;=\; \frac{\sqrt{\pi}/4}{\tfrac{10}{3} - \pi}
\;=\; 2.3110039211\ldots
\end{equation}
\item \emph{Two-sided dynamical exponent bracket.} Combining~\eqref{eq:ipl_upper} with
the transport-flow lower bound $\Delta_0(k) \ge \widetilde{\Omega}(k^{-1})$ of
Alev--Frishberg--Sarantis--Tetali~\cite{alev2026} and monotonicity
$\Delta_0(k) \le \Delta_\lambda(k) \le \delta_k$, every $\lambda \in [0,\infty]$ obeys
\begin{equation}\label{eq:gap_bracket}
\widetilde{\Omega}(k^{-1}) \;\le\; \Delta_\lambda(k)
\;\le\; \bigl(2.31100392\ldots + o(1)\bigr)\,k^{-1/2}.
\end{equation}
In particular, $H_\lambda$ is gapless for all $\lambda \in [0,\infty]$, and whenever the
limiting dynamical critical exponent
$z_{\mathrm{dyn}}(\lambda) := \lim_{k\to\infty} -\log\Delta_\lambda(k)/\log k$ exists,
it must lie in $[\tfrac{1}{2}, 1]$.
\end{enumerate}
\end{theorem}

\begin{proof}
(1)~Swapping the two children of any internal vertex preserves the depth of every leaf, so
$\IPL(\sigma_v\tau) = \IPL(\tau)$ for all $v \in V_{\mathrm{int}}(\tau)$, giving
$L_\sigma\,\IPL \equiv 0$. For a leaf ($k=1$), $\IPL = 0$; for a composite tree
$\tau = \langle \tau_L, \tau_R\rangle$ of size $k = |\tau_L| + |\tau_R|$, every leaf
increases its depth by $1$ relative to $\tau_L$ or $\tau_R$, so
$\IPL(\tau) = \IPL(\tau_L) + \IPL(\tau_R) + k$. Multiplying by
$4^{-k} x^k = (4^{-|\tau_L|}x^{|\tau_L|})(4^{-|\tau_R|}x^{|\tau_R|})$ and summing over
all composite trees gives
$T = 2AT + D(A^2)$, i.e., $vT = D(A^2)$. Squaring the recursion gives
$\IPL(\tau)^2 = \IPL(\tau_L)^2 + \IPL(\tau_R)^2 + 2\IPL(\tau_L)\IPL(\tau_R)
+ 2k(\IPL(\tau_L)+\IPL(\tau_R)) + k^2$, whose weighted sum is
$V = 2AV + 2T^2 + 4D(AT) + D^2(A^2)$, i.e., $vV = 2T^2 + 4D(AT) + D^2(A^2)$.

For the Pachner Dirichlet form, every undirected rotation edge pairs a tree with a
left-leaning internal edge $\langle\langle A, B\rangle, C\rangle$ to its partner
$\langle A, \langle B, C\rangle\rangle$ with a right-leaning internal edge. Counting only
left-leaning internal edges therefore absorbs the factor $\tfrac{1}{2}$
in~\eqref{eq:dirichlet_forms} identically. Under
$\langle\langle A, B\rangle, C\rangle \mapsto \langle A, \langle B, C\rangle\rangle$,
every leaf in $A$ decreases its depth by $1$, every leaf in $B$ keeps its depth unchanged,
and every leaf in $C$ increases its depth by $1$, so $\Delta_e\IPL = |C| - |A|$ and
$(\Delta_e\IPL)^2 = |A|^2 + |C|^2 - 2|A||C|$. On a composite tree
$\tau = \langle \tau_L, \tau_R\rangle$, left-leaning edges occur inside $\tau_L$, inside
$\tau_R$, or at the root itself whenever $\tau_L = \langle \tau_{LL}, \tau_{LR}\rangle$ is
composite. Summing with weight $4^{-k} x^k$ yields
$U = 2AU + 2A^2 D^2 A - 2A(DA)^2$, i.e., $vU = 2A^2 D^2 A - 2A(DA)^2$.
(The microscopic inputs $L_\sigma\,\IPL = 0$ and $\Delta_e\IPL = |C| - |A|$ are
machine-verified in \texttt{PrimeLeaf2Lean.FiberDynamics} via
\texttt{ipl\_in\_ker\_chiralityLaplacian} and \texttt{ipl\_rotStepWith\_delta};
Appendix~\ref{app:lean}.)

(2)~Because $A = \tfrac{1}{2}(1-v)$ and $D = x\partial_x = -\frac{1-v^2}{2v}\partial_v$
preserves the ring $\mathbb{Q}[v, v^{-1}]$, all three generating functions
$T(x), V(x), U(x) \in \mathbb{Q}[v, v^{-1}]$ are exact \emph{finite Laurent polynomials}
in $v = \sqrt{1-x}$. Substituting $DA = \frac{1-v^2}{4v} = \frac{1}{4}v^{-1} - \frac{1}{4}v$
and $D^2 A = \frac{1}{8}v^{-3} + O(v^{-1})$ into~\eqref{eq:TVU_recurrences} gives
\begin{align*}
T(x) &\;=\; \frac{x A}{2 v^2} \;=\; \frac{1}{4}\,v^{-2} + O(v^{-1}), \\
V(x) &\;=\; \frac{2T^2 + 4D(AT) + D^2(A^2)}{v}
      \;=\; \frac{\tfrac{1}{8}v^{-4} + \tfrac{1}{2}v^{-4} + O(v^{-3})}{v}
      \;=\; \frac{5}{8}\,v^{-5} + O(v^{-4}), \\
U(x) &\;=\; \frac{2A^2 D^2 A - 2A(DA)^2}{v}
      \;=\; \frac{2(\tfrac{1}{4})(\tfrac{1}{8}v^{-3}) + O(v^{-2})}{v}
      \;=\; \frac{1}{16}\,v^{-4} + O(v^{-3}).
\end{align*}
Because each expression is a finite linear combination of powers $v^{-m}$, termwise
binomial extraction ($[x^k]v^{-2} = 1$, $[x^k]v^{-5} = \frac{\Gamma(k+5/2)}{\Gamma(5/2)\Gamma(k+1)}
= \frac{4}{3\sqrt{\pi}}k^{3/2}(1 + O(k^{-1}))$, $[x^k]v^{-4} = k + 1$) divided by
$q_k = \frac{1}{4\sqrt{\pi}}k^{-3/2}(1 + O(k^{-1}))$ immediately yields
$\mathbb{E}[\IPL] = \sqrt{\pi}\,k^{3/2} + O(k)$,
$\mathbb{E}[\IPL^2] = \frac{10}{3}k^3 + O(k^{5/2})$,
$\operatorname{Var}_\mu(\IPL) = (\frac{10}{3} - \pi)k^3 + O(k^{5/2})$, and
$\mathcal{E}_\alpha(\IPL) = \frac{\sqrt{\pi}}{4}k^{5/2} + O(k^2)$.
(For standard unit Brownian excursion area $\mathcal{A}$, whose first two moments are
$\sqrt{\pi/8}$ and $5/12$~\cite{janson2007}, these match the first two moments of the
known distributional limit $\IPL(\tau)/k^{3/2} \Rightarrow 2\sqrt{2}\,\mathcal{A}$~\cite{takacs1991,flajoletlouchard}.)
For every $k \ge 4$, $\IPL$ is nonconstant on $\cT_{2^k}$ (comparing a comb tree with a
tree containing a balanced four-leaf subtree), so $\IPL - \mathbb{E}[\IPL]$ is a nonzero
element of $\operatorname{ran}(\Pi) \cap \mathbf{1}^\perp$. The Rayleigh--Ritz principle
and Theorem~\ref{thm:bush_nni}(3) then give
\[
\Delta_\lambda(k) \;\le\; \delta_k \;\le\; \mathcal{R}(\IPL)
\;=\; \left(\frac{\sqrt{\pi}/4}{\tfrac{10}{3} - \pi} + O(k^{-1/2})\right) k^{-1/2},
\]
proving~\eqref{eq:ipl_upper}.

(3)~In~\cite{alev2026}, the normalized flip chain on triangulations of a convex $(k+1)$-gon
(isomorphic to the Pachner walk on $\cT_{2^k}$ with transition rate $(k-2)^{-1}$ per edge)
is shown via transport flows to have relaxation time $\widetilde{O}(k^2)$, i.e., normalized
spectral gap $\widetilde{\Omega}(k^{-2})$. Multiplying by the regular degree $k - 2$ to
return to the unnormalized Laplacian $L_\alpha$ gives $\Delta_0(k) \ge \widetilde{\Omega}(k^{-1})$,
and combining with $\Delta_0(k) \le \Delta_\lambda(k) \le \delta_k$ and~\eqref{eq:ipl_upper}
establishes~\eqref{eq:gap_bracket}.
\end{proof}

\physread The appearance of $\IPL(\tau)$ in Theorem~\ref{thm:ipl_bound} links the quantum
fiber dynamics of \S\ref{sec:fiber} directly to the depth-redshift Airy boundary layer of
\S\ref{sec:airy}. By the depth-redshift identity (Theorem~6.8 of~\cite{paper1}),
$\prod_{v \in V_{\mathrm{int}}(\tau)} \lfloor\tau_v\rfloor
= \prod_{e \in \operatorname{leaves}(\tau)} p(e)^{d_\tau(e)}$,
which on the prime-power fiber $n = 2^k$ equals $2^{\IPL(\tau)} = \exp\bigl((\log 2)\IPL(\tau)\bigr)$.
Thus the charge $(\log 2)\IPL(\tau)$ is the microscopic observable conjugate to the
depth-redshift coupling $z$ in $G(s,z) = P(s) + G(s+z,z)^2$, while the rescaled variance
$\operatorname{Var}_\mu(\IPL/k^{3/2}) \to \tfrac{10}{3} - \pi$ matches
$\operatorname{Var}(2\sqrt{2}\,\mathcal{A})$ (so $\operatorname{Var}_\mu((\log 2)\IPL)
\sim (\log 2)^2(\tfrac{10}{3} - \pi)k^3$). Direct graph
evaluations of $\operatorname{Var}_\mu(\IPL)$ and $\mathcal{E}_\alpha(\IPL)$ for
$k = 4,\dots,14$ match~\eqref{eq:TVU_recurrences} to better than $10^{-10}$, with
$\sqrt{k}\,\mathcal{R}(\IPL)$ decreasing monotonically from $5.000$ ($k=4$) to $3.462$
($k=12$) and $3.347$ ($k=14$) toward $2.3110039\ldots$

\subsection{Symmetry breaking, certified spectra, and large-\texorpdfstring{$k$}{k} scaling}

At $\lambda = 0$, the associahedron $1$-skeleton on $\cT_{2^k}$ is isomorphic to the flip
graph on triangulations of a convex $(k+1)$-gon and therefore carries dihedral symmetry
$D_{k+1}$. Numerically at $k = 12$ ($\dim = 58{,}786$), the first twelve positive
eigenvalues of $L_\alpha$ occur in six consecutive doublets,
\[
0.29623\,(\times 2),\quad 0.46745\,(\times 2),\quad 0.60381\,(\times 2),\quad
0.70525\,(\times 2),\quad 0.70805\,(\times 2),\quad 0.75829\,(\times 2),
\]
before the first singlet at $0.85146$. Switching on chirality $\lambda > 0$ breaks dihedral $D_{k+1}$ invariance for every
$k \ge 4$ while preserving global mirror parity $\mathbb{Z}_2 = \{I, M\}$: rotating a
fan triangulation of the $(k+1)$-gon from a root edge incident to the fan vertex (a comb
tree, which has exactly one trivial swap at its unique cherry) to a root edge giving a
$(2, k - 2)$ split (which has at least two trivial cherry swaps, plus the root swap when
$k = 4$) changes the diagonal degree of $L_\sigma$ (number of nontrivial swaps), whereas
$M$ commutes with both $L_\alpha$ and $L_\sigma$. All mirror-odd modes are pushed above
$2\lambda$ by~\eqref{eq:odd_gap}. While the ground-state gap becomes simple and mirror-even
across all $45$ positive-$\lambda$ certificates in Table~\ref{tab:fiber_gaps}, breaking
$D_{k+1}$ does not preclude accidental higher-level degeneracies at isolated couplings (for
instance, at $k = 5$ and $\lambda = 2$, $H_2$ has a two-dimensional mirror-odd eigenspace
at $E = 8$, verified by exact integer multiplication, mirror-parity check, and exact
rational rank-$12$ elimination of $H_2 - 8I$ in \texttt{tests/test\_paper2.py}). Numerically at $k = 12$ and $\lambda = 1$, the first
eight positive energies in units of $\Delta_1(12) = 0.64800$ are simple and mirror-even:
\[
(1,\; 1.65631,\; 1.86285,\; 2.19721,\; 2.51059,\; 2.57624,\; 2.60032,\; 2.73199).
\]
As a trial observable, $\IPL$ has strong overlap with the Fiedler eigenstate of $H_1$
($|\operatorname{corr}(\IPL)| = 0.803$ at $k = 12$, zero correlation with left--right leaf
asymmetry, though this does not make $\IPL$ an eigenmode), and the Fiedler chirality
fraction $\langle L_\sigma\rangle/\Delta_1$ drops slightly from $0.085$ ($k=12$) to $0.082$
($k=14$). Full sparse trace moments of the bulk density of states at $k = 12$ give
$(\text{mean}, \text{std}, \text{skew}, \text{kurtosis}) = (10, \sqrt{10}, 0, 2.5857)$ for
$L_\alpha$ (mean and variance $k - 2$ by $(k-2)$-regularity and simplicity) versus
$(17.5987, 4.7157, -0.1043, 2.7137)$ for $H_1$, as chiral excitations move into the upper bulk.

\begin{table}[htbp]
\centering\scriptsize
\caption{Spectral gaps $\Delta_\lambda(k)$ of $H_\lambda = L_\alpha + \lambda L_\sigma$
and the bush quotient $\delta_k = \Delta_\infty(k)$. All $54$ entries for $4 \le k \le 12$
and $\lambda \in \{0, 0.1, 0.5, 1, 2, 5\}$ are rigorously isolated to $10^{-35}$ via exact
rational Schur complements (Appendix~\ref{app:verification}), certifying gap multiplicity
$2$ at $\lambda = 0$ and simple mirror-even gaps at $\lambda > 0$. Rows $k = 13, 14$ use
thick-restart sparse Lanczos converged to residual $\|Hu - \mu u\|_2 \le 4.0 \times 10^{-11}$.}
\label{tab:fiber_gaps}
\setlength{\tabcolsep}{2.8pt}
\begin{tabular}{@{}rrrrrrrrrrr@{}}
\toprule
$k$ & $C_{k-1}$ & $\lambda=0$ & $\lambda=0.1$ & $\lambda=0.5$ & $\lambda=1$ & $\lambda=2$
    & $\lambda=5$ & $\delta_k$ ($W_k$) & $\Delta_0/\Delta_1$ & $\Delta_1/\delta_k$ \\
\midrule
$4$  & $5$       & $1.3819660$ & $1.5642183$ & $2.0000000$ & $2.2087122$ & $2.3466881$ & $2.4376941$ & $2.5000000$ ($2$)    & $0.62569$ & $0.88348$ \\
$5$  & $14$      & $1.0000000$ & $1.1860996$ & $1.5959855$ & $1.7700145$ & $1.8793101$ & $1.9506382$ & $2.0000000$ ($3$)    & $0.56497$ & $0.88501$ \\
$6$  & $42$      & $0.7680411$ & $0.9472342$ & $1.2988086$ & $1.4317428$ & $1.5137394$ & $1.5682346$ & $1.6071665$ ($6$)    & $0.53644$ & $0.89085$ \\
$7$  & $132$     & $0.6165935$ & $0.7885956$ & $1.0903498$ & $1.1952271$ & $1.2597632$ & $1.3034185$ & $1.3353470$ ($11$)   & $0.51588$ & $0.89507$ \\
$8$  & $429$     & $0.5115090$ & $0.6763895$ & $0.9378577$ & $1.0233584$ & $1.0761567$ & $1.1124102$ & $1.1393957$ ($23$)   & $0.49983$ & $0.89816$ \\
$9$  & $1{,}430$ & $0.4350232$ & $0.5930650$ & $0.8222242$ & $0.8939159$ & $0.9384356$ & $0.9693804$ & $0.9927251$ ($46$)   & $0.48665$ & $0.90047$ \\
$10$ & $4{,}862$ & $0.3772139$ & $0.5288011$ & $0.7318742$ & $0.7933785$ & $0.8318046$ & $0.8587816$ & $0.8793465$ ($98$)   & $0.47545$ & $0.90224$ \\
$11$ & $16{,}796$& $0.3321806$ & $0.4777322$ & $0.6595040$ & $0.7132519$ & $0.7470308$ & $0.7709403$ & $0.7893195$ ($207$)  & $0.46573$ & $0.90363$ \\
$12$ & $58{,}786$& $0.2962252$ & $0.4361592$ & $0.6003212$ & $0.6480005$ & $0.6781298$ & $0.6996023$ & $0.7162205$ ($451$)  & $0.45714$ & $0.90475$ \\
\midrule
$13$ & $208{,}012$& $0.2669262$ & ---        & ---         & $0.5938893$ & ---         & $0.6405749$ & $0.6557456$ ($983$)  & $0.44945$ & $0.90567$ \\
$14$ & $742{,}900$& $0.2426385$ & ---        & ---         & $0.5483194$ & ---         & ---         & $0.6049159$ ($2{,}179$)& $0.44251$ & $0.90644$ \\
\bottomrule
\end{tabular}
\end{table}

\begin{figure}[htbp]
\centering
\includegraphics[width=\textwidth]{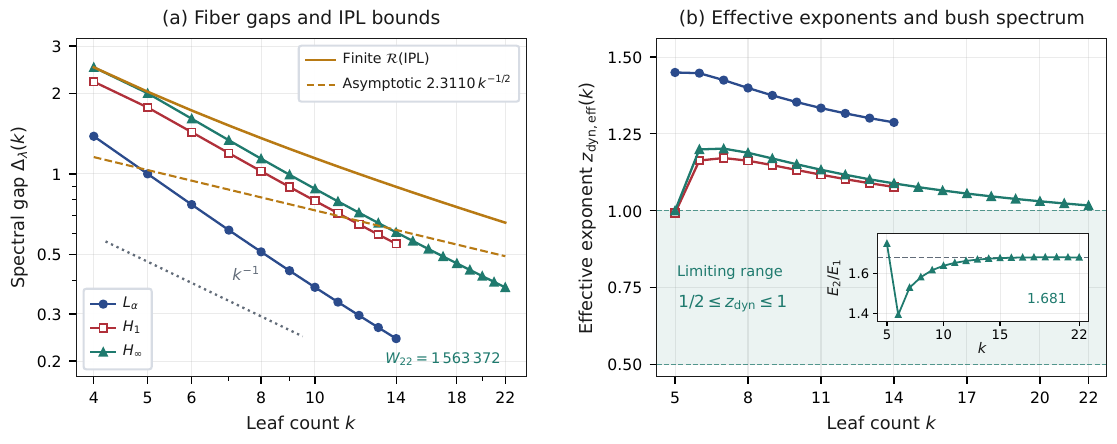}
\caption{Quantum fiber dynamics and collapse onto unordered bushes
(Theorems~\ref{thm:bush_nni}--\ref{thm:ipl_bound}).
\textbf{(a)}~Spectral gaps $\Delta_0(k)$ and $\Delta_1(k)$ ($k \le 14$, rational
Schur-certified through $k = 12$), bush quotient gap $\delta_k$ ($k \le 22$, up to
$W_{22} = 1.56\times 10^6$ states), the finite-$k$ variational Rayleigh quotient
$\mathcal{R}(\IPL)$, the leading asymptote $2.3110\,k^{-1/2}$ of $\mathcal{R}(\IPL)$
(dashed), and a dotted $k^{-1}$ reference slope.
\textbf{(b)}~Finite-size effective dynamical exponents $z_{\mathrm{dyn,eff}}(k)$ for
$L_\alpha$ ($k \le 14$), $H_1$ ($k \le 14$), and $H_\infty$ ($k \le 22$) against the shaded
rigorous limiting interval $[\tfrac{1}{2}, 1]$, with inset showing the measured excited-state
ratio $E_2/E_1$ ($1.681$ at $k = 22$).}
\label{fig:fiber}
\end{figure}

Table~\ref{tab:fiber_gaps} compiles all $54$ gaps for $4 \le k \le 12$ across
$\lambda \in \{0, 0.1, 0.5, 1, 2, 5\}$---each certified to $10^{-35}$ by exact rational
Schur-complement inertia counts and integer Rayleigh-residual checks (excluding any missed
eigenvalue by induction on the root split, Appendix~\ref{app:verification}, and certifying
doublet multiplicity at $\lambda = 0$ via the commuting $(k+1)$-gon rotation $U$ with
rigorous non-collinearity $|\langle u, U u\rangle| < 0.99$, matching $\cos(4\pi/(k+1))$
numerically)---together with thick-restart Lanczos runs up to $k = 14$
($\dim = C_{13} = 742{,}900$). Because $W_k \sim 0.3188\,k^{-3/2}(2.48325\ldots)^k$ grows
exponentially more slowly than $C_{k-1} \sim \pi^{-1/2}k^{-3/2}4^{k-1}$, the bush
representation~\eqref{eq:Hinf_nni} allows us to push sparse Lanczos to $k = 22$
($W_{22} = 1{,}563{,}372$ states, $36{,}321{,}482$ off-diagonal nonzeros and
$37{,}884{,}854$ total nonzeros including the positive diagonal, residual
$\le 1.2\times 10^{-11}$), summarized in Table~\ref{tab:bush_scaling} and
Figure~\ref{fig:fiber}.

\begin{table}[htbp]
\centering\footnotesize
\caption{Large-$k$ bush-quotient spectrum $H_\infty = \Pi L_\alpha \Pi$ on
Wedderburn--Etherington bushes $\cB_{2^k}$ up to $k = 22$ ($1.56 \times 10^6$ states,
Lanczos residual $\le 1.2 \times 10^{-11}$). Across $k = 18,\dots,22$, the measured ratio
$E_2/E_1$ lies in $[1.68079, 1.68152]$ (cf.\ $E_2/E_1 = 1.66841$ on $H_1$ at $k = 14$), while
$z_{\mathrm{dyn,eff}}(k)$ falls monotonically from its peak $1.20195$ at $k = 7$.}
\label{tab:bush_scaling}
\setlength{\tabcolsep}{6pt}
\begin{tabular}{@{}rrrrr@{}}
\toprule
$k$ & $W_k = \dim(\operatorname{ran}\Pi)$ & $\delta_k = E_1(H_\infty)$
    & $z_{\mathrm{dyn,eff}}(k) = -\dfrac{\log(\delta_k/\delta_{k-1})}{\log(k/(k-1))}$
    & $E_2(H_\infty)/E_1(H_\infty)$ \\
\midrule
$12$ & $451$         & $0.7162205$ & $1.11690$ & $1.66347$ \\
$14$ & $2{,}179$     & $0.6049159$ & $1.08873$ & $1.67449$ \\
$16$ & $10{,}905$    & $0.5242837$ & $1.06567$ & $1.67941$ \\
$18$ & $56{,}011$    & $0.4632240$ & $1.04659$ & $1.68126$ \\
$19$ & $127{,}912$   & $0.4379371$ & $1.03825$ & $1.68152$ \\
$20$ & $293{,}547$   & $0.4153879$ & $1.03059$ & $1.68148$ \\
$21$ & $676{,}157$   & $0.3951536$ & $1.02353$ & $1.68122$ \\
$22$ & $1{,}563{,}372$& $0.3768940$ & $1.01699$ & $1.68080$ \\
\bottomrule
\end{tabular}
\end{table}

Two conclusions and one caveat emerge from Tables~\ref{tab:fiber_gaps}--\ref{tab:bush_scaling}
and Figure~\ref{fig:fiber}:
\begin{enumerate}
\item \emph{Departure from Paper~1's $8.3/k$ fit and finite-$k$ bush spectrum.}
At $\lambda = 1$, $k\,\Delta_1(k)$ drops monotonically from $8.850$ ($k=5$) through $8.045$
($k=9$) to $7.776$ ($k=12$) and $7.676$ ($k=14$), while $\Delta_1(k)/\delta_k$ rises
smoothly from $0.8835$ ($k=4$) to $0.9064$ ($k=14$), well above the rigorous asymptotic
lower ratio $\tfrac{1}{3}$ of Theorem~\ref{thm:bush_nni}(3). On $H_\infty$, the effective
exponent $z_{\mathrm{dyn,eff}}(k)$ falls monotonically from $1.202$ ($k=7$) to $1.017$
($k=22$), while the first excited-state ratio $E_2/E_1$ stays within $[1.68079, 1.68152]$
across $k = 18,\dots,22$ (tracking $E_2/E_1 = 1.66841$ on $H_1$ at $k = 14$), though
convergence of $E_2/E_1$ as $k \to \infty$ remains unproved.
\item \emph{Pre-asymptotic drift and Aldous's $z_{\mathrm{dyn}} = \tfrac{1}{2}$ conjecture.}
Finite-size extrapolations of $z_{\mathrm{dyn,eff}}(k)$ exhibit strong pre-asymptotic drift
and dependence on the extrapolation scheme. For instance, Bulirsch--Stoer extrapolations in $x_k = 1/k$ across
$\omega \in \{0.5, 0.75, 1.0, 1.25, 1.5\}$ give $0.819$, $0.824$, $0.836$, $0.848$, and
$0.861$ for $H_\infty$ on $k = 16,\dots,22$, versus $0.954$, $1.001$, $1.040$, $1.073$,
and $1.109$ for $L_\alpha$ on $k = 10,\dots,14$ (while
$\Delta_0(k)/\Delta_1(k)$ drops from $0.626$ at $k = 4$ to $0.443$ at $k = 14$). Likewise,
using the geometric-midpoint variable $K := \sqrt{k(k-1)}$ on $L_\alpha$ through $k = 12$,
the two-point linear $1/K$ Richardson intercept ($k = 11, 12$) gives $1.1354$ and the
five-point quadratic $1/K$ least-squares intercept ($k = 8,\dots,12$) gives $1.0696$
(checked in the offline \texttt{pytest} suite), both lying above the rigorous asymptotic
upper bound $z_{\mathrm{dyn}}(0) \le 1$ of Theorem~\ref{thm:ipl_bound}(3). Moreover,
Aldous's relaxation conjecture for the triangulation flip walk~\cite{aldous1994,alev2026}
predicts $\Delta_0(k) = \Theta(k^{-1/2})$. If Aldous's conjecture holds, then
Theorem~\ref{thm:ipl_bound} and $\Delta_0 \le \Delta_\lambda \le \delta_k$ force
$z_{\mathrm{dyn}}(\lambda) = \tfrac{1}{2}$ for every $\lambda \in [0,\infty]$, making both
the apparent $z_{\mathrm{dyn}} \approx 0.8$ crossover of $H_\infty$ and the drift of
$\Delta_0/\Delta_1$ slow finite-size effects. We therefore keep both the exact value of
$z_{\mathrm{dyn}}(\lambda) \in [\tfrac{1}{2}, 1]$ and the $\lambda = 0$ versus $\lambda > 0$
comparison open.
\end{enumerate}

\clearpage
\section{Complex-plane pole condensation and half-Riemann branch cuts}\label{sec:poles}

In Sections~\ref{sec:entanglement} and~\ref{sec:fiber}, the Catalan square root
$\sqrt{1 - x}$ governed the static root-cut split distribution and the path-length moments
on a fixed integer fiber $n = \lfloor\tau\rfloor$. Summing over all prime labels now weights
each leaf by Fr\"oberg's prime zeta function $P(s) = \sum_{\ell\in\PP}\ell^{-s}$~\cite{froberg}
and evaluates the Catalan generating function at $x = 4P(s)$, recovering the tree-level
partition function $Z_\cT(s) = A(4P(s)) = \tfrac{1}{2}(1 - \sqrt{1 - 4P(s)})$ for
$\operatorname{Re} s > \sigma^*$. Turning on the quantized loop coupling $h = -1/N$
of~\cite{paper1} replaces the square-root branch cut $P(s) \in [\tfrac{1}{4}, \infty)$ by
the rational Laguerre ladder $Z_N(P(s))$, whose complex $s$-plane poles are the preimages
of $N - 1$ real targets $P_m^{(N)} > \tfrac{1}{4}$. Tracing where these poles accumulate
as $N \to \infty$ therefore links the local Laguerre soft edge to the global analytic
continuation of $P(s)$ across $\operatorname{Re} s = 1$ and $\operatorname{Re} s = \tfrac{1}{2}$.

To avoid symbol collisions throughout Sections~\ref{sec:poles} and~\ref{sec:airy}, we
reserve $\ell \in \PP$ for primes, $p \in [\tfrac{1}{4}, \infty)$ for real target values in
the $P$-plane, $m \ge 1$ for the M\"obius summation index, and $a_1 > a_2 > \cdots$ for the
negative zeros of the Airy function $\Ai$, with $a_1 = -2.338107410459767\ldots$ (this use
of $a_m$ is local to Sections~\ref{sec:poles} and~\ref{sec:airy}). A \emph{simple tree zero}
is a point $s_0$ on a chosen analytic sheet where $P(s_0) = \tfrac{1}{4}$ and
$q_0 := -P'(s_0) \ne 0$; on the real axis we write $s_0 = \sigma^*$ and $q_0 = q_*$. We
follow three representative germs from~\cite{paper1} (fixing the initial sheet by horizontal
continuation from $\operatorname{Re} s > 1$, with final digits rounded):
\[
\begin{tabular}{@{}lrr@{}}
\toprule
Germ & $s_0$ & $q_0 = -P'(s_0)$ \\
\midrule
$\sigma^*$ & $2.597385127135$ & $0.230054805474$ \\
$s_1^{(>1)}$ & $1.544270143918 + 10.012246165358i$ & $0.175422417999 + 0.110092391099i$ \\
$s_1^{\mathrm{crit}}$ & $0.753876143264 + 7.766682055872i$ & $0.053815872431 - 0.285572284525i$ \\
\bottomrule
\end{tabular}
\]

\subsection{The Laguerre soft edge at a simple tree zero}

At quantized loop parameter $h = -1/N$, the rational loop-Dyson--Schwinger solution
of~\cite[Theorem~6.11]{paper1} is
\begin{equation}\label{eq:p2_ladder}
  Z_N(P) \;=\; P\,\frac{L_{N-1}^{(0)}(X)}{L_{N-1}^{(1)}(X)},
  \qquad X \;=\; \frac{N}{P},
  \qquad N \ge 2.
\end{equation}
List the positive simple zeros of $L_{N-1}^{(1)}$ as
$0 < \xi_1^{(N)} < \cdots < \xi_{N-1}^{(N)}$ and define the real target poles
$P_m^{(N)} := N/\xi_{N-m}^{(N)}$ ($1 \le m \le N-1$). While~\cite[eq.~(6.15)]{paper1}
noted the leading $N^{-2/3}$ scaling of the first target, the following theorem derives
the sharp two-term Plancherel--Rotach edge in this normalization
(cf.~\cite[\S18.16(iv)]{nistdlmf}), proving in particular that exact centering at the
turning point $X = 4N$ makes the $N^{-1}$ shift vanish identically, and transports every
edge pole conformally to every simple tree zero in the half-plane and critical strip.

\begin{theorem}[Laguerre soft edge and complex-plane transport]\label{thm:laguerre_edge}
For fixed $m \ge 1$ as $N \to \infty$, the $m$th smallest pole of $Z_N(P)$ satisfies
\begin{equation}\label{eq:p2_edge}
 P_m^{(N)} \;=\; \frac{1}{4}
  + \frac{|a_m|}{4 \cdot 2^{2/3}}\,N^{-2/3}
  + \frac{a_m^2}{5 \cdot 2^{4/3}}\,N^{-4/3}
  + O_m(N^{-2}).
\end{equation}
In particular, the $N^{-1}$ coefficient vanishes identically. Moreover, at every simple
tree zero $s_0$ (including those in $\operatorname{Re} s > 1$ and in
$\tfrac{1}{2} < \operatorname{Re} s < 1$), there is a unique nearby simple pole
$s_m^{(N)}(s_0)$ of $Z_N(P(s))$ over $P_m^{(N)}$ for all sufficiently large $N$. Setting
$d_m := P_m^{(N)} - \tfrac{1}{4}$, it satisfies
\begin{align}
 s_m^{(N)}(s_0) - s_0
 &\;=\; \frac{d_m}{P'(s_0)}
   - \frac{P''(s_0)\,d_m^2}{2 P'(s_0)^3} + O_{m,s_0}(N^{-2}) \notag\\
 &\;=\; \frac{|a_m|}{4 \cdot 2^{2/3} P'(s_0)}\,N^{-2/3}
   + O_{m,s_0}(N^{-4/3}).\label{eq:p2_lift}
\end{align}
\end{theorem}

\begin{proof}
For $L = L_{N-1}^{(1)}$, the Laguerre differential equation $XL'' + (2-X)L' + (N-1)L = 0$
and the derivative identity $(XL)' = N L_{N-1}^{(0)}$ follow directly from the Laguerre
power-series coefficients. Denoting $X$-derivatives by primes, we obtain
\begin{equation}\label{eq:p2_linear}
 Y \;=\; X e^{-X/2} L,
 \qquad
 Y'' \;=\; \left(\frac{1}{4} - \frac{N}{X}\right) Y,
 \qquad
 Z_N \;=\; \frac{1}{2} + \frac{Y'}{Y}.
\end{equation}
Because $Y$ solves a second-order linear ODE, $Y$ and $Y'$ cannot vanish simultaneously
at any positive zero, so no pole-zero cancellation occurs in~\eqref{eq:p2_ladder}.
The zeros of $L$ are positive and simple by orthogonality with weight $X e^{-X}$ on
$(0, \infty)$. None lies in $[4N, \infty)$, since integrating $YY''$ from any such zero
to $+\infty$ yields $-\int (Y')^2 = \int (\tfrac{1}{4} - N/X) Y^2 \ge 0$, a contradiction.
Set
\begin{equation}\label{eq:p2_V}
 \eta \;:=\; (16N)^{-1/3},
 \qquad
 X \;=\; 4N + \frac{t}{\eta},
 \qquad
 V_N(t) \;:=\; \frac{Y(X)}{Y(4N)},
 \qquad
 V_N'' \;=\; \frac{t}{1 + 4\eta^2 t}\,V_N,
\end{equation}
where derivatives of $V_N$ are taken with respect to $t$. For each fixed $N$, $V_N(t)$ is
a polynomial times $e^{-t/(2\eta)}$; hence $V_N(t)$ and $V_N'(t)$ decay exponentially as
$t \to +\infty$, and on $[0, \infty)$ the function $V_N$ is positive, convex, and bounded
above by $V_N(0) = 1$.

Write $\Phi(t) := \Ai(t)/\Ai(0)$ and define
\[
 B_1(t) \;:=\; \frac{4}{5}\bigl(t\,\Phi(t) - t^2\,\Phi'(t)\bigr),
 \qquad
 H \;:=\; \Phi + \eta^2 B_1,
 \qquad
 Q_N(t) \;:=\; \frac{t}{1 + 4\eta^2 t}.
\]
Direct differentiation using $\Phi'' = t\Phi$ gives $B_1'' - t B_1 = -4 t^2 \Phi$, and
therefore
\[
 H'' - Q_N H \;=\; \frac{4\eta^4 t^2}{1 + 4\eta^2 t}\bigl(B_1 - 4t\,\Phi\bigr).
\]
Both $H$ and $V_N$ equal $1$ at $t = 0$, and both decay exponentially with their first
derivatives as $t \to +\infty$. Integrating the Wronskian identity
$(V_N H' - V_N' H)' = V_N(H'' - Q_N H)$ over $[0, \infty)$ therefore yields
$V_N'(0) - H'(0) = O(\eta^4)$, fixing the homogeneous perturbation component. On any fixed
compact complex disk, $Q_N(t)$ is uniformly bounded for large $N$ and the forcing residual
is $O(\eta^4)$. Integrating the first-order system for $(V_N - H, V_N' - H')$ along radial
segments and applying Gronwall's inequality gives, locally uniformly with one derivative,
\begin{equation}\label{eq:p2_V_exp}
 V_N \;=\; \Phi + \eta^2 B_1 + O(\eta^4).
\end{equation}

Applying Rouch\'e's theorem on disjoint small circles around $a_1, \dots, a_m$ isolates a
unique simple zero $t_m$ of $V_N$ near each $a_m$, while uniform convergence on the
intervening real intervals and positivity on $[0,\infty)$ preserve their ordering.
Simplicity gives $t_m - a_m = O_m(\eta^2)$, and a second-order Taylor expansion using
$\Phi(a_m) = 0$ gives
\[
 t_m \;=\; a_m - \eta^2\,\frac{B_1(a_m)}{\Phi'(a_m)} + O_m(\eta^4)
     \;=\; a_m + \frac{4}{5}\,a_m^2\,\eta^2 + O_m(\eta^4).
\]
Converting back to $X = 4N + t/\eta$ yields
$\xi_{N-m}^{(N)} = 4N + 2^{4/3} a_m N^{1/3} + \tfrac{2^{2/3}}{5} a_m^2 N^{-1/3} + O_m(N^{-1})$.
Inverting $P_m^{(N)} = N/\xi_{N-m}^{(N)}$ gives
\[
 P_m^{(N)} \;=\; \frac{1}{4(1 + 4\eta^2 t_m)}
 \;=\; \frac{1}{4} - a_m\eta^2 + \frac{16}{5}\,a_m^2\eta^4 + O_m(\eta^6).
\]
Because the turning point sits at $4N$ and the rescaled perturbation starts at $\eta^2$,
no $N^{-1}$ term appears, proving~\eqref{eq:p2_edge}. Taylor expansion of the local
analytic inverse of $P$ around $s_0$ (where $P'(s_0) \ne 0$) establishes~\eqref{eq:p2_lift}.
\end{proof}

Table~\ref{tab:p2_first} tracks the leading pole $s_1^{(N)}(s_0)$ at selected orders $N$
along each of the three lifts; the full leading-pole grid ($2 \le N \le 40$ and
$N = 10^6$) is archived in \texttt{laguerre\_first\_poles.csv}, while
\texttt{laguerre\_poles.csv} archives all $N - 1$ poles per lift for the six orders
$N \in \{2, 3, 5, 10, 20, 40\}$ ($222$ records in \texttt{data/}). Dividing the measured
displacement $s_1^{(N)} - s_0$
at $N = 10^6$ by the leading $N^{-2/3}$ term in~\eqref{eq:p2_lift} confirms both scale
and complex phase: in column order, the ratios are
\[
 1.00002861,
 \qquad
 0.99999388 + 0.00001296i,
 \qquad
 0.99995563 - 0.00006830i.
\]

\begin{table}[htbp]
\centering\footnotesize
\caption{Leading poles $s_1^{(N)}(s_0)$ on the three selected lifts at representative loop
orders $N$ (rounded to eight decimal places; the complete leading-pole grid for
$2 \le N \le 40$ plus $N = 10^6$ is archived in \texttt{data/laguerre\_first\_poles.csv},
and all $222$ poles for $N \in \{2, 3, 5, 10, 20, 40\}$ in \texttt{data/laguerre\_poles.csv}).
The final row uses the largest eigenvalue of the Laguerre Jacobi matrix $J_N$.}
\label{tab:p2_first}
\setlength{\tabcolsep}{6pt}
\begin{tabular}{@{}rrrr@{}}
\toprule
$N$ & $\sigma^*$ & $s_1^{(>1)}$ & $s_1^{\mathrm{crit}}$ \\
\midrule
$2$    & $1.39943333$ & $0.48208451 + 10.45198226i$ & $0.37492480 + 7.15770355i$ \\
$3$    & $1.71148619$ & $0.75896753 + 10.38217183i$ & $0.49197995 + 7.27398139i$ \\
$5$    & $1.99151399$ & $1.00445946 + 10.29642257i$ & $0.59323797 + 7.39948233i$ \\
$10$   & $2.22994288$ & $1.21280362 + 10.20167739i$ & $0.66999754 + 7.52429270i$ \\
$20$   & $2.37136794$ & $1.33787700 + 10.13521955i$ & $0.70850151 + 7.60879216i$ \\
$30$   & $2.42653557$ & $1.38731708 + 10.10713152i$ & $0.72163484 + 7.64441222i$ \\
$40$   & $2.45710004$ & $1.41492370 + 10.09103726i$ & $0.72838571 + 7.66488087i$ \\
\midrule
$10^6$ & $2.59722506$ & $1.54411955 + 10.01234067i$ & $0.75385267 + 7.76655754i$ \\
\bottomrule
\end{tabular}
\end{table}

\subsection{M\"obius-signed branch-cut endpoints and Arb-certified continuation}

To determine where the branch cuts $P(s) \in [\tfrac{1}{4}, \infty)$ travel globally once
$P(s)$ is analytically continued into the critical strip, we pass from the Dirichlet series
to the M\"obius-inverted Euler product representation~\cite{froberg}
\begin{equation}\label{eq:p2_mobius}
 P(s) \;=\; \sum_{m=1}^\infty \frac{\mu(m)}{m}\log\zeta(ms),
\end{equation}
defined initially in $\operatorname{Re} s > 1$ with logarithms tending to zero as
$\operatorname{Re} s \to +\infty$. On any compact subset of $\operatorname{Re} s > 0$,
only finitely many terms require analytic continuation because the remaining tail
converges normally (Appendix~\ref{app:verification}). By a \emph{cut} (or \emph{real-target
lift}) we mean a continuous lift $s(p)$ of $p \in [\tfrac{1}{4}, \infty)$ under $P$ along
which the logarithms are continued continuously; a finite limit $e = \lim_{p\to+\infty} s(p)$
in $\operatorname{Re} s > 0$ is called a \emph{logarithmic endpoint}. Throughout, $\rho$
denotes a nontrivial zero of $\zeta$, and $\rho_1, \rho_2, \dots$ index the simple
critical-line zeros in order of increasing positive height (unconditionally well-defined
well beyond the heights considered here and certified in Arb via \texttt{acb.zeta\_zero}).

\begin{theorem}[M\"obius-signed endpoints and two Arb-certified lifts]\label{thm:branch_cuts}
\leavevmode
\begin{enumerate}
\item[(a)] \emph{Analytic endpoint classification.} For $e \in \CC$ with
$\operatorname{Re} e > 0$, define the net M\"obius logarithmic order
\[
 b(e) \;:=\; \sum_{m=1}^\infty \frac{\mu(m)}{m}\,\operatorname{ord}_{w=me}\zeta(w),
\]
where the pole at $w = 1$ has order $-1$. Then $\operatorname{Re} P(s) \to +\infty$ as
$s \to e$ if and only if $b(e) < 0$. Consequently, every logarithmic endpoint in
$\operatorname{Re} s > 0$ belongs to the candidate set
\[
 \{1/m : \mu(m) = +1\} \;\cup\; \{\rho/m : \mu(m) = -1\}.
\]
In particular, no real-target lift can have a logarithmic endpoint on the critical line
$\operatorname{Re} s = \tfrac{1}{2}$.
\item[(b)] \emph{Computer-assisted certification of two complex lifts.}
Along the lifts starting from $s_1^{(>1)}$ and $s_1^{\mathrm{crit}}$, the abscissa
$\operatorname{Re} s(p)$ decreases strictly for all $p \in [\tfrac{1}{4}, \infty)$ with no
intervening critical point ($P'(s) \ne 0$). The endpoints are $\rho_2/2$ and $\rho_1/2$,
respectively, both lying on $\operatorname{Re} s = \tfrac{1}{4}$. The lift from
$s_1^{(>1)}$ crosses $\operatorname{Re} s = 1$ and then $\operatorname{Re} s = \tfrac{1}{2}$,
while the lift from $s_1^{\mathrm{crit}}$ starts inside the critical strip and crosses
$\operatorname{Re} s = \tfrac{1}{2}$; all three crossings are transverse. Conjugate
statements hold at negative imaginary part.
\end{enumerate}
\end{theorem}

\begin{proof}
(a)~Near any $e$ with $\operatorname{Re} e > 0$, only finitely many terms in~\eqref{eq:p2_mobius}
are singular. Factoring each singular zeta factor into a power of $(s - e)$ times a
nonvanishing holomorphic unit gives, on any local slit sector,
$P(s) = b(e)\log(s - e) + H_e(s)$ with $H_e$ holomorphic at $e$. Monodromy shifts only the
imaginary part of $P(s)$, so $b(e) < 0$ is necessary and sufficient for
$\operatorname{Re} P(s) \to +\infty$ as $s \to e$, which requires at least one negative
summand in $b(e)$ (accounting automatically for any possible coincidence among scaled
singularities).

On the critical line $\operatorname{Re} s = \tfrac{1}{2}$, every term with $m \ge 3$ is
holomorphic because $\operatorname{Re}(ms) \ge \tfrac{3}{2} > 1$. For $m = 2$, the
nonvanishing of $\zeta(w)$ on $\operatorname{Re} w = 1$~\cite[\S25.10]{nistdlmf} leaves
the pole at $2s = 1$ ($s = \tfrac{1}{2}$) as the sole singularity, where $\mu(2) = -1$
and $\zeta(\tfrac{1}{2}) \ne 0$ (verified directly from the alternating Dirichlet eta
series) yield $b(\tfrac{1}{2}) = +\tfrac{1}{2} > 0$. At any Riemann zero $\rho$ on
$\operatorname{Re} s = \tfrac{1}{2}$, $\mu(1) = +1$ gives $b(\rho) = \operatorname{ord}_\rho\zeta \ge 1 > 0$.
In both cases $\operatorname{Re} P(s) \to -\infty$, while at every other point on
$\operatorname{Re} s = \tfrac{1}{2}$ the real part stays locally bounded. This proves~(a).
(A lift meeting a finite critical point $P'(s) = 0$ may branch into multiple continuations,
a separate phenomenon from termination as $p \to +\infty$.)

(b)~To certify the two complex lifts rigorously through their logarithmic endpoints, we
remove the singular $m = 2$ logarithm prior to bounding derivatives. On each certified
cover, set
\begin{equation}\label{eq:p2_regular}
 R(s) \;:=\; \sum_{m \ne 2} \frac{\mu(m)}{m}\log\zeta(ms),
 \qquad
 F(s) \;:=\; \zeta(2s)\,e^{-2R(s)}.
\end{equation}
Then $F = e^{-2P}$ on the starting branch and $F$ is holomorphic across the proposed
endpoint $e \in \{\rho_1/2, \rho_2/2\}$, while all remaining logarithmic arguments maintain
strictly positive real part across the cover. The Arb interval verifications of
Appendix~\ref{app:verification} isolate each initial tree zero, pin its branch via a
horizontal path from $\operatorname{Re} s > 1$, and enclose the corresponding half-zero
$\rho_j/2$.

Global inversion across the rectangle chain proceeds as follows. On each rectangle
$[l, d] \times [y - b, y + b]$ with center abscissa $x$ and half-width
$h = \max(x - l, d - x)$, the verified Arb enclosures establish
\begin{equation}\label{eq:p2_boxes}
 m_{\mathrm{box}} \;:=\; \inf\operatorname{Re} F' \;>\; 0,
 \qquad
 |\operatorname{Im} F(x + iy)| + h\sup|\operatorname{Im} F'| \;<\; b\,m_{\mathrm{box}}.
\end{equation}
Specifically, $381$ rectangles with $m_{\mathrm{box}} > 0.1561$ cover the exterior lift
from $s_1^{(>1)}$, and $1{,}388$ rectangles with $m_{\mathrm{box}} > 0.0473$ cover the
strip lift from $s_1^{\mathrm{crit}}$. At every abscissa $\sigma \in [l, d]$, the second
inequality bounds $|\operatorname{Im} F(\sigma + iy)| < b\,m_{\mathrm{box}}$; since
$\partial_\eta \operatorname{Im} F(\sigma + i\eta) = \operatorname{Re} F' \ge m_{\mathrm{box}} > 0$,
there is a unique zero $y(\sigma) \in (y - b, y + b)$ of $\operatorname{Im} F(\sigma + i\eta)$.
Adjacent rectangles share a vertical boundary whose ordinate intervals overlap, and strict
monotonicity on the union forces the roots on the shared face to coincide. Patching yields
a single analytic graph $s(\sigma) = \sigma + i y(\sigma)$ connecting the enclosed germ
to the enclosed endpoint, satisfying
\[
 y'(\sigma) \;=\; -\frac{\operatorname{Im} F'(s)}{\operatorname{Re} F'(s)},
 \qquad
 \frac{d}{d\sigma}\operatorname{Re} F(s(\sigma))
 \;=\; \frac{|F'(s)|^2}{\operatorname{Re} F'(s)} \;>\; 0.
\]
Hence $F$ traverses $(0, e^{-1/2}]$ bijectively and strictly monotonically between the
endpoint and the germ. On this curve, the continuous branch of $P(s)$ equals
$-\tfrac{1}{2}\log F(s)$ because the difference lies in $\pi i \mathbb{Z}$, varies
continuously, and vanishes at the germ---recovering the exact sheet lost on
exponentiation. Consequently $P' = -F'/(2F) \ne 0$ and
$d\sigma/dp = -2F\operatorname{Re} F'/|F'|^2 < 0$, establishing~(b).
\end{proof}

\begin{figure}[htbp]
\centering
\includegraphics[width=\linewidth]{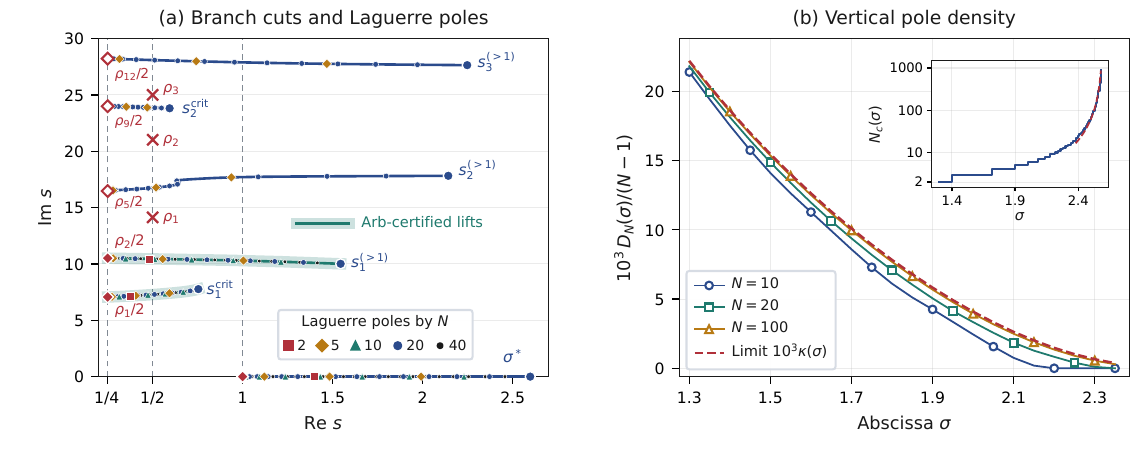}
\caption{Inverse images of the Catalan branch cut and Laguerre pole statistics
(Theorems~\ref{thm:laguerre_edge}--\ref{thm:pole_density}).
\textbf{(a)}~Real-target lifts $P(s) \in [\tfrac{1}{4}, \infty)$ and Laguerre poles by
loop order $N$. Teal bands highlight the two Arb-certified complex lifts
($s_1^{(>1)} \to \rho_2/2$ and $s_1^{\mathrm{crit}} \to \rho_1/2$, solid red diamonds),
which pierce $\operatorname{Re} s = \tfrac{1}{2}$ transversely while avoiding the Riemann
zeros $\rho_1, \rho_2, \rho_3$ (crosses). For the three uncertified traces
($s_2^{(>1)}, s_2^{\mathrm{crit}}, s_3^{(>1)}$), open red diamonds mark candidate endpoints
and plotted markers show partial numerical pole samples ($N = 5, 20$).
\textbf{(b)}~Rescaled vertical pole density $10^3 D_N(\sigma)/(N - 1)$ on the principal
Dirichlet branch $\operatorname{Re} s > \sigma > 1$ versus the Marchenko--Pastur /
Jessen--Tornehave limit $10^3\kappa(\sigma)$ (dashed); the inset shows the
strict onset step curve $N_c(\sigma)$ against its asymptotic edge guide~\eqref{eq:p2_onset}
(dashed red).}
\label{fig:poles}
\end{figure}

Because $F'(e) \ne 0$ at each certified endpoint $e \in \{\rho_1/2, \rho_2/2\}$, local
inversion yields the doubly rapid exponential approach
\[
 s(p) \;=\; e + \frac{\exp(2R(e))}{2\zeta'(2e)}\,e^{-2p} + O(e^{-4p})
 \qquad (p \to +\infty).
\]
On the real lift, $P'(\sigma) < 0$ and $P(1^+) = +\infty$ analytically connect $\sigma^*$
to $e = 1$, where the simple pole of $\zeta(s)$ gives the slower rate
$s(p) - 1 \sim \exp\bigl(\sum_{m\ge 2}\frac{\mu(m)}{m}\log\zeta(m)\bigr)\,e^{-p}$.
Table~\ref{tab:p2_arcs} and Figure~\ref{fig:poles}(a) juxtapose the three proved arcs
(real axis plus two Arb-certified complex lifts) with three further numerical continuation
traces ($s_2^{(>1)}, s_2^{\mathrm{crit}}, s_3^{(>1)}$), which visually approach
$\rho_5/2, \rho_9/2, \rho_{12}/2$ without yet being enclosed by Arb boxes. Note in
Figure~\ref{fig:poles}(a) that the uncertified numerical trace from $s_2^{(>1)}$ exhibits
a visible near-saddle S-bend near $\operatorname{Re} s \approx 0.63$, $\operatorname{Im} s \approx 17.4$
where $\operatorname{Re} s(p)$ becomes momentarily non-monotonic, highlighting why global
monotonicity cannot be assumed without box certification and why the sign criterion of
Theorem~\ref{thm:branch_cuts}(a) alone does not identify the destination of an arbitrary germ.

\begin{table}[htbp]
\centering\footnotesize
\caption{Six numerical continuations of $P(s) = p \in [\tfrac{1}{4}, \infty)$. The middle
columns list the final target $p_{\mathrm{last}}$ and endpoint distance from the uniform
continuation traces (\texttt{independent\_trace} for the two Arb-certified lifts prior to
polishing; the plotted \texttt{samples} meshes in Figure~\ref{fig:poles}(a) extend to
$p = 5.0$, within $0.07\times 10^{-3}$ of $\rho_1/2$ and $\rho_2/2$).}
\label{tab:p2_arcs}
\setlength{\tabcolsep}{5pt}
\begin{tabular}{@{}lrrrrl@{}}
\toprule
Germ & $\operatorname{Im} s_0$ & $p_{\mathrm{last}}$ &
 $10^3|s_{\mathrm{last}} - e|$ & $e$ & Evidence \\
\midrule
$\sigma^*$            & $0$        & $5.2414$ & $3.88$ & $1$           & Analytic \\
$s_1^{\mathrm{crit}}$ & $7.76668$  & $3.4011$ & $1.66$ & $\rho_1/2$    & Arb \\
$s_1^{(>1)}$          & $10.01225$ & $3.5457$ & $1.24$ & $\rho_2/2$    & Arb \\
$s_2^{(>1)}$          & $17.82247$ & $3.8464$ & $1.28$ & $\rho_5/2$    & Trace only \\
$s_2^{\mathrm{crit}}$ & $23.81558$ & $3.2964$ & $1.25$ & $\rho_9/2$    & Trace only \\
$s_3^{(>1)}$          & $27.64314$ & $3.9981$ & $1.54$ & $\rho_{12}/2$ & Trace only \\
\bottomrule
\end{tabular}
\end{table}

\subsection{Target distribution, vertical pole density, and strict onset}

A regular inverse arc covering the full target range $[\tfrac{1}{4}, \infty)$ carries
$N - 1$ simple poles (one over each Laguerre target; in general, preimages inherit the
local multiplicity of $P$), whereas counting all poles of $Z_N(P(s))$ on the principal
Dirichlet-series branch $\operatorname{Re} s > \sigma > 1$ aggregates all principal-branch
preimages to the right of $\sigma$. For $\sigma > 1$ and fixed $N \ge 2$, define
$D_N(\sigma)$ as the mean vertical density on this Dirichlet-series branch,
$\lim_{T\to\infty} T^{-1}\#\{\text{poles of } Z_N(P(s)) \text{ in } \operatorname{Re} s > \sigma,\,
0 < \operatorname{Im} s < T\}$, counted with multiplicity (sending $T \to \infty$ first,
before $N \to \infty$). Let $\{\omega_\ell\}_{\ell\in\PP}$ be independent uniform random
variables on the unit circle, set $b_\ell := \ell^{-\sigma}$ and
$X_{\sigma,-\ell} := \sum_{j\in\PP\setminus\{\ell\}} b_j\omega_j$, and define for $p > 0$
\begin{equation}\label{eq:p2_disk}
 d_\sigma(p) \;:=\; \frac{1}{2\pi}\sum_{\ell\in\PP} \log\ell\;
 \Pr\bigl\{|X_{\sigma,-\ell} - p| < b_\ell\bigr\}.
\end{equation}

\begin{theorem}[Pole density and strict onset]\label{thm:pole_density}
The empirical target measure $(N - 1)^{-1}\sum_{m=1}^{N-1} \delta_{P_m^{(N)}}$ converges
weakly as $N \to \infty$ to $g(p)\,dp$, where
\[
 g(p) \;=\; \frac{\sqrt{4p - 1}}{2\pi p^2}\,\mathbf{1}_{p > 1/4}
\]
(vanishing for $p \le \tfrac{1}{4}$). Along any compact regular inverse arc, the limiting
pole density per unit arclength is $g(P(s))|P'(s)|$. For every $\sigma \in (1, \sigma^*)$,
the vertical limit $D_N(\sigma)$ exists for each $N \ge 2$ and satisfies
\begin{equation}\label{eq:p2_vertical}
 D_N(\sigma) \;=\; \sum_{m=1}^{N-1} d_\sigma\bigl(P_m^{(N)}\bigr),
 \qquad
 \lim_{N\to\infty} \frac{D_N(\sigma)}{N - 1}
 \;=\; \kappa(\sigma) \;:=\; \int_{1/4}^{P(\sigma)} d_\sigma(p)\,g(p)\,dp.
\end{equation}
Moreover, $D_N(\sigma) = 0$ if and only if $P_1^{(N)} \ge P(\sigma)$ (in particular,
identically for $\sigma \ge \sigma^*$), and the critical onset order
$N_c(\sigma) := \min\{N \ge 2 : D_N(\sigma) > 0\}$ obeys
\begin{equation}\label{eq:p2_onset}
 N_c(\sigma) \;\sim\;
 \left(\frac{|a_1|}{4 \cdot 2^{2/3}\bigl(P(\sigma) - \tfrac{1}{4}\bigr)}\right)^{3/2}
 \qquad (\sigma \uparrow \sigma^*).
\end{equation}
\end{theorem}

\begin{proof}
\emph{Step 1: Marchenko--Pastur target law.}
By the three-term recurrence for $L_{N-1}^{(1)}$, the rescaled zeros $\xi_j^{(N)}/N$ are
the eigenvalues of the $(N - 1) \times (N - 1)$ symmetric tridiagonal Jacobi matrix $J_N$
with diagonal entries $2j/N$ and off-diagonal entries $\sqrt{j(j+1)}/N$ ($1 \le j \le N-1$).
Row-sum bounds confine the spectra uniformly to $[0, 4]$. For fixed integer $d \ge 0$,
expanding $(N - 1)^{-1}\operatorname{tr} J_N^d$ into closed walks of length $d$ with steps
$0, \pm 1$ and discarding the $O(d)$ boundary sites changes the trace by $O_d(1/N)$; at
macroscopic position $u = j/N$, the step weights equal $(2u, u, u)$ up to $O_d(1/N)$, and
selecting closed walks via the constant Fourier mode yields
\[
 \lim_{N\to\infty}\frac{\operatorname{tr} J_N^d}{N - 1}
 \;=\; \int_0^1\!\int_0^\pi (2u + 2u\cos\theta)^d\,\frac{d\theta}{\pi}\,du.
\]
By polynomial density on $[0, 4]$, conditioning on $u$ yields the arcsine density
$(\pi\sqrt{x(4u - x)})^{-1}$ on $0 < x < 4u$; integrating over $u \in [x/4, 1]$ gives the
parameter-$1$ Marchenko--Pastur density $\frac{1}{2\pi}\sqrt{(4 - x)/x}$ on
$(0, 4)$~\cite{marchenkopastur}. Since this law has no atom at $x = 0$, the pushforward
$p = 1/x$ yields $g(p)\,dp$. Pulling back along a regular inverse arc gives arclength
density $g(P(s))|P'(s)|$; in particular, on the real lift,
\[
 g(P(\sigma))\bigl[-P'(\sigma)\bigr]
 \;\sim\; \frac{16 q_*^{3/2}}{\pi}\sqrt{\sigma^* - \sigma}
 \qquad (\sigma \uparrow \sigma^*),
\]
so an edge window of width $N^{-2/3}$ carries $O(1)$ unnormalized pole mass, matching
Theorem~\ref{thm:laguerre_edge}.

\emph{Step 2: Jessen--Tornehave vertical density.}
Fix $p > 0$. On every closed substrip of $\operatorname{Re} s > 1$, the Dirichlet series
$P(s) - p$ is uniformly almost periodic. Write $X_\sigma := \sum_{\ell\in\PP} b_\ell\omega_\ell$
and form its Jessen function $\mathcal{J}_p(\sigma) := \mathbb{E}\log|X_\sigma - p|$.
Vertical translation $s \mapsto s + it$ rotates each prime phase by $-t\log\ell$; because
$\{\log\ell : \ell \in \PP\}$ is linearly independent over $\mathbb{Q}$, Birkhoff/Kronecker
ergodicity identifies long vertical means of continuous torus functionals with Haar
integrals. To handle the logarithmic singularities, average $\log|P(\sigma + it) - p|$
over a unit $t$-segment first: factoring out the finitely many nearby linear zero factors
via Rouch\'e's theorem and using the uniform $L^1$ integrability of $\log|t - a|$ on
bounded intervals shows that the unit-averaged functional is continuous on the phase
torus (no limit function vanishes identically because its right-hand limit is $-p$).
Compactness also bounds the end segments uniformly, so removing the unit smoothing alters
a length-$T$ mean by $O(1/T)$.

The planar laws of $X_\sigma$ and of every deleted sum $X_{\sigma,-\ell}$ have locally
uniformly bounded densities in $\sigma$: retaining any five of the first six prime phases
gives a characteristic function bounded by five factors of $J_0(b_j|u|) = O((1 + |u|)^{-1/2})$
\cite[\S10.17]{nistdlmf}, hence $O((1 + |u|)^{-5/2}) \in L^1(\RR^2)$, and convolution
with the remaining sum preserves this bound. Smoothing $\log|w|$ to
$\tfrac{1}{2}\log(|w|^2 + \delta^2)$ (whose expected gradient norm on $|w| < h$ is $O(h)$
uniformly in $\delta$) justifies differentiating under the expectation: conditioning on
all phases except $\omega_\ell$ gives
\[
 -\mathcal{J}_p'(\sigma)
 \;=\; \sum_{\ell\in\PP} \log\ell\;
 \mathbb{E}\operatorname{Re}\frac{b_\ell\omega_\ell}{X_\sigma - p}
 \;=\; 2\pi\,d_\sigma(p),
\]
since by residues the circular average of $b_\ell\omega_\ell/(w + b_\ell\omega_\ell)$
equals $1$ for $|w| < b_\ell$ and $0$ for $|w| > b_\ell$ (with $|w| = b_\ell$ of
probability zero), and the interchange is dominated by $\sum b_\ell\log\ell < \infty$
and the uniform bound on $\mathbb{E}|X_\sigma - p|^{-1}$.

By the Jessen--Tornehave zero-count theorem~\cite{jessentornehave}, the mean zero density
of $P(s) - p$ in $\sigma < \operatorname{Re} s < b$ equals
$(\mathcal{J}_p'(b) - \mathcal{J}_p'(\sigma))/(2\pi)$. Taking $b$ large enough that
$P(b) < p$ eliminates all zeros to the right of $b$ and gives $\mathcal{J}_p'(b) = 0$
by~\eqref{eq:p2_disk}, so $d_\sigma(p)$ is the exact mean count of $p$-points per unit
positive height. By~\eqref{eq:p2_linear}, each zero of $P - p$ contributes its exact
multiplicity to the pole count of $Z_N(P(s))$, giving the finite-$N$ sum
in~\eqref{eq:p2_vertical}. Each disk probability in~\eqref{eq:p2_disk} is continuous in
$p$ and bounded by $C_\sigma b_\ell^2$, so $d_\sigma(p)$ is bounded, continuous, and
supported on $[0, P(\sigma)]$. Sending $N \to \infty$ (after $T \to \infty$) via weak
convergence of the target measure establishes the integral limit in~\eqref{eq:p2_vertical}.

\emph{Step 3: Strict positivity and critical onset.}
If $0 < p < P(\sigma)$, choose $\sigma' > \sigma$ just below the unique real root of
$P(x) = p$, so $|P(\sigma') - 2^{-\sigma'} - p| < 2^{-\sigma'}$. Aligning finitely many
odd-prime phases and bounding the tail shows that $X_{\sigma',-2}$ visits an arbitrarily
small neighborhood of $P(\sigma') - 2^{-\sigma'}$ with positive probability, giving
$d_\sigma(p) \ge d_{\sigma'}(p) > 0$. Finally, comparing the bottom-right
$(N - 1) \times (N - 1)$ block of $J_{N+1}$ entrywise against $J_N$ (replacing $(j, N)$ by
$(j + 1, N + 1)$) shows that every nonzero entry strictly increases; testing against the
positive Perron--Frobenius top eigenvector proves that $P_1^{(N)}$ decreases strictly to
$\tfrac{1}{4}$. Bracketing $P(\sigma)$ between $P_1^{(N_c)}$ and $P_1^{(N_c - 1)}$ and
applying~\eqref{eq:p2_edge} proves~\eqref{eq:p2_onset}.
\end{proof}

Table~\ref{tab:p2_density} and Figure~\ref{fig:poles}(b) display the convergence of
$D_N(\sigma)/(N - 1)$ to $\kappa(\sigma)$ obtained by radial Bessel inversion
(Appendix~\ref{app:verification}), together with the arclength density on the real lift
and the critical onset step function $N_c(\sigma)$.

\begin{table}[htbp]
\centering\footnotesize
\caption{Vertical pole densities from radial Bessel inversion, per target and per unit
height, compared against the arclength density $-g(P(\sigma))P'(\sigma)$ along the real
lift. Numerical quadrature convergence checks are detailed in Appendix~\ref{app:verification}.}
\label{tab:p2_density}
\setlength{\tabcolsep}{6pt}
\begin{tabular}{@{}rrrrr@{}}
\toprule
$\sigma$ & $D_{40}/39$ & $D_{1000}/999$ & $\kappa(\sigma)$ & $-g(P(\sigma))P'(\sigma)$ \\
\midrule
$1.3$ & $0.0220089851$ & $0.0221840531$ & $0.0221909767$ & $0.5301139303$ \\
$1.6$ & $0.0123113683$ & $0.0126209309$ & $0.0126333714$ & $0.4174489603$ \\
$2.0$ & $0.0037137957$ & $0.0040745009$ & $0.0040890214$ & $0.3451171955$ \\
$2.3$ & $0.0004000357$ & $0.0006452698$ & $0.0006555316$ & $0.2703349810$ \\
\bottomrule
\end{tabular}
\end{table}

\physread Theorems~\ref{thm:laguerre_edge}--\ref{thm:pole_density} separate local
turning-point behavior from global arithmetic continuation in the complex inverse-temperature
plane. Locally at every simple tree zero, the exact Laguerre turning-point centering
($\nu = 4N$ in $L_{N-1}^{(1)}$) yields the $N^{-2/3}$ Airy soft edge with vanishing $N^{-1}$
shift (while shifting $P$ by $c/N$ would preserve the fold yet introduce a nonzero $N^{-1}$
term). Globally, M\"obius inversion constrains where
real-target lifts can end as $p \to +\infty$: because the net logarithmic order $b(e)$ is
strictly positive at every singular point on $\operatorname{Re} s = \tfrac{1}{2}$, no
real-target lift can terminate there (although lifts cross $\operatorname{Re} s = \tfrac{1}{2}$
transversely, as certified for both $s_1^{(>1)} \to \rho_2/2$ and
$s_1^{\mathrm{crit}} \to \rho_1/2$, while the real lift ends at $s = 1$). Confirming an
admissible destination for any specific germ requires an explicit global connection proof.
Meanwhile, Table~\ref{tab:p2_density} contrasts the local arclength density along a single
cut with the principal-branch vertical density $\kappa(\sigma)$ in $\operatorname{Re} s > \sigma > 1$,
which averages rare phase alignments of the Dirichlet series $P(s)$ (note that continued
sheets obtained by monodromy around $1/m$ shift $P$ by $-2\pi i\mu(m)/m$ and are excluded
from the single-valued Dirichlet-branch count $D_N(\sigma)$).

\clearpage
\section{Two Airy limits, loop--redshift matching, and complex angular displacement}\label{sec:airy}

The external path length $\IPL(\tau)$ that supplied the variational bound of
Theorem~\ref{thm:ipl_bound} also plays a central thermodynamic role. In the depth-redshift
partition function of~\cite[Theorem~6.8]{paper1},
\begin{equation}\label{eq:p2_shift}
 G(s, z) \;=\; \sum_{\tau\in\cT}\prod_{e\ \mathrm{leaf}}
   p(e)^{-s - z d_\tau(e)}
       \;=\; P(s) + G(s + z, z)^2,
 \qquad z > 0,
\end{equation}
the total charge conjugate to the depth penalty $z$ is $\sum_e d_\tau(e)\log p(e)$, which
on the prime-power fiber $\cT_{2^k}$ reduces identically to $(\log 2)\IPL(\tau)$. We now
determine how removing the depth regulator ($z \downarrow 0$) resolves the Catalan fold
$P(s_0) = \tfrac{1}{4}$ and compare its double-scaling profile against the $N \to \infty$
Laguerre loop ladder of Section~\ref{sec:poles}.

For fixed $z > 0$, choose a right half-plane where $|P(s)| < \tfrac{1}{8}$. Starting from
$G_0 \equiv 0$, backward iteration $w \mapsto P(s) + w(s+z)^2$ preserves the closed disk
$|w| \le \tfrac{1}{4}$ and contracts uniformly by a factor at most $\tfrac{1}{2}$. Its
unique decaying fixed point $G(s, z)$ is holomorphic there, and finitely many further
backward steps continue $G(\cdot, z)$ holomorphically throughout $\operatorname{Re} s > 1$.
On the real axis these iterates sum the positive tree weights by height, proving absolute
convergence of~\eqref{eq:p2_shift} for $\operatorname{Re} s > 1$. Inside the critical
strip, we follow the same functional recursion along a specified analytic continuation of
$P(s)$.

\subsection{Recessive Airy selection by backward contraction}

Let $\mathcal{M}_0 := \{w - w^2 : |w| < \tfrac{1}{2}\}$ denote the main cardioid of the
Mandelbrot set. The closed disk $|P| \le \tfrac{1}{4}$ lies inside $\mathcal{M}_0$ except
at the cusp $P = \tfrac{1}{4}$, because the attracting fixed point
$(1 - \sqrt{1 - 4P})/2$ has nonnegative Taylor coefficients and reaches $\tfrac{1}{2}$ at
the cusp. Crucially, the disk $|P| \le \tfrac{1}{4}$ guarantees that
$w \mapsto P + w^2$ preserves $|w| \le \tfrac{1}{2}$ even as $P(s + jz)$ varies from step
to step. While Airy boundary layers near algebraic folds are well known for $q$-Catalan
and area-weighted tree recurrences~\cite{richard2005,haugprellberg2015}, the theorem below
handles general analytic prime-zeta input at both real and complex germs, proves recessive
selection purely by contraction, and computes the first subleading correction explicitly.

\begin{theorem}[Recessive redshift limit and first correction]\label{thm:redshift_airy}
Let $s_0$ be a simple tree zero ($P(s_0) = \tfrac{1}{4}$, $q_0 = -P'(s_0) \ne 0$). Suppose
$P$ continues analytically along the horizontal ray $s_0 + [0, \infty)$ from the right,
$|P(s_0 + x)| \le \tfrac{1}{4}$ for all $x \ge 0$, and $\operatorname{Re} q_0 > 0$. Set
$\epsilon := z^{1/3}$, $r := q_0^{1/3}$ (principal cube root, $|\arg r| < \pi/6$),
$\phi_r(t) := \Ai(rt)$, and $L(t) := \Ai'(t)/\Ai(t)$. Then, uniformly on compact
subintervals of $[0, \infty)$,
\begin{align}
 G(s_0 + \epsilon^2 t, z)
   &\;=\; \frac{1}{2} + \epsilon\,u(t) + \epsilon^2\,v(t) + O(\epsilon^3),
   & u(t) &\;=\; r L(rt), \label{eq:p2_red}\\
 v(t) &\;=\; \frac{1}{\phi_r(t)^2}\int_t^\infty
      \phi_r(y)^2\left(\frac{1}{2}\,u''(y) + 2u(y)u'(y)\right)dy.
 \notag
\end{align}
If in addition $|P(s_0 + x)| < \tfrac{1}{4}$ strictly for all $x > 0$, then the same
expansion holds uniformly on compact subsets of the slit domain
\begin{equation}\label{eq:p2_domain}
 \mathcal{D}_r \;:=\; \CC \setminus
  \bigcup_{m\ge 1}\bigl(a_m/r - [0, \infty)\bigr),
\end{equation}
with integration taken horizontally to the right. All three germs of
Section~\ref{sec:poles} satisfy this stronger hypothesis (analytically by monotonicity at
$\sigma^*$, and computer-assisted via Arb ray enclosures for $s_1^{(>1)}$ and
$s_1^{\mathrm{crit}}$; Appendix~\ref{app:verification}). In particular, at the fold $t = 0$,
\begin{equation}\label{eq:p2_fold}
 G(s_0, z) - \frac{1}{2}
 \;=\; c_A\,(q_0 z)^{1/3} + c_{\mathrm{red}}\,(q_0 z)^{2/3} + O(z),
\end{equation}
where the universal constants $c_A := L(0)$ and $c_{\mathrm{red}} := v(0)/r^2$ are given
independently of $P''(s_0)$ by
\begin{align}
 c_A &\;=\; -3^{1/3}\,\frac{\Gamma(2/3)}{\Gamma(1/3)}
       \;=\; -0.729011132947226981\ldots, \notag\\
 c_{\mathrm{red}} &\;=\; \frac{c_A^2}{2}
   + \int_0^\infty\left(\frac{\Ai(y)}{\Ai(0)}\right)^2 L(y)L'(y)\,dy
   \;=\; 0.4896277325050735\ldots \label{eq:p2_U1}
\end{align}
\end{theorem}

\begin{proof}
Write $w_\epsilon(t) := G(s_0 + \epsilon^2 t, z) - \tfrac{1}{2}$ and
$D_\epsilon(t) := P(s_0 + \epsilon^2 t) - \tfrac{1}{4}$. The recursion~\eqref{eq:p2_shift}
takes the exact shifted form
\begin{equation}\label{eq:p2_step}
 w_\epsilon(t) \;=\; D_\epsilon(t) + w_\epsilon(t + \epsilon) + w_\epsilon(t + \epsilon)^2,
\end{equation}
where $D_\epsilon(t) = -q_0 \epsilon^2 t + O(\epsilon^4 |t|^2)$ locally uniformly in
$\epsilon^2 t$. Substituting $\epsilon u(t) + \epsilon^2 v(t)$ cancels the terms of orders
$\epsilon^2$ and $\epsilon^3$ precisely when
\begin{equation}\label{eq:p2_transport}
 u' + u^2 \;=\; q_0 t,
 \qquad
 v' + 2uv \;=\; -\frac{1}{2}\,u'' - 2uu'.
\end{equation}
(The polynomial differential-ring identities for the leading profile and complete
$O(\eta^3)$ second-order Taylor forcing $\eta^3(2U'' - 8UU')$ supporting~\eqref{eq:p2_transport}
are checked in the \texttt{AiryLaguerre} module of \texttt{PrimeLeaf2Lean}; the insertion
of $v$ and remainder bounds are established here. See Appendix~\ref{app:lean},
Table~\ref{tab:p2_lean}.)
Here $\phi_r(t) = \Ai(rt)$ solves $\phi_r'' = q_0 t\phi_r$. To prove that its logarithmic
derivative $u = \phi_r'/\phi_r$ is selected by the true recursion, we suppress the
influence of the terminal data by backward contraction.

\emph{Step 1: Contracting approximation on $[0, \infty)$.}
Because $|\arg r| < \pi/6$, Airy sector asymptotics~\cite[\S\S9.7, 9.9]{nistdlmf} ensure
exponential decay of $\phi_r$ and $\phi_r'$ as $t \to +\infty$. Integrating by parts on
$[t, \infty)$ gives
\[
 -\operatorname{Re}\bigl(\overline{\phi_r(t)}\,\phi_r'(t)\bigr)
 \;=\; \int_t^\infty \bigl(|\phi_r'(y)|^2 + \operatorname{Re}(q_0)\,y\,|\phi_r(y)|^2\bigr)\,dy
 \;>\; 0 \qquad (t \ge 0).
\]
Hence $\phi_r$ never vanishes on $[0, \infty)$, and $\operatorname{Re} u(t) \le -c_0 < 0$
uniformly since $u(t) \sim -\sqrt{q_0 t}$ as $t \to +\infty$. Consequently
$|\phi_r(y)/\phi_r(t)| \le e^{-c_0(y - t)}$ for all $y \ge t \ge 0$, so the integral
defining $v(t)$ converges absolutely, solves~\eqref{eq:p2_transport} by differentiation,
and grows at most polynomially together with every fixed number of derivatives of $u$ and $v$.

Set $T := C\log(1/\epsilon)$ and define the two-term ansatz
$W(t) := \tfrac{1}{2} + \epsilon u(t) + \epsilon^2 v(t)$. On $[0, T + 1]$, the polynomial
bounds on $u, v$ imply $|W(t)| \le \tfrac{1}{2} - c_1\epsilon$ for a positive constant
$c_1 > 0$ and all small $\epsilon$. Taylor's theorem with remainder gives
\[
 \bigl|W(t) - P(s_0 + \epsilon^2 t) - W(t + \epsilon)^2\bigr|
 \;\le\; C_1 \epsilon^4 (1 + t)^d \qquad (0 \le t \le T)
\]
for a fixed exponent $d$. By the disk hypothesis $|P| \le \tfrac{1}{4}$, the true iterate
satisfies $|G(s_0 + \epsilon^2 t, z)| \le \tfrac{1}{2}$. Factoring the difference of
squares, the error $E(t) := |G(s_0 + \epsilon^2 t, z) - W(t)|$ therefore satisfies
\[
 E(t) \;\le\; C_1\epsilon^4 (1 + t)^d + (1 - c_1\epsilon)\,E(t + \epsilon).
\]
Stopping at the first mesh point beyond $T$ (where $E$ is bounded by $1$) and iterating
backward to any fixed compact interval yields
\[
 E(t) \;\le\; O(e^{-c_1(T - t)})
  + C_1\epsilon^4 \sum_{j\ge 0} e^{-c_1 j\epsilon}(1 + t + j\epsilon)^d
 \;=\; O(\epsilon^3)
\]
upon choosing $C > 3/c_1$. This selects the recessive Airy solution without any external
matching hypothesis.

\emph{Step 2: Extension to complex offsets in $\mathcal{D}_r$.}
Let $K \subset \mathcal{D}_r$ be compact. For $t \in K$ and real $x \ge M$ with $M$
sufficiently large and fixed, $\operatorname{Re}(q_0(t + x)) \ge c_2|t + x|$, so Taylor
expansion proves $|P(s_0 + \epsilon^2(t + x))| \le \tfrac{1}{4}$ for small
$\epsilon^2|t + x|$; farther out along the ray, strictness on compact positive segments
(for $\sigma^*$ by monotonicity, and for $s_1^{(>1)}$ and $s_1^{\mathrm{crit}}$ by the
Arb ray certificates of Appendix~\ref{app:verification}) together with the uniform
Dirichlet tail at large real part maintains $|P| \le \tfrac{1}{4}$. On the shifted rays
$t + [M, \infty)$, Airy sector asymptotics give $\operatorname{Re} u < -c_3 < 0$ uniformly
after increasing $M$, so Step~1 yields $E = O_K(\epsilon^3)$ at the first mesh point beyond
$t + M$. On $K + [0, M + 1]$, all Airy denominators stay bounded away from zero
by~\eqref{eq:p2_domain}, so the backward error amplification factor per step is at most
$1 + C_2\epsilon + E(t + \epsilon) \le 1 + (C_2 + 1)\epsilon$ as long as
$E(t + \epsilon) \le \epsilon$. Over at most $M/\epsilon + 1$ backward steps, the error
remains $O_K(\epsilon^3)$, closing the induction and explaining the excluded horizontal
rays in~\eqref{eq:p2_domain}.

\emph{Step 3: Evaluation of the fold constants.}
Standard Airy values at the origin give $c_A = L(0)$~\cite[\S9.2]{nistdlmf}. Substituting
$y' = ry$ in the integral for $v(0)$ and using $L' + L^2 = y'$ converts
$\tfrac{1}{2} L'' + 2 L L' = \tfrac{1}{2} + L L'$. Rotating the contour from $r[0,\infty)$
to $[0,\infty)$ is justified by exponential Airy decay and absence of zeros in the
intervening sector $|\arg y'| < \pi/6$. Integrating the identity
$(y\Ai(y)^2 - \Ai'(y)^2)' = \Ai(y)^2$ over $[0, \infty)$ evaluates the constant term to
$\tfrac{1}{2} c_A^2$, yielding $v(0) = r^2 c_{\mathrm{red}}$ with $c_{\mathrm{red}}$ as
in~\eqref{eq:p2_U1}. Both terms in~\eqref{eq:p2_U1} are strictly positive because $L < 0$
and $L'(y) = -\int_y^\infty \Ai(w)^2\,dw / \Ai(y)^2 < 0$ for $y \ge 0$. Finally, the
quadratic Taylor coefficient $P''(s_0)/2$ enters the residual of $W$ only at order
$\epsilon^4$.
\end{proof}

\begin{remark}[Weakening the disk condition to the Mandelbrot cardioid]\label{rem:cardioid}
For complex offsets, the strict disk hypothesis $|P(s_0 + x)| < \tfrac{1}{4}$ can be
weakened to $P(s_0 + x) \in \mathcal{M}_0$ for all $x > 0$ with $|\arg q_0| < \pi$, while
retaining analytic continuation along the ray. Write
$h(s) := \tfrac{1}{2}(1 - \sqrt{1 - 4P(s)})$ for the attracting fixed point. For $t$ in a
compact set, put $s = s_0 + \epsilon^2 t + x$. On $x \ge x_0 > 0$, compactness and decay
at $+\infty$ give uniform slack in $|2h(s)| < 1$ with bounded $h'$; starting far to the
right, the recursion
\[
 |G(s, z) - h(s)| \;\le\;
 |G(s + z, z) + h(s)|\bigl(|G(s + z, z) - h(s + z)| + |h(s + z) - h(s)|\bigr)
\]
propagates $|G - h| \le C z$ backward for large $C$. On $M\epsilon^2 \le x \le x_0$
(small $x_0$, large $M$), the local square root gives $|2h(s)| \le 1 - c\sqrt{x}$ and
$|h(s + z) - h(s)| \le C_0 z/\sqrt{x}$ because $q_0$ avoids the negative real axis; the
same inequality then propagates $|G - h| \le C z/x$ because $z/x^{3/2} \le M^{-3/2}$ keeps
the prefactor below $1 - \tfrac{1}{2}c\sqrt{x}$. Thus $|G| \le \tfrac{1}{2}$ holds across
the required ray, and for $|\arg r| < \pi/3$ the large-$t$ Airy estimate still contracts,
so Step~2 and the contour rotation apply unchanged.
\end{remark}

At the real fold $\sigma^*$, writing $\alpha := (q_* z)^{1/3} = q_*^{1/3}/M$ for
$z = M^{-3}$, the linear $1/M$ slope of the rescaled fold value
$(G(\sigma^*, z) - \tfrac{1}{2})/\alpha$ is
$c_{\mathrm{red}}\,q_*^{1/3} = 0.300015098440385547\ldots$; Appendix~\ref{app:verification}
cross-checks~\eqref{eq:p2_U1} against both direct 50-digit Arb backward iteration at
$M = 720{,}000$ and 55-digit polynomial extrapolation.

\subsection{The Laguerre loop logarithmic derivative}

\begin{theorem}[Recessive loop Airy limit]\label{thm:loop_airy}
With $X = N/P = 4N + t/\eta$, $\eta = (16N)^{-1/3}$, and $V_N(t) = Y(X)/Y(4N)$, the
exact turning-point equations are
\[
 Y'' \;=\; \left(\frac{1}{4} - \frac{N}{X}\right)Y,
 \qquad
 V_N'' \;=\; \frac{t}{1 + 4\eta^2 t}\,V_N,
 \qquad
 \frac{Z_N(P) - \tfrac{1}{2}}{\eta} \;=\; \frac{V_N'}{V_N}.
\]
Uniformly on compact subsets of $\CC$ avoiding the Airy zeros $\{a_m\}_{m\ge 1}$,
\begin{equation}\label{eq:p2_loop2}
 \frac{V_N'}{V_N}
  \;=\; L(t) + \frac{4}{5}\,\eta^2\,\frac{d}{dt}\bigl(t - t^2 L(t)\bigr) + O(\eta^4).
\end{equation}
In particular, at the fold $P = \tfrac{1}{4}$ ($t = 0$), the scaled loop value is
$c_A + \tfrac{4}{5}\eta^2 + O(\eta^4)$.
\end{theorem}

\begin{proof}
The displayed identities are~\eqref{eq:p2_linear}--\eqref{eq:p2_V}, since
$d/dX = \eta\,d/dt$ and $4N\eta = (4\eta^2)^{-1}$ (the underlying differential-ring
equivalences under explicit scaling and unit hypotheses are checked in
\texttt{PrimeLeaf2Lean.AiryLaguerre}, while the Laguerre normalization $V_N = Y/Y(4N)$
and nonvanishing denominator are analytic inputs; Appendix~\ref{app:lean}).
To see the selection of the recessive Airy profile and the coefficient $\tfrac{4}{5}$
directly, set $\Phi(t) := \Ai(t)/\Ai(0)$. Because $Y$ is a polynomial times $e^{-X/2}$,
both functions and their derivatives in the Wronskian $V_N'\Phi - V_N\Phi'$ decay
exponentially at $+\infty$. Integrating from $0$ to $+\infty$ gives
\begin{equation}\label{eq:p2_wr}
 V_N'(0) - \Phi'(0)
 \;=\; 4\eta^2 \int_0^\infty \frac{t^2 V_N(t)\,\Phi(t)}{1 + 4\eta^2 t}\,dt.
\end{equation}
Since $0 < V_N \le 1$ on $[0, \infty)$, the right-hand side is $O(\eta^2)$. Continuous
dependence for the linear ODE with $V_N(0) = 1$ therefore forces $V_N \to \Phi$ locally
uniformly on $\CC$. Dominated convergence in~\eqref{eq:p2_wr} reduces the $\eta^2$
coefficient to the exact Airy moment
\[
 \frac{d}{dt}\bigl(t^3\Phi^2 - t^2(\Phi')^2 + 2t\Phi\Phi' - \Phi^2\bigr)
 \;=\; 5 t^2 \Phi^2
 \quad\Longrightarrow\quad
 \int_0^\infty t^2 \Phi(t)^2\,dt \;=\; \frac{1}{5},
\]
yielding the positive offset $+\tfrac{4}{5}\eta^2$. The full expansion~\eqref{eq:p2_loop2}
and the $O(\eta^4)$ remainder follow by logarithmic differentiation of~\eqref{eq:p2_V_exp},
since $B_1/\Phi = \tfrac{4}{5}(t - t^2 L)$.
\end{proof}

\subsection{Scale matching, pole-to-wall regularization, and complex angular displacement}

The common limiting Airy profile $L = \Ai'/\Ai$ has simple poles at $a_1, a_2, \dots$.
For every $z > 0$, however, $G(s, z)$ is holomorphic in a neighborhood of $s_0$, so the
Airy pole is replaced by a rapid transition to large values. On the real axis we track the
unique transition point $G = 1$; at a complex germ we locate points at the fixed level
$G = 2$ and prove super-exponential growth along subsequent backward steps. Operationally,
we measure the angular displacement of this first fixed-level escape ray relative to the
Laguerre pole ray of Theorem~\ref{thm:laguerre_edge} (a geometric rotation of the Airy
escape direction induced by $q_0^{1/3}$ versus $q_0$; no Stokes multiplier is computed).

\begin{theorem}[Loop--redshift matching and complex angular displacement]\label{thm:unification_stokes}
Assume the strict ray hypotheses of Theorem~\ref{thm:redshift_airy} or the cardioid
condition of Remark~\ref{rem:cardioid}, and set $\phi := \arg q_0$ and $x := s - s_0$.
\begin{enumerate}
\item[(i)] \emph{Common normal form and subleading separation.} Both regulators share the
recessive Airy Riccati normal form $L = \Ai'/\Ai$, with amplitudes $r\epsilon = (q_0 z)^{1/3}$
and $\eta = (16N)^{-1/3}$ in the rescaled coordinates
\[
 X_{\mathrm{red}} \;=\; \frac{r x}{\epsilon^2},
 \qquad
 X_{\mathrm{loop}} \;=\; \eta\left(\frac{N}{P(s)} - 4N\right).
\]
At the real fold ($q_0 = q_* > 0$), equating positive real scales $\eta = r\epsilon$
identifies the two regulators to leading order under
\begin{equation}\label{eq:p2_match}
 q_* z \;=\; \frac{1}{16N}
\end{equation}
(more generally, $q_0 z \leftrightarrow (16N)^{-1}$ identifies the formal complexified
normal-form scales). At the fold $s = s_0$, the rescaled profiles separate at first
subleading order as
\[
 \frac{G(s_0, z) - \tfrac{1}{2}}{r\epsilon} \;=\; c_A + c_{\mathrm{red}}\,r\epsilon + O(\epsilon^2),
 \qquad
 \frac{Z_N(\tfrac{1}{4}) - \tfrac{1}{2}}{\eta} \;=\; c_A + \frac{4}{5}\,\eta^2 + O(\eta^4).
\]
\item[(ii)] \emph{Real-axis pole-to-wall regularization.} For the real germ $\sigma^*$, set
\[
 \sigma_{\mathrm{Airy}}(z) \;:=\; \sigma^* - |a_1|\,q_*^{-1/3} z^{2/3}.
\]
The unique real solution $\sigma_1(z) > 1$ of $G(\sigma_1(z), z) = 1$ satisfies
\[
 \sigma_1(z) \;=\; \sigma_{\mathrm{Airy}}(z) + O(z\log(1/z))
 \qquad (z \downarrow 0).
\]
Moreover, for any fixed $d > 0$ there exists $c_d > 0$ such that at
$\sigma = \sigma_{\mathrm{Airy}}(z) - d z^{2/3}$,
$G(\sigma, z) \ge \exp\bigl(\exp(c_d z^{-1/3})\bigr)$ for all sufficiently small $z$.
\item[(iii)] \emph{Complex escape level and $+\tfrac{2}{3}\arg q_0$ angular displacement.}
In the redshift coordinate, the first Airy pole lies along direction $\pi - \phi/3$ in the
$s$-plane: as real $z \downarrow 0$, there exist points $s_z$ with $G(s_z, z) = 2$ at
\begin{equation}\label{eq:p2_escape}
 s_z \;=\; s_0 + \frac{a_1}{r}\,z^{2/3} + O(z\log(1/z)),
\end{equation}
from which backward iterates grow super-exponentially as
$|G(s_z - jz, z)| \ge \bigl(\tfrac{3}{2}\bigr)^{2^j}$ for all $j \ge 0$ such that
$s_z - iz$ ($0 \le i \le j$) remains inside a fixed neighborhood of $s_0$ where
$|P(s)| \le \tfrac{1}{2}$. By contrast, as integer $N \to \infty$ the first Laguerre loop
pole approaches $s_0$ along direction $\pi - \phi$ (Theorem~\ref{thm:laguerre_edge}). The
signed angular displacement from the Laguerre pole ray to the first redshift escape ray is
therefore $+\tfrac{2}{3}\phi \pmod{2\pi}$.
\end{enumerate}
\end{theorem}

\begin{proof}
(i)~Using $P(s) = \tfrac{1}{4} - q_0 x + O(x^2)$ gives
$X_{\mathrm{loop}} = q_0 x/\eta^2 + O(x^2/\eta^2)$. Equating $\eta = r\epsilon$ yields
$q_0 z = (16N)^{-1}$ and matches $X_{\mathrm{loop}}$ with $X_{\mathrm{red}}$ to leading
order on the fold scale; for positive real parameters $(z, N)$, this equality holds on the
real fold ($q_0 = q_* > 0$). The subleading corrections follow directly from
Theorems~\ref{thm:redshift_airy} and~\ref{thm:loop_airy}. (The algebraic equivalence of
the linearized redshift and frozen-$P^2$ loop boundary-layer equations with $U^2 - U' = X$
under $16 N q z = 1$ is checked in \texttt{PrimeLeaf2Lean.AiryLaguerre};
Appendix~\ref{app:lean}.)

\emph{Step 1: Reaching a fixed level $G = \tfrac{1}{2} + W$.}
We treat parts~(ii) and~(iii) together using only the expansion on the near side of the
first Airy pole $t_* := a_1/r$. For fixed $W \in \{\tfrac{1}{2}, \tfrac{3}{2}\}$, we seek
$t$ near $t_*$ with $w_\epsilon(t) = W$ in~\eqref{eq:p2_step}. The reciprocal
$y(t) := 1/u(t)$ is analytic near $t_*$ and satisfies
\[
 y(t_*) \;=\; 0,
 \qquad
 y'(t_*) \;=\; 1,
 \qquad
 y' \;=\; 1 - q_0 t\,y^2.
\]
Choose a small fixed $\delta > 0$, set $n := \lfloor\delta/\epsilon\rfloor$, and put
$t_j := t + j\epsilon$. For $t$ in a sufficiently small closed disk around $t_*$, the
shifted point $t_n$ lies in a compact subset of $\mathcal{D}_r$ where $u$ is finite and
nonzero (since the segment to the right of $t_*$ contains no Airy pole and the excluded ray
in~\eqref{eq:p2_domain} points to the left). Theorem~\ref{thm:redshift_airy} therefore gives
\begin{equation}\label{eq:p2_actual}
 \frac{\epsilon}{w_\epsilon(t_n)} \;=\; y(t_n) + O(\epsilon)
\end{equation}
uniformly on the disk.

Starting from $w_0 = W$, iterate forward using the principal square root:
\[
 w_{j+1} \;=\; \frac{\sqrt{1 + 4(w_j - D_\epsilon(t_j))} - 1}{2},
 \qquad
 y_j \;:=\; \frac{\epsilon}{w_j}.
\]
Writing $D_j := D_\epsilon(t_j) = O(\epsilon^2)$, exact algebra yields
\begin{equation}\label{eq:p2_recip}
 y_{j+1} \;=\; \frac{y_j}{1 - D_j y_j/\epsilon} + \frac{\epsilon}{1 + w_{j+1}}.
\end{equation}
We verify inductively that uniformly for $0 \le j \le n$,
\[
 \operatorname{Re} y_j \;\ge\; c(j + 1)\epsilon,
 \qquad
 |y_j| \;\le\; C(j + 1)\epsilon
\]
for fixed $C > 2 + 1/W$ and $0 < c < \min\bigl(1/W,\, 1/(2(2+W)^2)\bigr)$. Given the
bounds through index $j$, we have $\operatorname{Re} w_j \ge c/(C^2(j+1)) > |D_j|$ for
small $\epsilon$, so the principal square root satisfies $\operatorname{Re} w_{j+1} > 0$
and $|w_{j+1}| \le |w_j| + |D_j| \le W + 1$. Hence
$\operatorname{Re}(1 + w_{j+1})^{-1} \ge (2 + W)^{-2}$ and $|1 + w_{j+1}|^{-1} \le 1$,
while the first term in~\eqref{eq:p2_recip} differs from $y_j$ by
$O(C^2(\delta + \epsilon)^2\epsilon)$. Choosing $\delta$ small closes both inductions and
establishes analyticity of $y_n$ in $t$.

Since $|w_{j+1}| = O(1/(j + 2))$, expanding~\eqref{eq:p2_recip} gives
\[
 y_{j+1} \;=\; y_j + \epsilon(1 - q_0 t_j y_j^2)
               + O\bigl(\epsilon^2 + \epsilon/(j + 1)\bigr).
\]
Let $\Psi_t(x, b)$ solve $\partial_x\Psi = 1 - q_0(t + x)\Psi^2$ with $\Psi_t(0, b) = b$,
which exists on $0 \le x \le \delta$ for small $b$. Comparing with its Taylor step, the
discrepancy grows by at most $1 + C_3\epsilon$ per step plus the displayed remainder;
since $y_0 = \epsilon/W$, we obtain
\[
 y_n \;=\; \Psi_t(n\epsilon, 0) + O(\epsilon\log(1/\epsilon)).
\]
Subtracting~\eqref{eq:p2_actual} using $y(t_n) = \Psi_t(n\epsilon, y(t))$ gives the
analytic difference
\[
 \Psi_t(\delta, 0) - \Psi_t(\delta, y(t)) + O(\epsilon\log(1/\epsilon)),
\]
whose leading part has a simple zero at $t = t_*$ because $y'(t_*) = 1$ and the flow
derivative $\partial_b\Psi_t(\delta, 0)$ is a nonzero exponential. Applying Rouch\'e's
theorem on a circle of radius $C_4\epsilon\log(1/\epsilon)$ around $t_*$ (with $C_4$ large)
finds a unique point inside where $y_n = \epsilon/w_\epsilon(t_n)$. Backward substitution
in~\eqref{eq:p2_step} then gives $w_\epsilon(t) = W$; multiplying by $\epsilon^2$ yields
both~\eqref{eq:p2_escape} (for $W = \tfrac{3}{2}$) and the $G = 1$ location (for
$W = \tfrac{1}{2}$).

\emph{Step 2: Real wall and complex escape.}
At the real germ $\sigma^*$, complex conjugation symmetry and uniqueness inside the
Rouch\'e disk force the $G = 1$ and $G = 2$ solutions to be real. Because the positive
series $G(\sigma, z)$ is strictly decreasing in $\sigma > 1$, tends to $0$ as
$\sigma \to +\infty$, and dominates $P(\sigma) \to +\infty$ as $\sigma \downarrow 1$, each
level is unique. Starting from $G = 2$, $j$ backward steps of size $-z$ give
$G \ge 2^{2^j}$ while $\sigma > 1$; since $\sigma_{\mathrm{Airy}}(z) - d z^{2/3}$ lies at
least $\lfloor d/(2\epsilon)\rfloor$ steps to the left of the $G = 2$ point for small
$\epsilon$, monotonicity yields the double-exponential wall in~(ii), while $G(\cdot, z)$
remains holomorphic at every $z > 0$.

At a complex germ $s_0$, $|P(s)| \le \tfrac{1}{2}$ holds on a fixed neighborhood of $s_0$.
Starting at $s_z$ from~\eqref{eq:p2_escape} where $|G(s_z, z)| = 2$, the triangle
inequality gives $|G(s - z, z)| \ge |G(s, z)|^2 - \tfrac{1}{2} \ge \tfrac{3}{4}|G(s, z)|^2$
whenever $|G(s, z)| \ge 2$, which inductively implies
$|G(s_z - jz, z)| \ge (\tfrac{3}{2})^{2^j}$ as long as the backward iterates stay inside
that neighborhood. Because every $a_m/r$ has negative real part, $t_* = a_1/r$ is the
unique excluded point of smallest modulus in~\eqref{eq:p2_domain}; uniform convergence on
compact subsets of $\mathcal{D}_r$ rules out escape at strictly smaller limiting radii or
other limiting angles on that first circle (without ruling out a level at a parameter-dependent
radius converging to $|a_1/r|$). Thus the first limiting escape ray points in direction
$\arg(a_1/r) = \pi - \phi/3$, whereas Theorem~\ref{thm:laguerre_edge} places the first
Laguerre pole along $\arg(-1/q_0) = \pi - \phi$, giving the signed angular displacement
$+\tfrac{2}{3}\phi \pmod{2\pi}$.
\end{proof}

\begin{figure}[htbp]
\centering
\includegraphics[width=\linewidth]{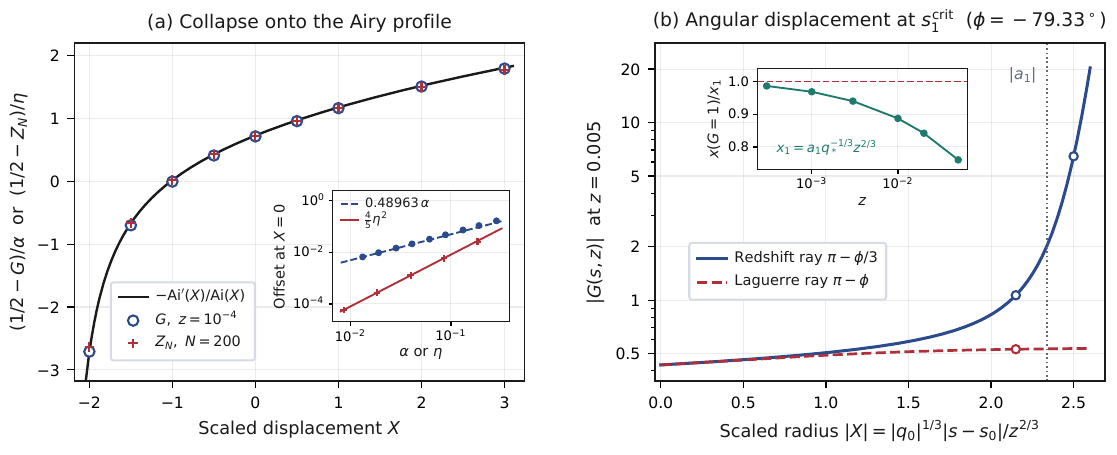}
\caption{Airy fold collapse, subleading separation, and complex angular displacement
(Theorems~\ref{thm:redshift_airy}--\ref{thm:unification_stokes}).
\textbf{(a)}~Collapse of the negated rescaled profiles $(\tfrac{1}{2} - G)/\alpha$
($\alpha := (q_* z)^{1/3}$, $z = 10^{-4}$) and $(\tfrac{1}{2} - Z_N)/\eta$
($\eta = (16N)^{-1/3}$, $N = 200$) onto $-L(X) = -\Ai'(X)/\Ai(X)$ along the real fold
(illustrating independent approaches at fixed $z$ and $N$, rather than matched
$q_* z = (16N)^{-1}$), plotted against $X_{\mathrm{red}}$ and the linearized loop
coordinate $q_* x/\eta^2$. The inset resolves the distinct first subleading offsets at
$X = 0$, namely $(G(\sigma^*, z) - \tfrac{1}{2})/\alpha - c_A \approx c_{\mathrm{red}}\alpha$
($c_{\mathrm{red}} = 0.48963$) versus $(Z_N(\tfrac{1}{4}) - \tfrac{1}{2})/\eta - c_A \approx \tfrac{4}{5}\eta^2$.
\textbf{(b)}~Complex angular displacement at $s_1^{\mathrm{crit}}$ ($\phi = -79.33^\circ$)
at $z = 0.005$: $|G(s, z)|$ grows steeply near $|X_{\mathrm{red}}| = |a_1|$ (dotted vertical
guide) along the rotated redshift ray $\pi - \phi/3$ while remaining smooth along the
Laguerre ray $\pi - \phi$ (open circles mark the three finite-step samples cited in the
text). The inset tracks the real-fold $G = 1$ front ratio $x(G = 1)/x_1$ toward $1$
($x_1 = a_1 q_*^{-1/3} z^{2/3}$, Theorem~\ref{thm:unification_stokes}(ii)).}
\label{fig:airy}
\end{figure}

Figure~\ref{fig:airy} illustrates both the real-fold collapse and the complex angular
displacement. At the critical-strip germ $s_1^{\mathrm{crit}}$ we have
$\phi = \arg q_0 = -79.3278^\circ$, placing the Laguerre pole ray at $-100.6722^\circ$
and the redshift escape ray at $-153.5574^\circ$---a rotation of $-52.8852^\circ$. As a
finite-$z$ numerical check at $z = 0.005$ and $|X_{\mathrm{red}}| = 2.15$
($|s - s_0| = 0.094912$), direct backward iteration gives $|G| = 1.06569$ on the redshift
ray versus $0.52932$ on the Laguerre ray, rising to $|G| = 6.45465$ at
$|X_{\mathrm{red}}| = 2.50$ (open circles in Figure~\ref{fig:airy}(b); recall
that~\eqref{eq:p2_escape} permits an $O(z\log(1/z))$ lateral offset from the straight ray
at finite $z$).

\physread Theorems~\ref{thm:redshift_airy}--\ref{thm:unification_stokes} complete the arc
begun in Section~\ref{sec:entanglement}. At leading order, backward contraction along the
forward ray on the shifted recursion and exponential decay at $+\infty$ on the Laguerre
turning-point ODE independently select the same recessive Airy Riccati response $\Ai'/\Ai$
near the Catalan fold, tying the depth-redshift coupling $z$ (conjugate to $(\log 2)\IPL$
on $\cT_{2^k}$) directly to the quantized loop scale $(16N)^{-1}$ on the real axis. Beyond
leading order, however,
the microscopic origins of the two regulators separate sharply: the discrete step $s \mapsto s + z$
produces an $O(\alpha)$ shift with universal constant $c_{\mathrm{red}} = 0.489627\ldots$,
whereas the centered Laguerre turning-point ODE has vanishing $O(\eta)$ shift and first
deviates at $+\tfrac{4}{5}\eta^2$. At complex germs, the loop ladder places its leading
meromorphic pole along the limiting ray $\pi - \phi$, whereas the holomorphic depth-redshift
recursion exhibits a first $G = 2$ escape level (followed by double-exponential backward
growth) along the rotated limiting ray $\pi - \phi/3$.

\clearpage
\section{Discussion and open problems}\label{sec:open}

\subsection{Synthesis: Catalan criticality and prime arithmetic}

Across Sections~\ref{sec:entanglement}--\ref{sec:airy}, the fold
$\sqrt{1 - 4P}$ of $Z_\cT = P + Z_\cT^2$ and the chirality-invariant depth charge
$(\log 2)\IPL(\tau)$ link four distinct asymptotic regimes while separating local
combinatorial--analytic laws from global arithmetic input:
\begin{itemize}
\item In root-cut entanglement (\S\ref{sec:entanglement}), the $j^{-3/2}$ fringe-split
tail yields an area-law bound $O(\omega(n))$ for bounded prime-species counts---with exact
asymptotic expansion $B - 3\sqrt{\pi}\,k^{-1/2} + O(k^{-1})$ on prime powers $2^k$ and
explicit multinomial-shifted limits~\eqref{eq:fixed_species_limit} for fixed-species
proportional families---versus the intermediate sub-volume law
$\sqrt{\pi k} + C_{\mathrm{sf}} - \tfrac{11}{8}\sqrt{\pi}\,k^{-1/2} + O(k^{-1})$ for
distinguishable squarefree integers.
\item In quantum fiber dynamics (\S\ref{sec:fiber}), every fixed chirality coupling
$\lambda > 0$ gaps the mirror-odd sector by at least $2\lambda$, concentrates low-energy
eigenstates onto unordered bushes ($\|(I-\Pi)f\|_\mu^2 \le E/(2\lambda)$), and satisfies
two-sided gap equivalence $\Delta_\lambda(k) = \Theta_\lambda(\delta_k)$ with half the
Feynman-weighted NNI Laplacian $H_\infty$. The chirality-invariant trial observable
$\IPL(\tau) \in \ker(L_\sigma)$---with rescaled variance
$\operatorname{Var}_\mu(\IPL/k^{3/2}) \to \tfrac{10}{3} - \pi =
\operatorname{Var}(2\sqrt{2}\,\mathcal{A})$---yields the upper-bound scale
$\limsup_{k\to\infty}\sqrt{k}\,\delta_k \le 2.31100392\ldots$, confining any limiting
dynamical exponent to $z_{\mathrm{dyn}}(\lambda) \in [\tfrac{1}{2}, 1]$.
\item In the complex $s$-plane (\S\ref{sec:poles}), the $h = -1/N$ Laguerre ladder has a
vanishing $N^{-1}$ soft-edge shift ($O(N^{-4/3})$ next term) and limiting vertical pole
density $D_N(\sigma)/(N - 1) \to \kappa(\sigma)$ on the principal Dirichlet branch
$\operatorname{Re} s > \sigma > 1$. Globally, M\"obius-signed continuation forbids any
real-target lift from terminating as $p \to +\infty$ at a logarithmic singularity on
$\operatorname{Re} s = \tfrac{1}{2}$; Arb enclosures certify that the selected lifts from
$s_1^{(>1)}$ and $s_1^{\mathrm{crit}}$ cross $\operatorname{Re} s = \tfrac{1}{2}$
transversely and terminate at $\rho_2/2$ and $\rho_1/2$ on $\operatorname{Re} s = \tfrac{1}{4}$.
\item Under UV regularization (\S\ref{sec:airy}), the depth-redshift variable $z$
(conjugate on $2^k$ to $(\log 2)\IPL$) and the loop parameter $1/N$ share the
recessive Airy Riccati normal form $\Ai'/\Ai$ along admissible forward rays (matching at
positive real parameters $q_* z = (16N)^{-1}$ on the real fold), separate at first
subleading order in the rescaled profile ($c_{\mathrm{red}}(q_0 z)^{1/3}$ vs.\
$\tfrac{4}{5}\eta^2$), and display at complex germs a first $G = 2$ escape level (with
double-exponential backward growth) displaced in limiting angle by $+\tfrac{2}{3}\arg q_0$
relative to the Laguerre pole ray.
\end{itemize}
In each regime, the local scaling exponents (the square-root entanglement scale $k^{1/2}$,
the variational gap upper-bound scale $k^{-1/2}$, $N^{-2/3}$, $z^{1/3}$), the limiting
profile $\Ai'/\Ai$, and the leading fold constant $c_A$ stem from Catalan--Airy criticality
(while the subleading amplitudes $c_{\mathrm{red}}$ and $\tfrac{4}{5}$ are regulator-specific),
whereas the chosen sequence of integers fixes the prime-multiplicity proportions
$\boldsymbol{\theta}$ and the prime zeta function $P(s)$ fixes the principal-branch
vertical density $\kappa(\sigma)$, the M\"obius-signed logarithmic endpoints, and the germ
phase $\arg q_0$.

\subsection{Open problems}

Four sharp problems stand at the boundary of what has been established here.

\begin{question}[Aldous's $z_{\mathrm{dyn}} = \tfrac{1}{2}$ conjecture and the $\lambda = 0$ vs.\ $\lambda > 0$ comparison]
\label{prob:aldous_lambda}
Theorem~\ref{thm:bush_nni} proves $\Delta_\lambda(k) = \Theta_\lambda(\delta_k)$ for every
fixed $\lambda > 0$, while Theorem~\ref{thm:ipl_bound} bounds
$\widetilde{\Omega}(k^{-1}) \le \Delta_0(k) \le \Delta_\lambda(k) \le \delta_k \le
(2.31100392\ldots + o(1))k^{-1/2}$. Determine the asymptotic scaling of $\Delta_0(k)$ and
$\delta_k$ as $k \to \infty$:
\begin{enumerate}
\item[(a)] Does Aldous's relaxation conjecture $\Delta_0(k) = \Theta(k^{-1/2})$ hold for
the associahedron flip walk~\cite{aldous1994,alev2026}, thereby forcing
$z_{\mathrm{dyn}}(\lambda) = \tfrac{1}{2}$ for every $\lambda \in [0,\infty]$?
\item[(b)] Independently of whether $z_{\mathrm{dyn}}(0) = \tfrac{1}{2}$, does
$\liminf_{k\to\infty} \Delta_0(k)/\delta_k > 0$ hold, or can chirality $\lambda > 0$
strictly accelerate relaxation along a subsequence (or all $k$) so that
$\liminf_{k\to\infty} \Delta_0(k)/\delta_k = 0$?
\end{enumerate}
\end{question}

\begin{question}[Continuum diffusion limit of the Feynman-weighted NNI bush chain]
\label{prob:crt_generator}
Define the unitary map $(Jf)(b) := \sqrt{\pi_k(b)}\,f(b)$ from $L^2(\cB_{2^k}, \pi_k)$ to
$\ell^2(\cB_{2^k})$ and set $L_\infty^{(k)} := J^{-1} H_\infty J \ge 0$, so that
$-L_\infty^{(k)}$ is the reversible Markov generator on $L^2(\cB_{2^k}, \pi_k)$ with
stationary measure $\pi_k$. Embed each rescaled unordered bush $b \in \cB_{2^k}$ (with edge
length $k^{-1/2}$ and uniform leaf probability measure) into the Gromov--Hausdorff--Prokhorov
(GHP) space $\mathbb{T}$ of rooted measured $\RR$-trees. Under a suitable time rescaling
$a_k$ (such as $a_k = \delta_k^{-1}$, allowing slowly varying prefactors):
\begin{enumerate}
\item[(a)] Starting from the stationary laws $\pi_k$, do the continuous-time tree-valued
processes in Skorokhod path space $D([0, \infty), \mathbb{T})$ converge in law to a
stationary self-adjoint diffusion on $\mathbb{T}$ with an appropriately scaled Brownian CRT
invariant law~\cite{aldous1991,aldous1993}---with semigroup forms
$\langle f, e^{-a_k t L_\infty^{(k)}} g\rangle_{\pi_k}$ converging for bounded continuous
GHP tree functionals $f, g$ restricted to the embedded states---and does the same Markov
family started from deterministic GHP approximants converge to the corresponding fixed-start
diffusion? How does this local-NNI limit compare with cladogram continuum diffusions built
from nonlocal leaf-reattachment moves~\cite{aldous2000,schweinsberg2002,lohr2020,forman2021}?
\item[(b)] Does the spectrum of $a_k L_\infty^{(k)}$ converge to a discrete continuum
spectrum whose first excited-state ratio $E_2/E_1$ explains the measured range
$[1.68079, 1.68152]$ across $k = 18,\dots,22$ (Table~\ref{tab:bush_scaling})?
\end{enumerate}
\end{question}

\begin{question}[Global Riemann-surface classification of real-target lifts]
\label{prob:higher_sheets}
Theorem~\ref{thm:branch_cuts} identifies the necessary candidate set
$\{1/m : \mu(m) = +1\} \cup \{\rho/m : \mu(m) = -1\}$ for logarithmic endpoints in
$\operatorname{Re} s > 0$ and certifies via Arb that the two selected lifts from
$s_1^{(>1)}$ and $s_1^{\mathrm{crit}}$ terminate at $\rho_2/2$ and $\rho_1/2$ (while
three further numerical traces approach $\rho_5/2, \rho_9/2, \rho_{12}/2$). On the
Riemann surface $\mathcal{S}_P$ of analytic continuation of $P(s)$ over
$\operatorname{Re} s > 0$, index horizontal-sheet simple tree zeros $s_0$ (reached by
horizontal analytic continuation from $\operatorname{Re} s > 1$) in the box
$0 < \operatorname{Im} s_0 \le T$, $\operatorname{Re} s_0 \ge \sigma_{\min} > 0$,
assigning unit weight to the outgoing real-target germ from each simple $s_0$. Stop any
lift encountering a finite critical point $P'(s) = 0$ and record it in a separate
ramification class; record lifts that fail to have a finite limit in $\operatorname{Re} s > 0$
in a separate escape class; and assign a distinct label to endpoints with coincident
denominators:
\begin{enumerate}
\item[(a)] At larger heights, do regular lifts from horizontal-sheet tree zeros terminate
at higher-denominator logarithmic singularities $\rho/m$ with $\mu(m) = -1$ (for example,
$\rho/3$ and $\rho/5$, which lie on $\operatorname{Re} s = \tfrac{1}{6}$ and
$\operatorname{Re} s = \tfrac{1}{10}$ under the Riemann Hypothesis $\operatorname{Re}\rho = \tfrac{1}{2}$)
or at inverse-integer singularities $1/m$ with $\mu(m) = +1$ ($m = 6, 10, \dots$)?
\item[(b)] Sending $T \to \infty$ first (at fixed $\sigma_{\min} > 0$) and then
$\sigma_{\min} \downarrow 0$, do the empirical frequencies of each simple endpoint
denominator $m$ (and of the ramification, coincidence, and non-terminating classes) exist,
and what are their values?
\end{enumerate}
\end{question}

\begin{question}[Stability of root-cut entanglement under weak local inter-fiber mixing]
\label{prob:additive_coupling}
Restrict to composite integers in the truncated Fock space
$\cH_{\le N_{\max}}^{\mathrm{comp}} := \bigoplus_{4 \le n \le N_{\max},\, n\ \mathrm{comp.}} \cH_n$
(or attach an explicit one-leaf flag on prime sectors so the root-cut embedding
$\tau = \langle\tau_L,\tau_R\rangle \mapsto |\tau_L\rangle\otimes|\tau_R\rangle$ into
$(\bigoplus_{d\ge 2}\cH_d) \otimes (\bigoplus_{m\ge 2}\cH_m)$ is globally isometric), where
$H_0^{\mathrm{tot}} := \bigoplus_n H_n$ commutes with both the shadow-number operator
$\hat{N}|\tau\rangle = \lfloor\tau\rfloor|\tau\rangle$ and global mirror parity $M$.
Because arbitrary nonlocal bounded perturbations can pair each $|\Psi_{2^k}\rangle$ directly
with an odd squarefree $|\Psi_{p_1\cdots p_k}\rangle$ of disjoint divisor support and
immediately destroy the area law (and coupling to low-lying intra-fiber excitations can
likewise create accidental ground-state degeneracies), let $V_{\mathrm{hop}}$ be the
symmetric nearest-shadow hopping operator sending $|\Psi_n\rangle \leftrightarrow |\Psi_{n+1}\rangle$
whenever both $n$ and $n + 1$ are composite (and vanishing identically on the orthogonal
complement of the fiber ground-state span), together with the indicator localizing potential
$W_{n_0}(\hat{N}) := 1 - \mathbf{1}_{\{\hat{N} = n_0\}}$. On the ground-state span the
unperturbed zero energy is simple with gap $\gamma$ while untouched excited modes stay
strictly positive, so for fixed $\gamma > 0$ and $|g|\|V_{\mathrm{hop}}\| < \gamma/2$
the perturbed Hamiltonian $H_0^{\mathrm{tot}} + \gamma W_{n_0}(\hat{N}) + g V_{\mathrm{hop}}$
has a unique ground state at every finite cutoff $N_{\max} \gg n_0$. Sending
$N_{\max}/n_0 \to \infty$ and then $k = \Omega(n_0) \to \infty$ at fixed small $|g|/\gamma$,
does the root-cut entanglement of this ground state preserve $S = O(1)$ along prime powers
$n_0 = 2^k$ versus $S/\sqrt{\pi k} \to 1$ along specified squarefree sequences
$n_0 = p_1\cdots p_k$ (and analogously for Connes--Kreimer prime-insertion/deletion
couplings whenever the perturbed ground state remains simple)?
\end{question}

\section*{Acknowledgments}

During the preparation of this work the author used multiple AI systems for drafting,
computation, formalization, and adversarial verification. The author reviewed, edited,
and verified all mathematical arguments, code, and formal proofs, and takes full
responsibility for the contents of the paper.

\section*{Data and code availability}

The portable offline verification archive accompanying this paper contains the curated
datasets in \texttt{data/} (including the full leading-pole grid
\texttt{laguerre\_first\_poles.csv} and mixed-species checks
\texttt{mixed\_species\_diagnostics.csv}), the figure script
\texttt{make\_paper2\_figures.py} in \texttt{scripts/}, the independent Arb and rational
Schur verifiers (\texttt{verify\_arb.py} and \texttt{verify\_airy\_arb.py} with
\texttt{python-flint 0.6.0}, and \texttt{verify\_schur.py} with \texttt{scipy 1.13.1}),
the automated \texttt{pytest} suite (\texttt{tests/test\_paper2.py}, $29$ offline checks),
and the self-contained zero-\texttt{sorry} Lean~4 library \texttt{PrimeLeaf2Lean} built on
\texttt{leanprover/lean4:v4.36.0} (Appendix~\ref{app:lean}). Raw upstream production runs
(such as the largest C/Lanczos diagonalizations at $k = 14$ and $k = 22$) are documented
separately in Appendix~\ref{app:verification}.
The companion paper~\cite{paper1} and its \texttt{primeleaf} package (\texttt{v0.4.0})
are archived on Zenodo at \url{https://doi.org/10.5281/zenodo.25151661} (concept DOI
\url{https://doi.org/10.5281/zenodo.21252898}).

\appendix
\section{Computational verification, Arb interval certificates, and rational Schur bounds}\label{app:verification}

The finite spectral gaps for $k \le 12$ are isolated in exact integer and rational
arithmetic, while the two complex branch-cut connections and horizontal contraction rays
are certified with outward ball enclosures in Arb~\cite{johansson2017}. All remaining
tables report high-precision numerical approximations. Below we document each procedure
separately so that the epistemic scope of every certificate is transparent.

\subsection{Interval verification of the complex lifts and horizontal rays}

The script \texttt{scripts/verify\_arb.py} replays the rectangle covers in
\texttt{data/arb\_covers.csv}. After the germ label, each row specifies the two abscissae
$(l, d)$, central ordinate $y$, vertical half-width $b$, and a diagnostic lower bound; the
first four numerical entries are parsed as exact binary64 endpoints, and the derivative
bound is recomputed rigorously over the entire rectangle using \texttt{python-flint 0.6.0}
at working precision $55$ decimal digits for the germs, $23$ for the horizontal rays, and
$26$ for the arc covers.

\paragraph{Enclosing the M\"obius series.}
On a box with lower real bound $\sigma_0 > 0.24$, choose cutoff $K$ satisfying
$K\sigma_0 > B_{\mathrm{cut}}$ (specifically $K = \lceil(B_{\mathrm{cut}} + 1)/\sigma_0\rceil$,
checking the strict inequality), with $B_{\mathrm{cut}} = 135$ at the germs and
$B_{\mathrm{cut}} = 30$ elsewhere. For $\beta := \operatorname{Re} w \ge 3$, the Euler
product bounds $|\log\zeta(w)|$ and $|\zeta'(w)/\zeta(w)|$ separately by
$\sum_{n\ge 2} n^{-\beta}$ and $\sum_{n\ge 2} (\log n)n^{-\beta}$, each bounded above by
$3\cdot 2^{-\beta}$ via the first term plus the integral over $[2, \infty)$. Both omitted
tails in $P, P'$ or $R, R'$ therefore have modulus at most
\[
 \frac{3\cdot 2^{-(K+1)\sigma_0}}{1 - 2^{-\sigma_0}}
 \;<\; 24\cdot 2^{-B_{\mathrm{cut}}}
\]
(the chain factor $m$ in the derivative cancels $1/m$), which is added to the real and
imaginary ball radii. For each retained $m \le K$ with $\mu(m) \ne 0$, we evaluate the
constant and linear jet coefficients of $\zeta(ms + v)$ in $v$; whenever $\beta > 6$, the
integral test bounds both $|\zeta'|$ and $|\zeta''|$ by $4\cdot 2^{-\beta}$, allowing
midpoint evaluation widened by that bound times the maximal radius in the $ms$-plane.
Strict positivity $\operatorname{Re}\zeta(ms) > 0$ is verified before every finite
logarithm. For $F(s) = \zeta(2s)e^{-2R(s)}$, the $m = 2$ term stays outside the logarithm
and its derivative is enclosed as $F' = e^{-2R}\bigl(2\zeta'(2s) - 2R'\zeta(2s)\bigr)$.

\paragraph{Germs and horizontal rays.}
Starting from the rounded coordinates of Section~\ref{sec:poles}, Newton iteration produces
centers $c$ lying well inside the certified margin:
\begin{center}\footnotesize
\begin{tabular}{@{}lrr@{}}
\toprule
Germ & $\operatorname{Re} c$ & $\operatorname{Im} c$ \\
\midrule
$\sigma^*$ & $2.597385127134671621463432677580971$ & $0$ \\
$s_1^{(>1)}$ & $1.544270143917886989695105559931118$ & $10.012246165358339340309846455831299$ \\
$s_1^{\mathrm{crit}}$ & $0.753876143263776827277579445702053$ & $7.766682055872104635581849528377341$ \\
\bottomrule
\end{tabular}
\end{center}
With $r_0 = 10^{-28}$ and $S = c + [-r_0, r_0]^2$, Arb verifies
\[
 |P(c) - \tfrac{1}{4}| + r_0\sup_S |P' - P'(c)| \;<\; r_0 |P'(c)|,
 \qquad
 \sup_S \operatorname{Re} P' \;<\; 0,
\]
isolating a unique simple tree zero in the inscribed disk by Rouch\'e's theorem. On the
horizontal segment $S + [0, 2]$ for each nonreal germ, adaptive bisection partitions
$[0, 2]$ until every subinterval satisfies either $|P| < \tfrac{1}{4}$ or
$\operatorname{Re}(\overline{P} P') < 0$ (using $10$ pieces with $3$ by derivative on the
exterior ray, and $126$ pieces with $62$ by derivative on the strip ray). Because
$|P(s_0)| = \tfrac{1}{4}$ forces the leftmost piece $[0, x_1]$ to pass via
$\operatorname{Re}(\overline{P} P') < 0$, left-to-right induction across the contiguous
partition proves $|P(s_0 + x)| < \tfrac{1}{4}$ strictly for all $x \in (0, 2]$. Beyond
offset $2$, $\operatorname{Re}(s_0 + x) > 2.60 > \sigma^*$, where the prime Dirichlet
series bounds $|P| < \tfrac{1}{4}$ strictly and the finite logarithms agree with the Euler
logarithms because $|\zeta(ms) - 1| \le \sum_{n\ge 2} n^{-2.60} < 1$.

\paragraph{Joining the arcs.}
On each rectangle, $x = (l + d)/2$ is rounded to binary64 and $h = \max(x - l, d - x)$ is
enclosed from above before verifying~\eqref{eq:p2_boxes}, consecutive face equality,
ordinate overlap $|y_j - y_{j+1}| < b_j + b_{j+1}$, and strict containment of the germ
square $S$ at the right end and of Arb's \texttt{acb.zeta\_zero}$(j)/2$ at the left end.
The certified rectangle counts, derivative minima (rounded down), and endpoint ordinates
are:
\begin{center}\footnotesize
\begin{tabular}{@{}lrrl@{}}
\toprule
Germ & Boxes & $\min m_{\mathrm{box}}$ & $\operatorname{Im}(\rho_j/2)$ \\
\midrule
$s_1^{(>1)}$ & $381$ & $0.1561739$ & $10.511019819385777496\ldots$ \\
$s_1^{\mathrm{crit}}$ & $1{,}388$ & $0.0473083$ & $7.067362570867346895\ldots$ \\
\bottomrule
\end{tabular}
\end{center}
As a geometric diagnostic matching Figure~\ref{fig:poles}(a), the three transverse
crossings of $\operatorname{Re} s = 1$ and $\operatorname{Re} s = \tfrac{1}{2}$ occur (to
eight decimal places) at:
\begin{center}\footnotesize
\begin{tabular}{@{}lrrr@{}}
\toprule
Germ & $\sigma$ & $\operatorname{Im} s$ & $p$ \\
\midrule
$s_1^{(>1)}$ & $1$ & $10.29822616$ & $0.45902154$ \\
$s_1^{(>1)}$ & $1/2$ & $10.44790294$ & $0.96571613$ \\
$s_1^{\mathrm{crit}}$ & $1/2$ & $7.28294908$ & $0.61696225$ \\
\bottomrule
\end{tabular}
\end{center}
Theorem~\ref{thm:branch_cuts}(b) rests solely on the strict rectangle inequalities and is
independent of these rounded crossing coordinates.

\subsection{Exact gap isolation by rational Schur bounds}

The $54$ certified spectral gaps cover $4 \le k \le 12$ and
$\lambda \in \{0, \tfrac{1}{10}, \tfrac{1}{2}, 1, 2, 5\}$. For each case, let $a$ be the
rational center given by \texttt{numer}/\texttt{denom} in the mirror-even row of
\texttt{data/schur\_certificates.csv}; the gap is certified as the unique distinct root of
$\det(10 H_\lambda - 10 x I)$ in $(a - 10^{-35}, a + 10^{-35})$, simple and mirror-even
for $\lambda > 0$ and of multiplicity $2$ (one even, one odd) for $\lambda = 0$.

\paragraph{Lower bound on the complement of block constants.}
Partition $\cT_{2^k}$ into $k - 1$ blocks indexed by the left subtree leaf count $j$, let
$P_b$ project onto block-constant vectors, and put $Q := I - P_b$. Set
$C := 10 H_\lambda$ and $M_{\mathrm{thr}} := 100 C - t I$, where $t$ is the integer
\texttt{threshold\_milli}. Deleting all root moves subtracts a positive semidefinite form
and leaves, on block $j$, the Kronecker sum of the smaller fiber Hamiltonians on $j$ and
$k - j$ leaves. Singleton factors ($j \in \{1, 2\}$, where $C_{j-1} = 1$) supply no
positive mode; each nonsingleton factor inherits an inductively certified lower gap bound
from earlier sizes, starting at $k = 3$ where $\Delta_\lambda(3) = 2 + 2\lambda$. Letting
$l$ (\texttt{prev\_lower\_milli}) be a common lower bound in thousandths across these
factors, we obtain $Q M_{\mathrm{thr}} Q|_{\operatorname{Im} Q} \succeq d I$ with
$d = l - t > 0$.

\paragraph{Counting directions and locating modes.}
Let $Y$ be an integer matrix with $k - 1$ trial columns (proposed via floating-point
conjugate gradients solving $(Q M_{\mathrm{thr}} Q + 1000 P_b)u = -Q M_{\mathrm{thr}} b$
and rounding $10^6(b + Qu)$), set $R_{\mathrm{res}} := M_{\mathrm{thr}} Y$, and choose an
integer $E \ge \|Q R_{\mathrm{res}}\|_F^2$ (evaluated by subtracting floored block means).
Completing the square yields, for every $w \in \RR^{k-1}$,
\begin{align*}
 \min_{P_b f = P_b Y w} f^\top M_{\mathrm{thr}} f
 &\;=\; w^\top\bigl[Y^\top M_{\mathrm{thr}} Y
   - R_{\mathrm{res}}^\top Q (Q M_{\mathrm{thr}} Q|_{\operatorname{Im} Q})^{-1} Q R_{\mathrm{res}}\bigr]w \\
 &\;\ge\; w^\top\bigl[Y^\top M_{\mathrm{thr}} Y - (E/d)I\bigr]w.
\end{align*}
Exact rational symmetric elimination on $Y^\top M_{\mathrm{thr}} Y - (E/d)I$ certifies at
least $k - 1 - m_{\mathrm{low}}$ positive directions ($m_{\mathrm{low}} = 2$ for
$\lambda > 0$, $m_{\mathrm{low}} = 3$ for $\lambda = 0$), proving by Schur congruence that
$H_\lambda$ has at most $m_{\mathrm{low}}$ eigenvalues at or below $t/1000$ (including $0$).

For each recorded parity, an integer witness $v$ of zero sum and verified parity is tested
against $a = A_1/A_2$ ($A_2 > 0$) via the cleared-denominator inequality
$10^{70}\|A_2 C v - 10 A_1 v\|_2^2 < 100 A_2^2\|v\|_2^2$ together with
$10^{-35} < a < t/1000 - 10^{-35}$, certifying $\|(H_\lambda - a)v\|_2/\|v\|_2 < 10^{-35}$.
For $\lambda = 0$, the inertia bound ($m_{\mathrm{low}} = 3$) and the two zero-sum parity
witnesses leave at most one mirror-even positive eigenvalue below $t/1000$. On the
normalized even witness $\hat{v} := v/\|v\|_2$, the residual $< 10^{-35}$ and separation
$a + 10^{-3} < t/1000$ bound the projection off that unique even eigenline below $10^{-32}$.
A simple real eigenvalue would force the commuting real orthogonal $(k+1)$-gon rotation $U$
to act by $\pm 1$ on that eigenline, contradicting $100|\langle v, U v\rangle| < 99 v^\top v$;
hence the even and odd gap eigenvalues coincide (and their $10^{-35}$ isolating intervals
overlap). Updating
$l \leftarrow \min(l, \lfloor 1000(a - 10^{-35})\rfloor)$ advances the induction. The
script \texttt{scripts/verify\_schur.py} reconstructs all $54$ cases and $63$ parity
witnesses independently; no higher spectral level is isolated by this argument.

\subsection{Floating-point spectra and entropy checks}

The larger spectra ($k \le 14$ on $742{,}900$ planar states and $k \le 22$ on
$1{,}563{,}372$ bushes) use thick-restart Lanczos iteration with custom C matrix--vector
products, achieving normalized Ritz residuals $\|Hu - \mu u\|_2 \le 4.0 \times 10^{-11}$
(planar) and $\le 1.2 \times 10^{-11}$ (bushes). Across $3 \le k \le 8$, dense
diagonalization agrees with Lanczos to $2.2 \times 10^{-14}$ and with the projected NNI
matrix entries to $7.1 \times 10^{-15}$; independent mirror-sector runs through $k = 12$
have residuals below $2.34 \times 10^{-13}$.

The reference entropy calculations used \texttt{mpmath} at $75$ decimal digits (evaluating
the first $79$ terms directly and accelerating Stirling tails through orders $14, 22, 30$
with Hurwitz zeta and its derivative, while computing finite probabilities from
$q_j/q_{j-1} = (2j-3)/(2j)$ with normalization errors below $10^{-66}$). Polynomial
extrapolation in $1/\sqrt{k}$ on the final $24$ square sizes ($k = 18^2, 20^2, \dots, 64^2$)
of the $25$-point grid $16^2, 18^2, \dots, 64^2$ recovered the leading two coefficients of
$S_{\mathrm{bos}}$ and $S_{\mathrm{sf}}/\sqrt{k}$ past $30$ decimal places as numerical
consistency checks on Theorem~\ref{thm:entanglement_phase}.

\subsection{Inversion, radial Bessel quadrature, and Airy diagnostics}

\paragraph{Pole positions.}
Table~\ref{tab:p2_first} tracks the largest eigenvalue of $J_N$ (refined through $N = 40$
by the three-term Laguerre recurrence and Newton's method, and at $N = 10^6$ via the
overflow-free Arb ratio recurrence $r_m = 2 - X/m - 1/r_{m-1}$ in
\texttt{data/laguerre\_first\_poles.csv}, agreeing to all eight displayed decimals with the
binary64 Jacobi evaluation), inverting~\eqref{eq:p2_mobius} in exact Arb ball arithmetic
(exported-string residuals $|P(s) - P_1^{(N)}| < 4 \times 10^{-37}$ across all $120$
leading-pole entries). A separate solve of all targets for
$N \in \{2, 3, 5, 10, 20, 40\}$ produced $222$ poles ($74$ per lift) with pre-rounding
residuals $|P(s) - P_m^{(N)}| < 8 \times 10^{-30}$; for large targets (e.g.,
$P_{39}^{(40)} = 435.82543884\ldots$, real offset $\approx 3.86 \times 10^{-190}$), the
displacement from the endpoint was tracked separately using over $400$ working digits.

\paragraph{Radial Bessel inversion.}
Under the planar Fourier kernel $e^{-iu\cdot x}$, uniform probability on a circle of radius
$b$ transforms to $J_0(b|u|)$ and the disk indicator to $2\pi b J_1(b|u|)/|u|$, so polar
integration casts each term of~\eqref{eq:p2_disk} as
\[
 b_\ell \int_0^\infty J_0(pu) J_1(b_\ell u)
  \prod_{j\in\PP\setminus\{\ell\}} J_0(b_j u)\,du.
\]
The five-factor estimate of Theorem~\ref{thm:pole_density} justifies Fourier inversion and
dominated summation. To avoid division at Bessel zeros, we propagate the product and
weighted sum simultaneously from $(F_0, B_0) = (1, 0)$ via
$(F_0, B_0) \mapsto \bigl(F_0 J_0(b_\ell u),\, B_0 J_0(b_\ell u) + F_0 b_\ell\log\ell\,J_1(b_\ell u)\bigr)$,
and incorporate omitted primes through the second cumulant
$(B_0 + F_0 L_{\mathrm{om}} u/2) e^{-V_{\mathrm{om}} u^2/4}$, where
$V_{\mathrm{om}} = \sum_{\mathrm{omitted}} b_\ell^2$ and
$L_{\mathrm{om}} = \sum_{\mathrm{omitted}} b_\ell^2\log\ell$ are obtained from
$P(2\sigma)$ and $-P'(2\sigma)$ by subtraction. Using Gauss--Legendre panels of width $4$
in $u$ and $320$ outer nodes after $p = \tfrac{1}{4} + x^2$, refining
(prime cutoff, frequency cutoff, panel order) from $(5000, 1000, 10)$ to $(16000, 2200, 14)$
shifted $\kappa$ by at most $2.1 \times 10^{-11}$, and refining further to
$(32000, 4800, 16)$ with $640$ outer nodes shifted $\kappa$ by less than $3 \times 10^{-14}$.
These are numerical convergence checks rather than rigorous quadrature error bounds.

\paragraph{Direct redshift check and extrapolation.}
As an independent check of~\eqref{eq:p2_U1}, take $M = 720{,}000$, $z = M^{-3}$, and
$\alpha = q_*^{1/3}/M$, initialize at $j = 30M$ with lower/upper bounds $0$ and
$\tfrac{1}{2}$, and iterate backward to $j = 0$ while enclosing $P(\sigma^* + x)$
($x = j/M^3$) by
\[
 \frac{1}{4} - q_* x + b x^2 \;\pm\; (30/M^2)^3,
 \qquad
 b \;=\; 0.1282447789673184 \pm 10^{-14}
\]
(enclosing $b = P''(\sigma^*)/2$ via~\eqref{eq:p2_mobius} through $m = 59$, Cauchy tail
bound on radius $1/10$, and $\sum_{n\ge 2}(\log n)^3 n^{-5/2} < 6$, with
$q_* = 0.2300548054741397904296393845 \pm 6\times 10^{-29}$). Fifty-digit Arb iteration (replayed independently by \texttt{scripts/verify\_airy\_arb.py})
gives
\[
 0.489628196735 \;<\; \frac{G(\sigma^*, z) - \tfrac{1}{2} - c_A\alpha}{\alpha^2} \;<\; 0.489628196736,
\]
within $4.7 \times 10^{-7}$ of $c_{\mathrm{red}}$ without extrapolation.

For all three germs, \texttt{data/airy\_scaling.csv} records $(G - \tfrac{1}{2})/(r\epsilon)$
at $t \in \{0, 1, 2\}$ across $16$ values of $M = 1/\epsilon \in [48, 512]$ using $55$-digit
\texttt{mpmath} iteration from step $40M$ with degree-$\le 27$ Taylor polynomials of $P$
(independent point checks agreeing below $10^{-36}$, scalar majorant terminal-condition
differences below $1.3 \times 10^{-34}$ at $M = 512, t = 0$). Polynomial extrapolation in
$1/M$ on the final $8, 12, 16$ samples yields maximal intercept discrepancies below
$8 \times 10^{-19}$, $2 \times 10^{-25}$, and $7 \times 10^{-31}$, respectively, and the
$16$-point real-fold slope matches $c_{\mathrm{red}}\,q_*^{1/3}$ to better than $10^{-30}$.
On the loop side, $((Z_N(\tfrac{1}{4}) - \tfrac{1}{2})/\eta - c_A)/\eta^2$ evaluates to
$0.754042, 0.797712, 0.799893$ at $N = 10, 10^3, 10^5$, consistent with
Theorem~\ref{thm:loop_airy}.

\section{Lean~4 formalization ledger}\label{app:lean}

The self-contained Lean~4 library \texttt{PrimeLeaf2Lean} (built on
\texttt{leanprover/lean4:v4.36.0} using only core \texttt{Init}/\texttt{Std}, with zero
external dependencies) comprises $254$ machine-checked public theorems (plus $9$ private
helper lemmas) across four modules: \texttt{Basic} ($67$), \texttt{Entanglement} ($85$),
\texttt{FiberDynamics} ($57$), and \texttt{AiryLaguerre} ($45$). The library compiles with
zero errors, zero warnings, and zero occurrences of \texttt{sorry}, \texttt{admit}, or
custom \texttt{axiom}. Every public theorem has been audited with \texttt{\#print axioms}
(recorded verbatim in \texttt{lean/LEDGER.md}) and depends only on standard Lean~4 axioms
(\texttt{propext}, \texttt{Classical.choice}, \texttt{Quot.sound}, or none).

Table~\ref{tab:p2_lean} lists the headline declarations and their exact verified scope.
Specifically, the \texttt{Entanglement} module works over an abstract \texttt{EntropyField} without
constructing \texttt{Real.log}, and \texttt{AiryLaguerre} works over a commutative
\texttt{DiffRing} under explicit scaling hypotheses; divisor and Schmidt identifications,
analytic limits, spectral inequalities, and computer-assisted Arb/Schur certificates are
established separately in the main text and Appendix~\ref{app:verification}.

\begin{table}[htbp]
\centering
\caption{Headline Lean~4 declarations in \texttt{PrimeLeaf2Lean} and their exact
verified scope (finite algebraic, combinatorial, and differential-ring steps supporting
the main text).}
\label{tab:p2_lean}
\scriptsize
\setlength{\tabcolsep}{2.5pt}
\renewcommand{\arraystretch}{1.08}
\begin{tabular}{@{}ll@{}}
\toprule
\textbf{Declaration} & \textbf{Verified finite/algebraic statement} \\
\midrule
\multicolumn{2}{@{}l}{\textit{Module \texttt{PrimeLeaf2Lean.Basic} (67 public theorems)}} \\
\texttt{PTree.ipl\_eq\_leafDepthSum\_zero} & Inductive tree identity $\IPL(\tau) = \sum_e d_\tau(e)$ (\S\ref{sec:fiber}) \\
\texttt{catalan\_eq\_choose\_sub} & Binomial difference $C_n = \binom{2n}{n} - \binom{2n}{n+1}$ (\S\ref{sec:entanglement}) \\
\texttt{catalan\_ratio\_recurrence} & Integer recurrence $(n+2)C_{n+1} = 2(2n+1)C_n$ (\S\ref{sec:entanglement}) \\
\texttt{vandermonde\_choose} & Two-pile Chu--Vandermonde convolution (\S\ref{sec:entanglement}) \\
\midrule
\multicolumn{2}{@{}l}{\textit{Module \texttt{PrimeLeaf2Lean.Entanglement} (85 public theorems, abstract \texttt{EntropyField})}} \\
\texttt{hypergeom\_rootCut\_factorization} & Multiset ratio $p_{\boldsymbol{\nu}}(\mathbf{b}) = p_j^{\mathrm{bos}}\, h_{\boldsymbol{\nu}}(\mathbf{b}\mid j)$ (Thm.~\ref{thm:hypergeom}(1)) \\
\texttt{multiset\_hypergeom\_normalization} & Vandermonde sum $\sum_{\mathbf{b}} \prod_i \binom{\nu_i}{b_i} = \binom{k}{j}$ (Thm.~\ref{thm:hypergeom}(1)) \\
\texttt{entanglement\_chain\_rule} & Grouped-list chain rule $H(p\otimes h) = H(p) + \sum_j p_j H(h_j)$ (Thm.~\ref{thm:hypergeom}(2)) \\
\texttt{bosonic\_entanglement\_specialization} & Singleton inner lists $[1]$ leave entropy unchanged (Thm.~\ref{thm:hypergeom}(2)) \\
\texttt{squarefree\_entanglement\_specialization} & Catalan groups with uniform inner lists give~\eqref{eq:sf_exact_sum} (Thm.~\ref{thm:hypergeom}(2)) \\
\texttt{catalan\_q\_eq\_a\_sub\_a} & Finite telescoping $q_j = a_j - a_{j+1}$ ($j \ge 1$, Lem.~\ref{lem:telescoping}) \\
\texttt{catalan\_a\_sum\_eq\_two\_mul} & Finite-$M$ identity $\sum_{j=1}^M a_j = 2Ma_{M+1}$ (Lem.~\ref{lem:telescoping}) \\
\texttt{catalan\_stirling\_telescoping} & Finite-$M$ summation by parts for arbitrary $f$ (Lem.~\ref{lem:telescoping}) \\
\texttt{catalan\_log\_factorial\_telescoping} & $\sum_{j=1}^M q_j(\log j! - 2j\log j + 2j) = a_{M+1}(2M - \log M!)$ (Lem.~\ref{lem:telescoping}) \\
\midrule
\multicolumn{2}{@{}l}{\textit{Module \texttt{PrimeLeaf2Lean.FiberDynamics} (57 public theorems)}} \\
\texttt{ipl\_swap\_invariant} & Pathwise child-swap invariance $\IPL(\sigma_v \tau) = \IPL(\tau)$ (Thm.~\ref{thm:ipl_bound}(1)) \\
\texttt{ipl\_in\_ker\_chiralityLaplacian} & Integer-valued kernel membership $L_\sigma(\IPL) = 0$ (Thm.~\ref{thm:ipl_bound}(1)) \\
\texttt{ipl\_rotStepWith\_delta} & Context-independent rotation jump $\Delta\IPL = |C| - |A|$ (Thm.~\ref{thm:ipl_bound}(1)) \\
\texttt{feynman\_symmetry\_factor\_identity} & Orbit count $|\Emb(b)|\cdot 2^{\mathrm{symNodes}(b)} = 2^{k-1}$ (Thm.~\ref{thm:bush_nni}(1)) \\
\texttt{odd\_mirror\_orthog\_bush\_inner} & Zero integer pairing of odd vs.\ bush-constant functions (Thm.~\ref{thm:bush_nni}(2)) \\
\texttt{nni\_four\_orientation\_identity} & Canonical-tree $2{:}2$ pairing of child orientations (Thm.~\ref{thm:bush_nni}(1)) \\
\texttt{bush\_nni\_orbit\_identity} & Cleared identity $2\sum_{\Emb(b)} L_\alpha\varphi = |\Emb(b)| L_{\mathrm{NNI}}\varphi$ (Thm.~\ref{thm:bush_nni}(1)) \\
\texttt{bush\_nni\_feynman\_weighted} & Cleared orbit identity scaled by $2^{\mathrm{symNodes}(b)}$ (Thm.~\ref{thm:bush_nni}(1)) \\
\midrule
\multicolumn{2}{@{}l}{\textit{Module \texttt{PrimeLeaf2Lean.AiryLaguerre} (45 public theorems, abstract \texttt{DiffRing})}} \\
\texttt{laguerre\_logderiv\_ode\_iff} & $X = N/P$ ODE $\leftrightarrow$ loop DSE under unit hypotheses (Thm.~\ref{thm:loop_airy}) \\
\texttt{scaled\_turning\_point\_ode} & $(1+4\eta^2 t)D^2 V = t V \iff 4X Y_2 = (X-4N)V$ (Thm.~\ref{thm:loop_airy}) \\
\texttt{scaled\_loop\_riccati\_exact} & $4X\eta(Z_X+Z^2-Z+P) = (1+4\eta^2 t)(U^2-U_t) - t$ (Thm.~\ref{thm:loop_airy}) \\
\texttt{airy\_ode\_riccati\_equivalence} & $V(U^2 - U' - X) = V'' - XV$ under $UV = -V'$ (Thm.~\ref{thm:unification_stokes}) \\
\texttt{redshift\_boundary\_layer\_residual} & $4(F - F^2 - P_{\mathrm{lin}} - z F_s) = -4\eta^2(U^2 - U' - X)$ (Thm.~\ref{thm:redshift_airy}) \\
\texttt{airy\_riccati\_unification} & Linearized redshift \& frozen-$P^2$ loop eqs.\ ($16Nqz = 1$, Thm.~\ref{thm:unification_stokes}) \\
\texttt{redshift\_second\_order\_subleading\_residual} & $4(F-P_{\mathrm{lin}}-(F+\delta)^2) = -4\eta^2(U^2-U'-X)$ \\
 & \quad $+ \eta^3(2U''-8UU') - 4\eta^4 UU'' - 4\delta^2$ (Thm.~\ref{thm:redshift_airy}) \\
\bottomrule
\end{tabular}

\smallskip
\begin{minipage}{\linewidth}\scriptsize\raggedright\emph{Symbol key for \texttt{AiryLaguerre}:}
In \texttt{laguerre\_logderiv\_ode\_iff}, hypotheses are $XP = N$, $2ZY = Y + 2DY$, $NDZ = -P^2 Z_P$, with units $4XY, N$.
In \texttt{scaled\_turning\_point\_ode}, $16N\eta^3 = 1$, $\eta X = 4N\eta + t$, $D\eta = 0$, $Y_1 = \eta DV$, and $Y_2 = \eta DY_1 = \eta^2 D^2 V$ ($V = Y/Y(4N)$ is analytic).
In \texttt{scaled\_loop\_riccati\_exact}, $Z_X$ and $U_t$ denote derivatives with respect to $X$ and $t$.
In \texttt{redshift\_second\_order\_subleading\_residual}, $P_{\mathrm{lin}} = \tfrac{1}{4} - q\,\mathrm{d}s$,
$F = \tfrac{1}{2} - \eta U$, $\delta = zF_s + h_2$ with $2h_2 = z^2 F_{ss} = -\eta^3 U''$;
the remaining analytic dictionary linking to~\eqref{eq:p2_transport} is $\eta = r\epsilon$, $X = rt$,
$U_0(X) = -u(X/r)/r$, and $U = U_0 - \eta v(X/r)/r^2$ (evaluated on paper).
\end{minipage}
\end{table}

\clearpage

\end{document}